# Classifying and Explaining Treatment Access for Children with Visual Disability in India: A Machine Learning and Fairness Auditing Study

*Banupriya Thamilvanan, Victor Miranda*
*Master of Analytics*
*AUT School of Engineering, Computer and Mathematical Sciences*

Data source: National Sample Survey (NSS), 76th Round, Government of India (2018)

# Abstract

Childhood visual disability is a recognised global and Indian public health priority, given its lasting impact on a child's education, development, and long-term economic opportunity. Whether access to treatment for children with visual disability in India is equitable, and if not, where the inequity actually lies, is examined here. Using individual-level data from India's National Sample Survey (NSS), 76th Round (2018), restricted to children aged 18 years and under, the following are examined: (i) whether treatment/support receipt can be classified, (ii) which demographic and disability-related factors drive this outcome, (iii) whether such classification is equally reliable across gender, and (iv) among children who did not receive treatment, what specific barrier was faced and how this varied by gender, wealth, and location. In analysis of 1,364 children (89.4% received treatment/support; 10.6% did not), it is shown that congenital disability status and gender are the strongest predictors of whether treatment is received at all, and that the effect of household wealth on treatment-receipt differs significantly by gender ($p = 0.0072$): wealth strongly predicts treatment-receipt for girls but has little effect for boys, indicating that economic disadvantage compounds with gender in a way that a simple additive model would miss. A directionally consistent gap in model reliability between girls and boys was found in the fairness audit; using the study’s final hierarchical model at its Youden’s J-optimal threshold, this gap was 37.1 percentage points (80.0% recall for girls vs. 42.9% for boys), with Fisher’s exact test giving a borderline result ($p = 0.060$), given the small number of genuinely untreated children in the sample. Among untreated children specifically, barrier type (unaffordability, unavailability, or perceived lack of need) was significantly associated with household wealth ($p = 0.001$) and rural/urban location ($p = 0.004$), but not with gender or congenital status, indicating that gender determines access itself, while wealth and geography determine the nature of the barrier once access has failed.

# 1. Introduction

Childhood visual impairment and blindness remain a global public health concern because early-onset vision loss can significantly affect children’s psychological, educational, and social development. Childhood blindness in India is not caused by one static thing. Its underlying causes have moved over time from largely preventable and treatable corneal disease towards more structural and neurological causes, and this pattern still varies by region (Wadhwani et al., 2020, 2021).

The scope here is restricted to children aged 18 years and under. Not only the presence of visual disability is examined, but also whether affected children receive treatment or support and what barriers may prevent access. The NSS 76th Round (2018) provides individual-level information on disability characteristics, causes, age of onset, and reasons for not receiving treatment, including cost, service unavailability, and perceived lack of need.

Although Mirza et al. (2025, BMJ Open) analysed the same dataset and reported treatment prevalence and barriers across all ages and disability types, it did not specifically examine children, predict treatment receipt using demographic characteristics, or assess whether classification performance differs by gender.

Beyond this specific comparator, algorithmic fairness in Indian health data has received only limited attention, and disability-specific applications remain particularly scarce. Fairness gaps have been documented in adjacent domains, including caste- and socioeconomic-status-based disparities in healthcare-utilisation and body-mass prediction models (Lee et al., 2025a, 2025b), and wealth and education gradients in breast cancer screening uptake (Tanveer et al., 2026). Low-resource health AI more broadly has been flagged as vulnerable to structural bias arising from unrepresentative or historically unequal data (Joseph, 2025; Fletcher et al., 2021). None of this work, however, has examined whether a classifier’s reliability itself differs by gender for children with a specific disability type, the gap this study is positioned to address. This gap carries practical stakes, as digital tools increasingly inform screening and referral decisions within Indian child health programmes such as the Rashtriya Bal Swasthya Karyakram, an unaudited gender-linked reliability gap could translate directly into inequitable outreach, making a rigorous fairness check a precondition for responsible deployment rather than an optional add-on.

A separate body of work addresses the barriers that prevent children from accessing eye care, with availability, accessibility, and affordability identified as the leading obstacles across low-resource settings (Alrasheed et al., 2024). This framework has not, to date, been applied to Indian survey data or linked to a fairness-auditing approach, a further gap addressed directly here, by applying it for the first time to fairness-audited NSS data. Condition-specific clinical severity, longitudinal outcomes, and state-level regional variation fall outside this scope and are addressed as limitations in Section 8.

Taken together, these gaps motivate the three objectives below, aimed at providing a clearer, decision-oriented understanding of treatment access and potential disparities among children with visual disabilities in India:

1. **To classify treatment receipt** among children with visual disabilities using demographic and disability-related factors, including gender, household wealth, rural/urban residence, congenital status, and age. Among children who did not receive treatment, the study will also examine the most common barriers and how these vary by gender, wealth, and location.

2. **To compare classification approaches** for predicting treatment receipt and assess what the results reveal about the underlying data structure, including whether relationships are primarily linear or involve non-linear and interaction effects.

3. **To assess gender equity in classification performance** by examining whether treatment-receipt classification accuracy differs systematically between male and female children, and whether any observed differences are statistically distinguishable from chance given the sample size.

# 2. Related Work and Conceptual Framework

The substantive prior research underlying this analysis is briefly reviewed here (Sections 2.1–2.3), together with the statistical and machine-learning concepts underlying the analytical choices made, and this work's positioning relative to both (Sections 2.4–2.5).

## 2.1 Disability, Access, and Algorithmic Fairness in Indian Health Data

Mirza et al. (2025, BMJ Open) is the most directly related prior work, using the same NSS 76th Round dataset to describe disability prevalence and access barriers across all ages and disability types, without restricting to children, modelling treatment-receipt as a classification outcome, or auditing fairness. The fairness concern motivating this study is not hypothetical: Obermeyer et al. (2019) showed a US healthcare algorithm systematically underestimated Black patients' needs by learning from historically unequal cost data, and comparable risks are documented in Indian health data specifically, Lee et al. (2025a, 2025b) found fairness gaps by caste and socioeconomic status in ML models of healthcare utilisation and body-mass prediction using the Longitudinal Ageing Study in India, and Tanveer et al. (2026) found wealth and education gradients in breast cancer screening uptake using national survey data. Joseph (2025) and Fletcher et al. (2021) highlight that low-resource health AI is particularly vulnerable to structural bias arising from unrepresentative or historically unequal data. This is relevant to the NSS dataset because its household-reported, cross-sectional nature and the “not required” category may reflect under-prioritisation or limited access to clinical judgement, rather than objective treatment need.

## 2.2 Barriers to Childhood Eye Care Access

Alrasheed et al. (2024) synthesise 28 studies (40,145 children) across African nations, identifying availability, accessibility, and affordability as leading barriers to childhood eye care, a framework this study's barrier categories (financial, availability-related, perceived-need-related) closely map onto, providing external context without a formal statistical comparison given the differing data types.

## 2.3 Positioning Relative to Related Work

None of the work above restricts analysis to children with visual disability, classifies treatment-receipt as an outcome, or audits classification fairness by gender, the gap addressed here. The difference from Mirza et al. (2025) specifically is not merely one of scope: their single additive multivariable regression, fit with all predictors entered simultaneously and no interaction terms, is structurally unable to detect a pattern like this study's Gender × Wealth interaction, since an additive model averages a predictor's effect across all levels of every other variable rather than allowing it to vary conditionally. More is done here than extending their descriptive analysis to a narrower population. Stepwise modelling, interaction testing, fairness auditing, and bias-corrected estimation are used to enable more precise, conditional insights that could not be identified by the earlier approach, even when applied to the same population.

## 2.4 Fairness Metrics and Study Design

Two standard fairness metrics are evaluated: statistical parity (Dwork et al., 2012), which requires equal predicted-positive rates across gender, and equalised odds (Hardt et al., 2016), which requires equal true/false positive rates across gender for a given true outcome. A two-stage design is used: binary classification of treatment receipt, followed by descriptive analysis of barrier types among untreated children. This approach follows established imbalanced-learning practice, reducing a severely imbalanced multi-class outcome to a more reliably classifiable binary distinction.

## 2.5 Estimation Methods: Correcting Two Known Biases

Two methodological corrections in this study are applications of documented statistical phenomena, not novel techniques. Random Forest's default (Mean Decrease in Impurity) importance measure is known to be biased toward continuous/high-cardinality predictors (Strobl et al., 2007), this study's finding that Age's apparent dominance (62.1%) was an artefact, once checked against permutation importance, is a direct illustration of this mechanism. Separately, standard logistic regression produces divergent, uninterpretable coefficients under quasi-complete separation; Heinze and Schemper (2002) established Firth's (1993) bias-reduction procedure as the standard solution, applied here as robustness check on the stratified single predictor age models (Section 5.3), confirming their results are not sensitive to small-sample instability in any individual subgroup.

This study’s contribution lies not in introducing new methods, but in applying established and validated techniques, including fairness auditing, imbalanced-learning principles, and bias-corrected estimation, to a previously unexamined combination of population, outcome, and sensitive attribute: children with visual disabilities, treatment receipt, and gender.

# 3. Methodology

## 3.1 Classification of treatment-receipt

Logistic regression and K-Nearest Neighbours (KNN) were trained on an 80/20 stratified train/test split (n = 1,090 train, n = 273 test), with class-weighting to address the 89.4%/10.6% imbalance. For a binary outcome Y (1 = received treatment/support, 0 = did not), logistic regression models the log-odds of Y as a linear function of predictors $X_1$, …, $X_k$, as shown in Equation (1):

$$\text{logit}(p) = \ln(\frac{p}{1-p}) = \beta_0 + \beta_1 X_1 + \beta_2 X_2 + \ldots + \beta_k X_k. \tag{1}$$

where: $p$ = $P(Y = 1 \mid X)$, the predicted probability of receiving treatment/support given the predictor values $X$;
$X_1, \ldots, X_k$ = the k predictor variables (gender, wealth quintile, sector, congenital status, age);
$\beta_0$ = the intercept (log-odds of $Y$ = 1 when all predictors are at their reference level);
$\beta_1, \ldots, \beta_k$ = coefficients giving the change in log-odds of $Y$ per unit change in the corresponding predictor, holding others constant.

For this study's specific predictor set, this specialises to Equation (2):

$$\text{logit}(p) = \beta_0 + \beta_1(\text{Gender}) + \beta_2(\text{Age}) + \beta_3(\text{Sector}) + \beta_4(\text{Wealth}) + \beta_5(\text{Congenital}). \tag{2}$$

KNN instead classifies a new observation x by majority vote among its k nearest neighbours in the training data, under a distance metric d (Euclidean distance on standardised features), as given in Equation (3):

$$\hat{y} = \text{mode}\{\, y_i : x_i \in N_k(x) \,\}, \tag{3}$$

where: $\hat{y}$ = the predicted class label for the new observation $x$;
$y_i$ = the known class label of training observation $i$;
$N_k(x)$ = the set of $k$ training points closest to $x$ under distance metric $d$, i.e. the set of training points $x_i$ with the smallest $d(x, x_i)$.

Random Forest was also evaluated initially for comparison but excluded from the primary analysis: it showed the weakest discriminative performance of the three models (ROC-AUC 0.512, close to chance) and its default feature-importance measure was found to be substantially biased (Section 5.1), consistent with methodological guidance favouring interpretable models for this study. Random Forest classifies by majority vote across B decision trees, each grown on a bootstrap sample with a random subset of predictors considered at each split, as in Equation (4):

$$\hat{y} = \text{mode}\{\, T_1(x), T_2(x), \ldots, T_B(x) \,\}, \tag{4}$$

where: $\hat{y}$ = the predicted class label for observation $x$;
$B$ = the total number of decision trees in the forest (300 in this study);
$T_b(x)$ = the class predicted for $x$ by the $b$-th individual tree.

Class imbalance was additionally addressed via random oversampling and SMOTE (Chawla, Bowyer, Hall, & Kegelmeyer, 2002), applied only to the training split, for direct comparison against class-weighting alone.

Youden's J statistic was used to identify decision thresholds better suited to the imbalance than the default 0.5 cutoff, defined in Equation (5) as:

$$J = \text{max}_t \,\{\, \text{Sensitivity}(t) + \text{Specificity}(t) - 1 \,\}, \tag{5}$$

where: $t$ = a candidate decision threshold (the predicted-probability cutoff above which a case is classified as “received treatment”);
$\text{Sensitivity}(t)$ = the true positive rate at threshold $t$ (proportion of children who received treatment who are correctly classified as such);
$\text{Specificity}(t)$ = the true negative rate at threshold $t$ (proportion of children who did not receive treatment who are correctly classified as such).

Classifier performance for the minority class (children who did not receive treatment/support) was additionally summarised using the F1 score, the harmonic mean of precision and recall for that class, as defined in Equation (6):

$$\text{F1} = \frac{2 \times Precision \times Recall}{Precision + Recall}, \tag{6}$$

where: $\text{Precision}$ = the proportion of children the model classified as not having received treatment who genuinely had not;
$\text{Recall}$ = the proportion of children who genuinely did not receive treatment who were correctly identified as such, the minority-class analogue of $\text{Sensitivity}$ in Equation (5), which is defined relative to the majority (treated) class instead.

Model discrimination was additionally summarised using ROC-AUC, the probability that the model ranks a randomly selected treated child above a randomly selected untreated child, as defined in Equation (7):

$$\text{AUC} = \frac{1}{n_1 \times n_0} \times \sum_{i,j} 1[\, \hat{s}(x_i) > \hat{s}(x_j) \,], \tag{7}$$

where: $n_1, n_0$ = the number of treated and untreated children respectively in the test set;
$\hat{s}(x)$ = the model's predicted probability that child $x$ received treatment/support;
$1[\cdot]$ = the indicator function, equal to 1 if the condition in brackets holds and 0 otherwise;
the sum runs over every pair $(i, j)$ of one treated child $i$ and one untreated child $j$ in the test set.

## 3.2 Hierarchical logistic regression

To test predictors incrementally rather than fitting one model with all terms simultaneously, a sequence of nested logistic regression models was fit, each adding one variable or interaction to the previous step. The final (Step 5) specification reported in Section 5.2 is given in Equation (8):

$$\text{logit}(p) = \beta_0 + \beta_1(\text{AgeGroup}) + \beta_2(\text{Gender}) + \beta_3(\text{Congenital}) + \beta_4(\text{Wealth}) + \beta_5(\text{Gender} \times \text{Wealth}). \quad (8)$$

where: $p, \beta_0$ are as defined in Section 3.1;

$\text{AgeGroup}, \text{Gender}, \text{Congenital}, \text{Wealth}$ = categorical predictors, each dummy-coded relative to a reference category (Young, Female, No, and Poorest respectively);

$\text{Gender} \times \text{Wealth}$ = the interaction term, allowing wealth's coefficient to differ between genders rather than assuming one shared effect;

$\beta_1, \ldots, \beta_5$ = the coefficients estimated for each term, added one at a time across the five steps.

Each step was compared to the previous one using a likelihood ratio (LR) test, which follows a chi-square distribution under the null hypothesis that the added term(s) have no effect, as shown in Equation (9):

$$LR = -2(\ell_{reduced} - \ell_{full}) \sim \chi^2(\text{df}), \quad (9)$$

where: $\ell_{reduced}$ = the log-likelihood of the simpler model from the previous step;

$\ell_{full}$ = the log-likelihood of the current model, with the new term(s) added;

$df$ = the degrees of freedom, equal to the number of new parameters added at this step.

AIC/BIC and out-of-sample ROC-AUC (evaluated on the held-out test set) were reported at each step alongside the LR test.

As a complementary check on Age's role specifically, rather than including it as one term within a combined model, a separate simple logistic regression of treatment-receipt on Age alone was also fit independently within each level of gender, sector, wealth quintile, and congenital status, as in Equation (10):

$$\text{logit}(p) = \beta_0 + \beta_1(\text{Age}). \quad (10)$$

where: $\text{Age}$ = the child's age in years, entered as a continuous predictor;

$\beta_1$ = $\text{Age}$'s coefficient, estimated separately within each level of a given categorical variable (e.g. separately for Male and Female), so it can be compared directly across subgroups.

This stratified approach makes no assumption that Age's relationship with treatment-receipt is shared across subgroups, unlike an interaction term added to a single combined model. This check was run using both standard logistic regression and Firth's penalised method (Section 3.4), to confirm results were not sensitive to small-sample instability in any individual subgroup.

## 3.3 Fairness auditing

Classification outcomes were evaluated separately for male and female children using two fairness criteria. Statistical parity requires the predicted-positive rate to be equal across gender groups A, as in Equation (11):

$$P(\hat{Y} = 1 \mid A = Female) = P(\hat{Y} = 1 \mid A = Male), \quad (11)$$

where: $\hat{Y}$ = the model's predicted outcome (1 = predicted to have received treatment/support);

$A$ = the sensitive attribute, gender (Male or Female).

Equalised odds requires the true and false positive rates to be equal across gender groups, conditional on the actual outcome Y, as in Equation (12):

$$P(\hat{Y} = 1 \mid Y = y, A = Female) = P(\hat{Y} = 1 \mid Y = y, A = Male), \; for \; y \in \{0, 1\}, \quad (12)$$

where: $Y$ = the actual, observed outcome (1 = did receive treatment/support, 0 = did not);
$y$ = a specific value of $Y$ (0 or 1) being conditioned on;
$\hat{Y}$ and $A$ are as defined above.

Given the small number of genuinely untreated children per gender (14–15), Fisher's exact test was used to assess whether any observed gap was statistically distinguishable from chance, computing the exact probability of the observed 2×2 table (or one more extreme) under fixed marginal totals.

## 3.4 Robustness check: Firth's penalised regression

Standard logistic regression is known to produce unstable, uninterpretable coefficients when a predictor combination has very few observations (quasi-complete separation), because the standard maximum-likelihood score equation $U(\beta) = X^T(y - p)$ has no finite solution in this case. Firth's (1993) method, shown by Heinze and Schemper (2002) to resolve this exact problem, modifies the score with a penalty term based on the diagonal $h_i$ of the hat matrix, as in Equation (13):

$$U*(\beta) = X^T \left( y - p + h \circ (0.5 - p) \right), \; h_i = w_i \, x_i^T \, (X^T W X)^{-1} \, x_i, \; W = \text{diag}\left(p_i(1 - p_i)\right), \tag{13}$$

where: $U*(\beta)$ = Firth's modified score function, solved to zero to estimate $\beta$;
$X$ = the design matrix of predictor values (one row per child, one column per predictor);
$y$ = the vector of observed binary outcomes;
$p$ = the vector of predicted probabilities from the current coefficient estimates;
$h$ = the vector of hat-matrix diagonal values (each $h_i$ measures how much influence/leverage observation $i$ has on the fitted model);
$\circ$ = element-wise (Hadamard) multiplication;
$W$ = a diagonal matrix of weights, with each diagonal entry equal to $p_i(1 - p_i)$.

This modified score always has a finite solution, even under separation, and was used as a robustness check on interaction terms involving small subgroups, implemented directly in Python as no package supporting this method was compatible with the analysis environment.

## 3.5 Descriptive barrier-type analysis

Among the 144 untreated children, barrier type (cannot afford / not available / not required) was cross-tabulated against gender, wealth quintile, sector, and congenital status. Association was tested using the chi-square statistic, comparing observed (O) and expected (E) cell counts under independence, as in Equation (14):

$$\chi^2 = \sum_{ij} \frac{(O_{ij} - E_{ij})^2}{E_{ij}}, \tag{14}$$

where: $i$ = the row index of the cross-tabulation (e.g. a specific wealth quintile);
$j$ = the column index (e.g. a specific barrier type);
$O_{ij}$ = the observed count of children in cell $(i, j)$;
$E_{ij}$ = the count expected in cell $(i, j)$ if the two variables were statistically independent.

Effect size was reported using Cramer's V, which rescales $\chi^2$ to a 0–1 range accounting for sample size n and table dimension, as in Equation (15):

$$V = \sqrt{\frac{\chi^2}{n \times \min(r - 1, c - 1)}}, \tag{15}$$

where: $n$ = the total number of untreated children in the cross-tabulation (144);
$r$ = the number of rows in the table (categories of the demographic factor);
$c$ = the number of columns in the table (3 barrier-type categories).

*Table 1. Final outcome distribution (n = 1,364)*

| Category | n | % |
| --- | --- | --- |
| Received treatment/support | 1,220 | 89.4% |
| Cannot afford | 79 | 5.8% |
| Not required | 43 | 3.2% |
| Not available | 22 | 1.6% |

# 4. Data Preparation

## 4.1 Data Source

The Survey of Persons with Disabilities, National Sample Survey (NSS) 76th Round, conducted by India's Ministry of Statistics and Programme Implementation (MoSPI) between July and December 2018, is used here. The survey used a stratified two-stage sampling design covering 576,569 individuals across all Indian states and union territories. Microdata is accessible for registered researchers via microdata.gov.in.

## 4.2 Data Cleaning and Merging

The individual disability-detail file (Block 5.2, already specific to visual disability, n = 11,967) was merged with the person-demographics file (Block 3) and household-economic file (Block 4) using household ID and person-serial number, with zero unmatched records confirmed prior to analysis. All categorical variable definitions and numeric value labels (for example, cause of disability, congenital status, and treatment-status categories) were obtained from, and cross-checked against, the official NSS 76th Round survey documentation (MoSPI, 2018), rather than inferred from the data alone, to ensure codes were interpreted as intended by the survey instrument. Household wealth was derived as monthly per-capita consumer expenditure (household expenditure ÷ household size), split into quintiles (Poorest to Richest), following the same conceptual structure used by Mirza et al. (2025).

The sample was filtered to children aged ≤18 years, matching the birth-to-18 definition used by India's national child health screening programme (Rashtriya Bal Swasthya Karyakram), as referenced in Mirza et al. (2025). This produced 1,392 children (11.6% of the visual-disability sample). Records with “not known” congenital status (n = 15) or “not known” treatment outcome (n = 13) were excluded, as these reflect missing information rather than a genuine response category; one child with a transgender gender identity was also excluded from classification and fairness auditing, with only a single observation, no coefficient or subgroup estimate involving this category could be reliably estimated, consistent with established minimum-sample-size guidance for regression-based methods (the 'ten events per variable' rule; Peduzzi et al., 1996), a limitation of the available data, stated explicitly rather than resolved silently. This produced a final analytic sample of 1,364 children.

## 4.3 Outcome Variable

The original 9-category treatment-status variable was collapsed into a binary indicator: received treatment/support (categories representing any form of treatment received or being undergone, or attending special school/therapy) versus did not receive treatment/support (cannot afford, not available, or not required). This produced 1,220 children (89.4%) who received treatment/support and 144 (10.6%) who did not (Table 1).

Given the severe imbalance in this outcome and the small size of the three barrier subcategories once split further, the analysis is conducted in two stages: (1) binary classification of treatment-receipt, and (2) descriptive analysis of barrier type restricted to the 144 untreated children.

*Table 1a. Predictor variable, their role, categories and coding*

| Variable | Role | Categories / Coding | n (of 1,364) |
| --- | --- | --- | --- |
| Gender | Predictor; fairness-audit grouping variable | Male; Female (1 child identifying as transgender excluded, Section 4.2) | Male: 779; Female: 584 |
| Age | Predictor | Continuous, 0–18 years; also grouped as Age Group (Young / Middle / Older) for Section 5.2 | — |
| Sector | Predictor | 1 = Rural; 2 = Urban | Rural: majority; Urban: minority |
| Household wealth quintile | Predictor (derived from MPCE) | Poorest; Poor; Middle; Richer; Richest (derived from MPCE, Section 4.2; Poorest is the reference category in regression models) | ~20% per quintile by construction |
| Congenital status | Predictor | Yes = disability present from birth; No = disability developed later (“Not known”, n=15, excluded, Section 4.2) | See Section 4.2 |

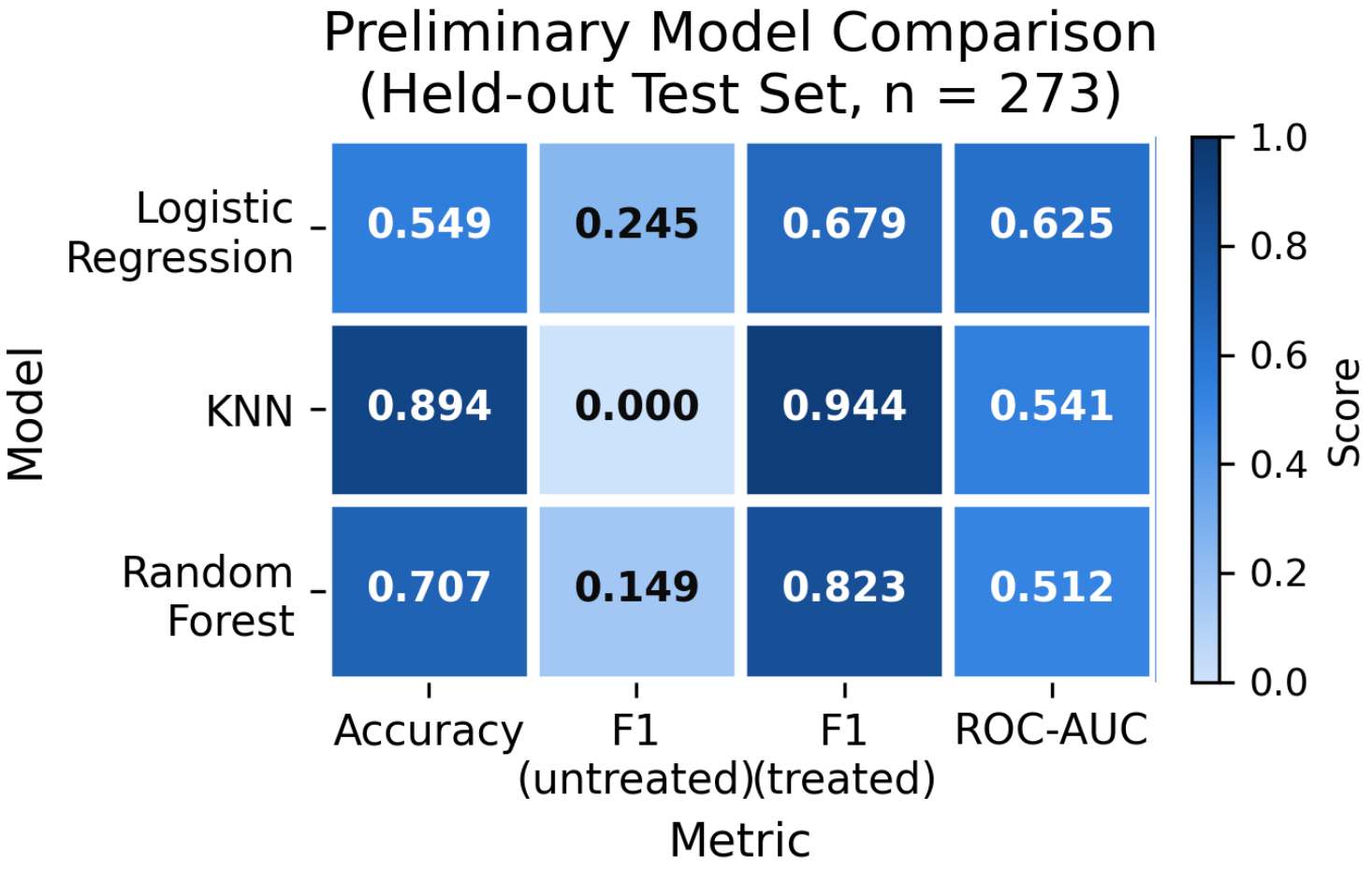

*Figure 1. Classifier performance matrix on the held-out test set (n = 273).*

Table 1a describes each predictor's coded categories and values. All numeric value labels were sourced from the official NSS 76th Round documentation (Section 4.2).

# 5. Results

## 5.1 Preliminary Model Exploration

Before settling on the primary analytical approach, three classifiers, logistic regression (Equation 1), K-Nearest Neighbours (KNN; Equation 3), and Random Forest (Equation 4), were compared on the held-out test set (n = 273) using minority-class F1 and ROC-AUC (Equations 6 and 7).

Logistic regression achieved the best minority-class recall (69.0%, correctly identifying 20 of 29 untreated children in the test set) and the only ROC-AUC meaningfully above chance (Figure 1). KNN collapsed entirely to predicting the majority class (0% recall on untreated children) even after cross-validated tuning across k and distance-weighting, a known limitation of distance-based voting under severe class imbalance rather than evidence of an absence of signal, since logistic regression detected a real relationship in the same data. Random Forest showed near-chance discrimination (AUC 0.512).

*Table 2-i. Logistic Regression: minority-class F1 and ROC-AUC by setting (test set, n = 273)*

| Setting | F1 (minority class) | ROC-AUC |
| --- | --- | --- |
| Original (class-weighted) | 0.245 | 0.625 |
| Random Oversampling | 0.238 | 0.632 |
| SMOTE | 0.247 | 0.597 |

*Table 2-ii. KNN: minority-class F1 and ROC-AUC by setting (test set, n = 273)*

| Setting | F1 (minority class) | ROC-AUC |
| --- | --- | --- |
| Original (class-weighted) | 0.000 | 0.541 |
| Random Oversampling | 0.171 | 0.517 |
| SMOTE | 0.114 | 0.503 |

*Table 2-iii. Random Forest: minority-class F1 and ROC-AUC by setting (test set, n = 273)*

| Setting | F1 (minority class) | ROC-AUC |
| --- | --- | --- |
| Original (class-weighted) | 0.149 | 0.512 |
| Random Oversampling | 0.179 | 0.530 |
| SMOTE | 0.095 | 0.516 |

Random oversampling and SMOTE were then applied to the training set only, with the test set left untouched for honest evaluation. Results were model-specific rather than uniformly beneficial, as detailed in Tables 2-i, 2-ii, and 2-iii.

Model Performance and Resampling Sensitivity:

- **Logistic Regression (baseline stability):** performance remained stable across all three settings (F1: 0.245 → 0.238 → 0.247; ROC-AUC: 0.597–0.632), demonstrating that its detected relationships are largely invariant to how class imbalance is handled.

- **K-Nearest Neighbours (voting artefact):** substantial F1 gains under random oversampling (0.000 → 0.171) and SMOTE (0.114) confirm its initial zero score was a mechanical artefact of imbalanced neighbour voting rather than an absence of signal. However, ROC-AUC remained close to chance throughout (0.503–0.541), showing the F1 improvement did not come with a corresponding gain in overall discrimination.

- **Random Forest (technique non-uniformity):** showed non-monotonic sensitivity to resampling. Random oversampling improved both F1 (0.149 → 0.179) and AUC (0.512 → 0.530), while SMOTE instead degraded F1 (0.095) at a similar AUC (0.516), illustrating that resampling methods do not act uniformly, even on the same tree-based model.

Threshold Calibration and Feature-Importance Diagnostics

- **Optimal threshold divergence:** Youden's J-optimal decision thresholds (Equation 5) diverged substantially from the default 0.5 for KNN and Random Forest, while remaining close to 0.5 for logistic regression, indicating the default decision boundary is poorly suited to distance- and tree-based models under this level of imbalance.

- **Feature-importance correction:** Random Forest's default (Mean Decrease in Impurity) importance erroneously assigned dominant weight to Age (62.1%), a known artefact of tree-based bias toward continuous variables (Breiman, 2001; Strobl et al., 2007). Permutation importance corrected this, reducing Age to near zero (−0.021) and identifying congenital status as the only feature with a genuinely positive contribution (+0.008). This finding is presented only to explain Random Forest's exclusion, it is not otherwise part of this study's primary modelling.

*Table 3. Hierarchical model comparison, Age Group specification (training set, n = 1,090)*

| Step | LR test p-value (vs. previous) | Significant? | Out-of-sample ROC-AUC |
|---|---|---|---|
| 1. Age Group | N/A (baseline) | — | 0.588 |
| 2. + Gender | 0.0612 | No | 0.582 |
| 3. + Congenital status | 0.0002 | Yes | 0.668 |
| 4. + Wealth quintile | 0.0193 | Yes | 0.634 |
| 5. + Gender × Wealth quintile | 0.0072 | Yes | 0.656 |

Logistic regression was initially fitted with all predictors entered simultaneously (Equation 2). This produced broadly similar important predictors but highlighted the need for the hierarchical approach presented in Section 5.2. The single-model approach does not assess whether each added predictor significantly improves model fit through likelihood ratio tests, does not explicitly test conditional effects or interactions, and does not allow model fit to be compared systematically using AIC/BIC across increasingly complex models.

The hierarchical approach addresses these limitations by testing predictors incrementally and explicitly examining interactions. Most importantly, it identified the Gender × Wealth interaction, revealing that the effect of gender varies across wealth levels, an insight that the single-shot model could not detect because it did not test for interaction effects.

Taken together, the weakest and least stable discriminative performance of the three models, mixed and sometimes worsened response to oversampling, and a feature-importance measure shown to be actively misleading, Random Forest was excluded from the remainder of this study, consistent with methodological guidance favouring interpretable models for this analysis. Logistic regression is carried forward as the primary classifier for all subsequent analysis; KNN is retained for comparison given its informative response to imbalance-handling techniques.

## 5.2 Hierarchical Logistic Regression

Age was modelled categorically (Age Group: Young, Middle, Older), rather than as a continuous variable, following the finding in Section 5.1 that continuous age carried little independent predictive signal once checked against permutation importance. Age Group boundaries were derived from tertiles of the age distribution (approximately ages 9 and 15); this is a data-driven rather than developmentally motivated grouping, discussed further in Section 8. A sequence of nested logistic regression models was then fit on the training set, adding Gender, Congenital status, Wealth quintile, and the Gender × Wealth quintile interaction incrementally, with likelihood ratio (LR) tests comparing each step to the previous one and out-of-sample ROC-AUC evaluated on the held-out test set at every step (Table 3).

Age Group alone showed limited predictive power (AUC = 0.588), while adding Gender did not significantly improve the model ($p = 0.0612$; AUC = 0.582). This suggests that gender alone has limited independent predictive value for treatment receipt in this dataset. Adding Congenital status produced the largest improvement in the modelling sequence (likelihood ratio test, Equation 9; $p = 0.0002$), increasing AUC to 0.668, the highest AUC achieved at any individual step. This indicates that whether the disability was present from birth is the strongest individual predictor of treatment receipt. Adding Wealth quintile was also statistically significant ($p = 0.0193$), although AUC decreased to 0.634 at this step.

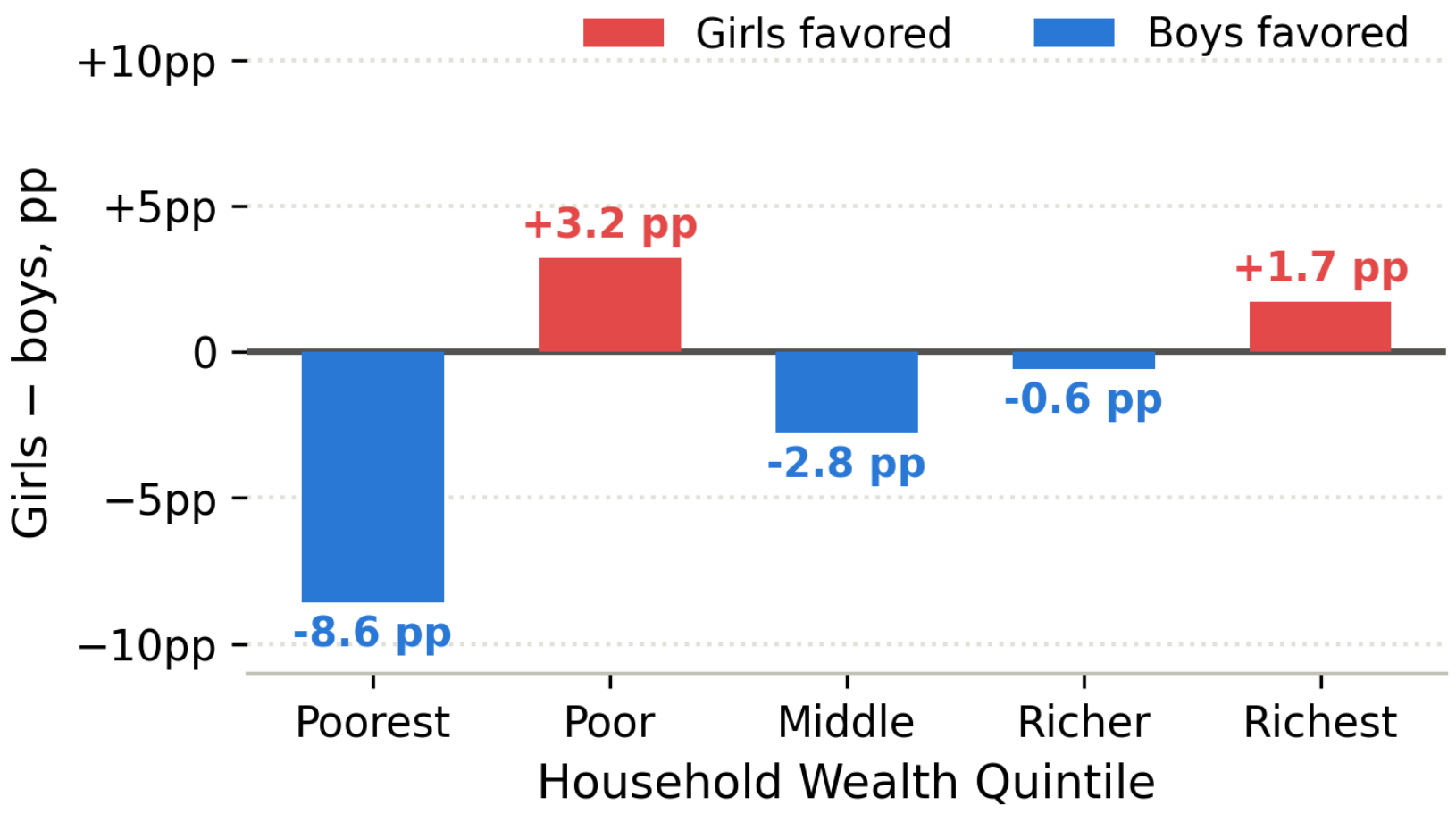

*Figure 2. Gender gap in predicted treatment-receipt (girls minus boys), by household wealth quintile, from the final hierarchical model (Step 5, Section 5.2).*

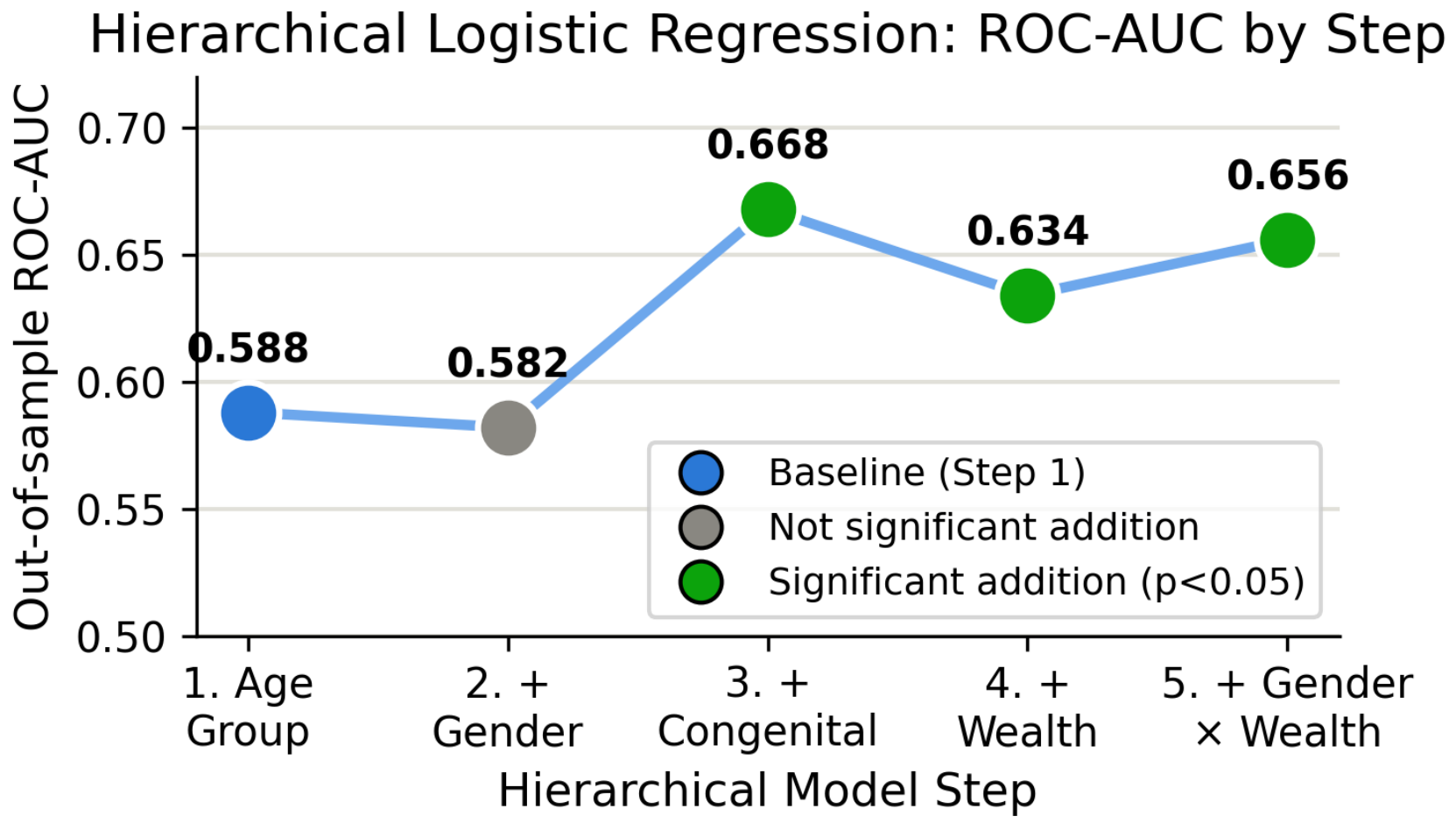

*Figure 3. Out-of-sample ROC-AUC at each step of the hierarchical model (held-out test set).*

The Gender × Wealth quintile interaction was statistically significant ($p = 0.0072$) and increased AUC to 0.656, giving the final model specification (Equation 8). Importantly, this does not indicate a general gender effect: Gender alone was not statistically significant ($p = 0.0612$). Instead, the results suggest that the relationship between wealth and treatment receipt differs by gender.

In practical terms, boys showed relatively similar treatment-receipt likelihood across wealth levels, whereas girls' likelihood varied more substantially with household wealth. This suggests that gender-related differences in treatment access are concentrated among economically disadvantaged households, rather than representing a uniform gender gap across all children (Figure 2).

The highest ROC-AUC in the sequence (0.668) was achieved at Step 3, after adding Congenital status, rather than in the final model. Wealth quintile and the Gender × Wealth interaction were retained based on their statistical significance and substantive interpretability, as they revealed a meaningful gender-by-wealth pattern that the Step 3 model could not capture. Both aspects are reported directly rather than presenting only the version most favourable to the model (Figure 3).

Since this hierarchical model is identified in Table 5 as the study’s final, best-performing classifier, it was checked for the same problem found with KNN in Section 5.1. At the default threshold of 0.5, the model was found to predict “received treatment” for every child in the test set, so no genuinely untreated child, of either gender, was ever correctly identified. This showed that the default threshold was not useful for this model. Youden’s J-optimal threshold (Equation 5), already used for the Section 5.1 classifiers, was then applied to this model as well. A threshold of 0.895 was found to be optimal ($J = 0.268$, Sensitivity = 0.648, Specificity = 0.621), and this is the threshold used in the fairness audit in Section 5.4.

## 5.3 Additional Interaction Testing and Robustness Checks

Beyond the sequence reported in Section 5.2, two additional terms, Sector as a main effect and the Age Group × Sector interaction, were tested but not retained because neither improved on the reported model sequence.

As an additional robustness check, predictors and interactions were also tested individually against the null model, rather than cumulatively. Individual demographic variables showed limited standalone predictive power (e.g., Wealth quintile AUC = 0.521), while the Gender × Wealth quintile interaction alone achieved an AUC of 0.594. Compared with its contribution within the full sequence (Section 5.2, Step 5), this indicates that the Gender × Wealth finding is not solely dependent on one particular model specification, although its effect becomes clearer after accounting for Age Group and Congenital status.

Stratified single-predictor models (Equation 10) further showed that Age was not statistically significant in most subgroups, supporting the conclusion that its relationship with treatment receipt is weak and potentially non-linear rather than a strong, consistent driver. This is consistent with the permutation-importance results in Section 5.1 and Age Group’s modest standalone AUC of 0.588 in Section 5.2. Repeating the analysis using Firth’s penalised regression (Equation 13) produced very similar coefficients, standard errors, and out-of-sample AUCs across subgroups, indicating that these findings were not driven by small-sample instability.

## 5.4 Fairness Audit

Fairness auditing was conducted for logistic regression, the primary classifier carried forward from Section 5.1. KNN is included for reference, though its collapse to majority-class prediction (Section 5.1) limits the interpretability of its fairness metrics.

Logistic regression showed a consistent directional pattern, with higher recall for genuinely untreated girls than boys (80.0% vs. 57.1%). However, Fisher’s exact test of the equalised-odds condition (Equation 12), appropriate given the small subgroup sizes (14–15 genuinely untreated children per gender), found that this difference was not statistically significant ($p = 0.245$).

This result was based on the preliminary logistic regression (Section 5.1) at the default 0.5 threshold. The final hierarchical model (Section 5.2) was found to have the same problem at this threshold: it also predicted the majority class for every child, so the audit was repeated on the hierarchical model instead, using its Youden’s J-optimal threshold ($t = 0.895$; Section 5.2). At this threshold, girls’ recall on genuinely untreated children was 80.0% (12 of 15), and boys’ recall was 42.9% (6 of 14), a gap of 37.1 percentage points, larger than the gap found above (Figure 4). Fisher’s exact test on this result gave $p = 0.060$, closer to the conventional significance level than the $p = 0.245$ found above, though still not below the usual 0.05 cutoff. As the hierarchical model, not the preliminary logistic regression, is the model used as this study’s final model (Table 5), this result is considered the more relevant fairness estimate, and should be read alongside the result above rather than replacing it.

*Table 4. Chi-square tests of association: barrier type by demographic factors*

| Factor | $\chi^2$ | p-value | Cramer's V | Effect size | Significant? |
| --- | --- | --- | --- | --- | --- |
| Gender | 0.194 | 0.907 | 0.037 | Negligible | No |
| Wealth quintile | 26.950 | 0.001 | 0.306 | Medium-to-large | Yes |
| Sector (rural/urban) | 11.118 | 0.004 | 0.278 | Small-to-medium | Yes |
| Congenital status | 1.019 | 0.601 | 0.084 | Negligible | No |

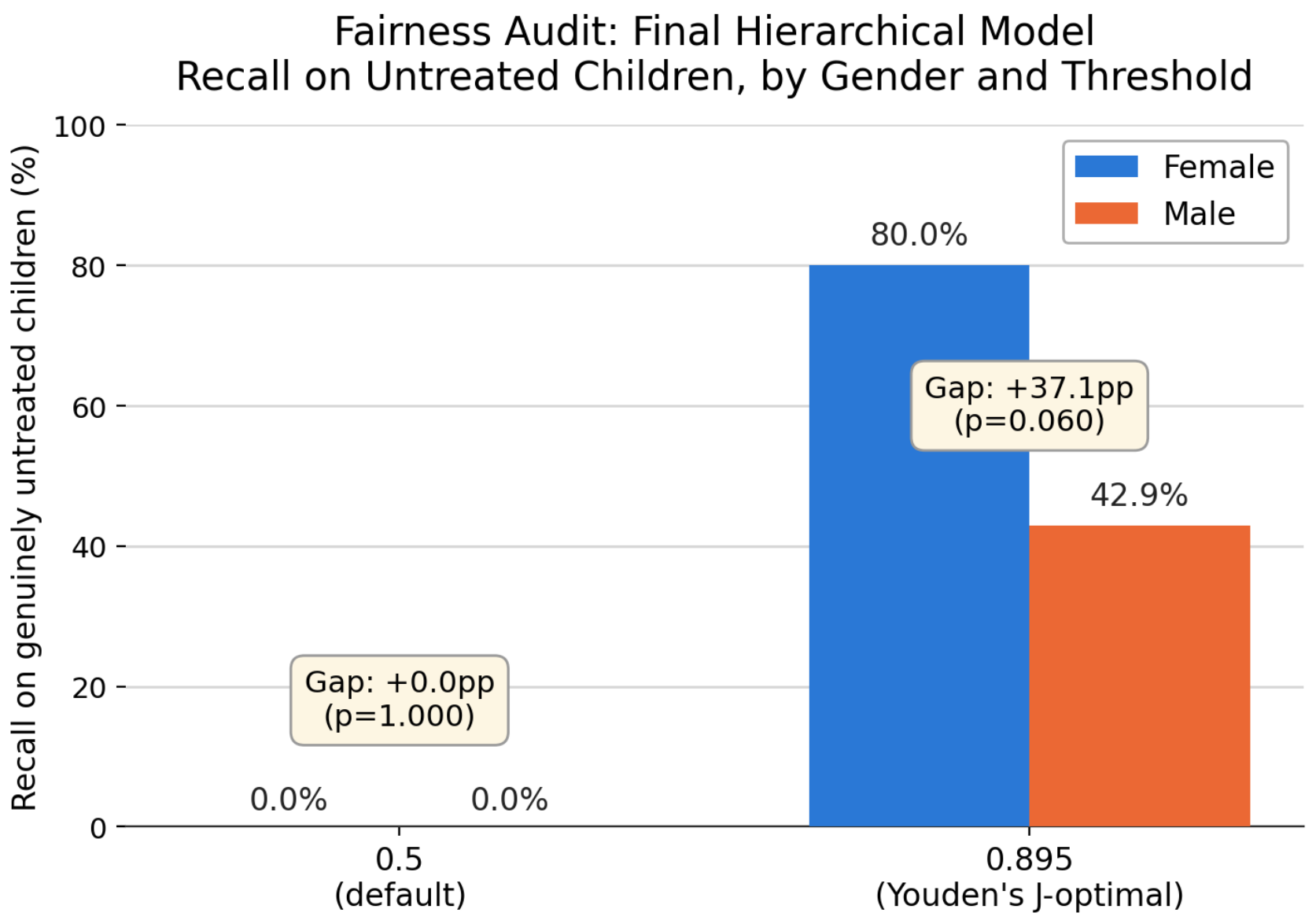

*Figure 4. Fairness audit for the final hierarchical model: recall on untreated children, by gender and decision threshold (0.5 default vs. 0.895 Youden’s J-optimal).*

More broadly, the dataset contains only 144 untreated children, limiting the statistical power to conclusively detect gender-based differences in classifier performance. Therefore, the absence of statistical significance does not necessarily mean that no fairness gap exists. Similarly, KNN’s apparent perfect statistical parity (Equation 11; 0.000 gap) should not be interpreted as evidence of fairness, as the model effectively predicted the majority class for both genders. This highlights the importance of evaluating fairness metrics alongside predictive usefulness, rather than interpreting parity measures in isolation.

## 5.5 Descriptive Barrier-Type Analysis (Untreated Children)

The effect-size thresholds used for Cramer's V (Equation 15) depend on the degrees of freedom involved ($df = \min(\text{rows} - 1, \text{columns} - 1)$). Gender and congenital status each have $df = 1$, where 0.10 is considered a small effect and 0.30 a medium effect. Wealth quintile has $df = 2$, where 0.07 is considered small, 0.21 medium, and 0.35 large. By these thresholds, the effect found for wealth quintile ($V = 0.306$) is judged medium-to-large: it is not just statistically significant, but practically substantial. The effect found for sector ($V = 0.278$) is judged small-to-medium. The effects found for gender ($V = 0.037$) and congenital status ($V = 0.084$) are judged negligible, even if a larger sample made these two factors statistically significant, the underlying relationship would still be considered too weak to matter in practice. This distinguishes statistical significance (whether a real relationship exists at all) from effect size (how much that relationship actually matters), and it confirms that, among untreated children, the specific barrier reported is substantially shaped by wealth and location, but not by gender or congenital status. Among untreated children, barrier type was significantly associated with household wealth and rural/urban location (chi-square tests, Equation 14), but not with gender or congenital status (Table 4).

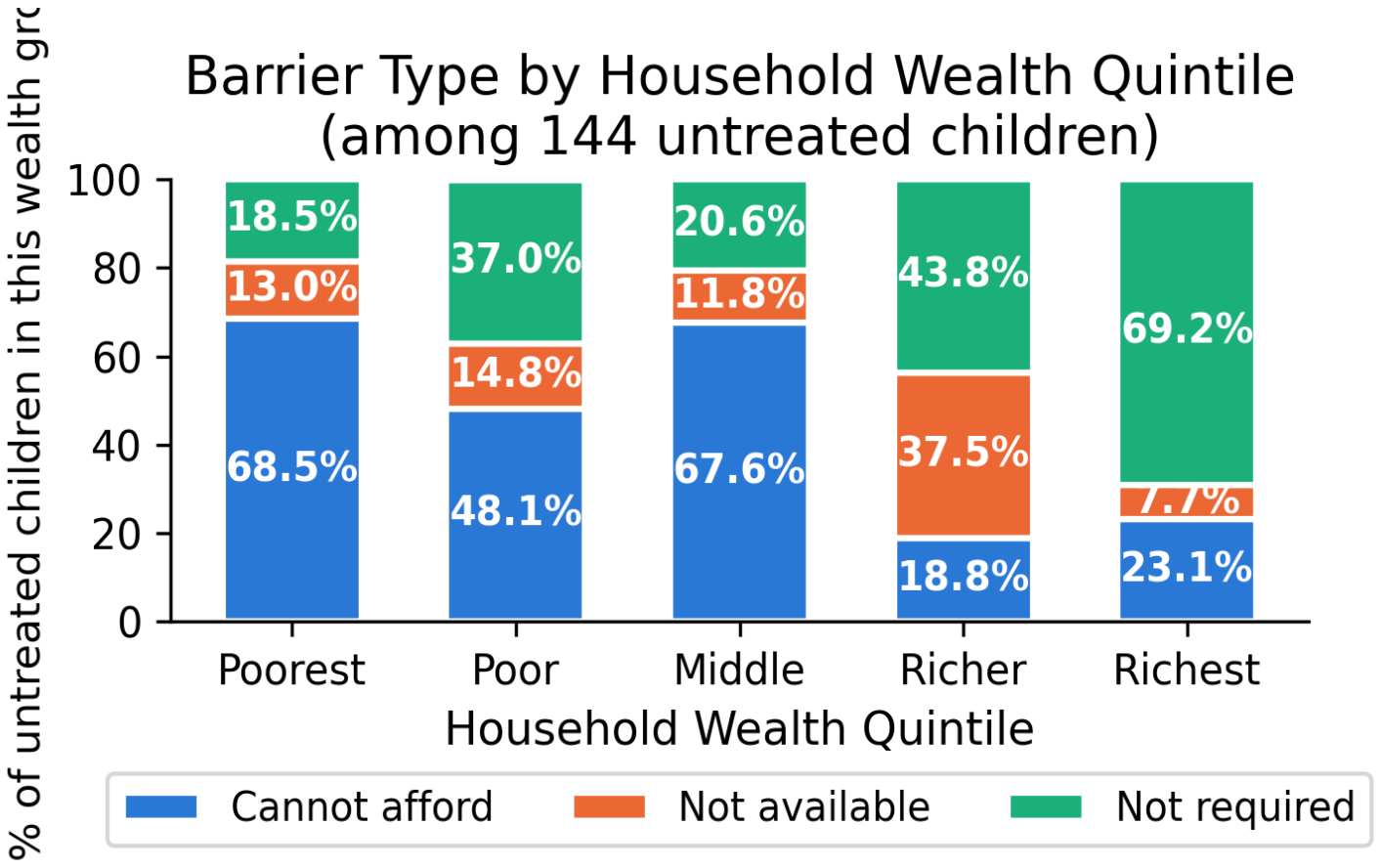

*Figure 5. Barrier type composition by household wealth quintile, among the 144 untreated children.*

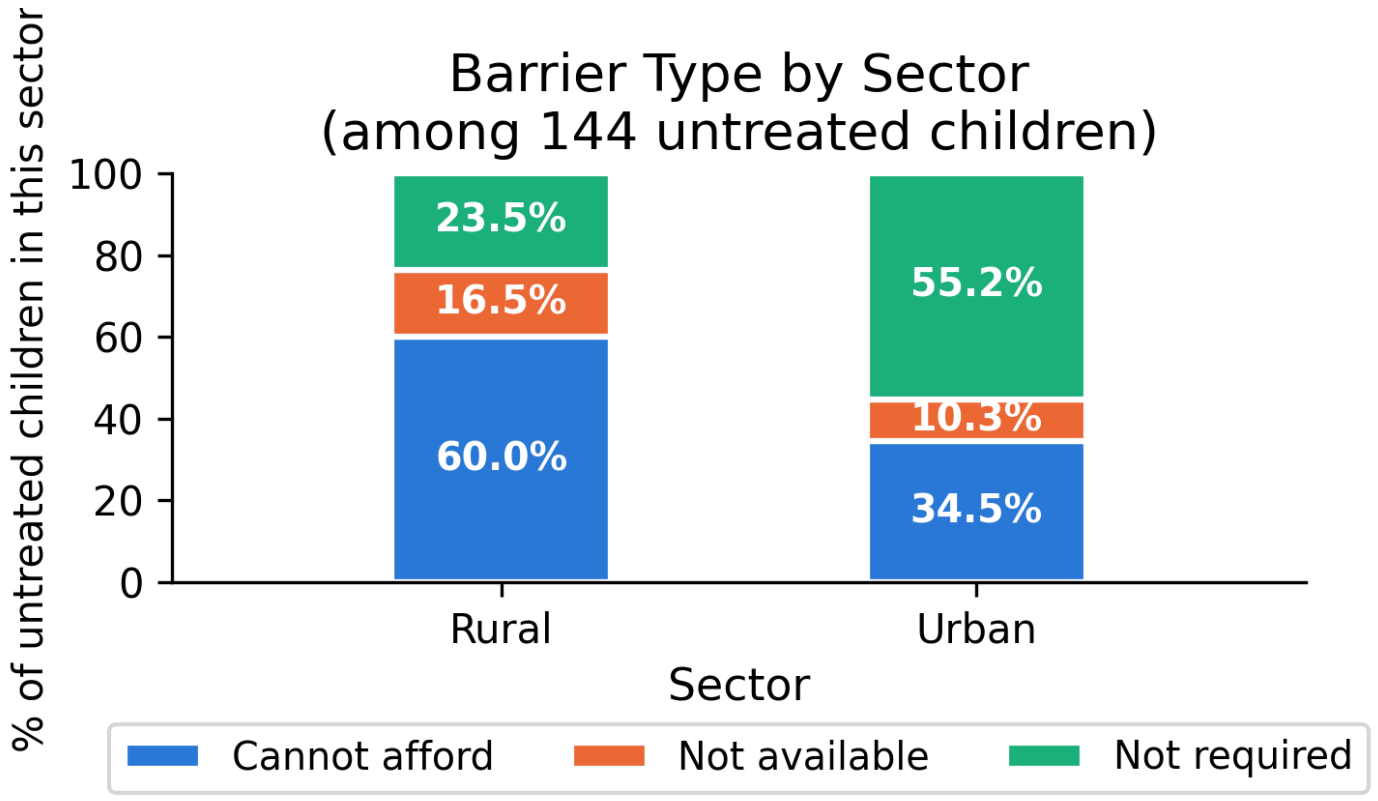

*Figure 6. Barrier type composition by sector (rural/urban), among the 144 untreated children.*

The wealth gradient was striking: 68.5% of the poorest untreated children's barriers were financial (“cannot afford”), compared to 23.1% among the richest, where “not required” became the dominant reason (69.2%) (Figure 5). A similar pattern held for location: 60.0% of rural untreated children cited affordability, compared to 34.5% of urban untreated children, among whom “not required” was more common (55.2%) (Figure 6).

This is a substantively important pattern, congenital status predicts whether a child receives treatment at all, and wealth matters too, though gender’s role there is conditional on wealth rather than a standalone effect (Section 5.2), but among children who do not, the specific reason is explained by wealth and geography, not by gender or congenital status. This indicates two distinct mechanisms operating at different stages of the access pathway, consistent with the availability-accessibility-affordability framework documented by Alrasheed et al. (2024) in a different national context.

*Table 5. Head-to-head comparison: hierarchical logistic regression vs. KNN*

| Criterion | Hierarchical Logistic Regression (final model) | KNN |
| --- | --- | --- |
| ROC-AUC (test set) | 0.656 | 0.541 |
| Predictor structure | Age Group, Gender, Congenital status, Wealth quintile, Gender × Wealth interaction, tested incrementally | All raw features considered jointly via distance; no explicit interaction structure |
| Interpretability | Each term's coefficient, direction, and statistical significance (LR test p-value) directly reported | No interpretable coefficients or significance tests available |
| Tested under oversampling? | Not applicable, evaluated via incremental predictor addition rather than resampling | Yes (Section 5.1): F1 improved substantially (0.000 → 0.171) but AUC did not (0.541 → 0.517) |

# 6. Model Comparison and Evaluation

Section 5.1 compared logistic regression, KNN, and Random Forest using a single preliminary specification of each (continuous Age, no interactions). However, the hierarchical modelling in Section 5.2 subsequently improved on that preliminary logistic regression specification substantially, from AUC 0.625 to 0.656 in its final form, and to 0.668 at its single strongest step, by using Age Group instead of continuous Age and adding the Gender × Wealth interaction.

KNN is therefore compared here against the hierarchical logistic regression model (Section 5.2, Step 5), since that is the actual best-performing and final specification produced by this analysis, rather than the preliminary fit reported in Section 5.1.

As Table 5 summarises, the hierarchical logistic regression model is the clearly stronger choice: its ROC-AUC (0.656) substantially exceeds KNN's best-observed value (0.541, achieved without oversampling, since oversampling improved KNN's F1 but not its AUC, Section 5.1), and it additionally provides statistically tested, directly interpretable coefficients for every included predictor and interaction, which KNN cannot offer by construction. KNN's contribution to this study is better understood as a diagnostic exercise (Section 5.1), confirming that its initial failure reflected class imbalance rather than an absence of signal, than as a competing candidate for the final recommended model.

Random Forest, evaluated in the same preliminary comparison (Section 5.1), is excluded from this head-to-head table for the reasons detailed there: the weakest and least stable performance of the three models, and a demonstrably misleading default feature-importance measure.

# 7. Discussion

Each of the three research objectives set out in Section 1 is revisited here in turn, with an explanation of how the results in Sections 5 and 6 answer it. Not every finding in this study carries equal evidentiary weight, and this distinction is made explicit before discussing each objective in turn: some results are statistically confirmed on reasonably sized samples, while one, the fairness-audit gender gap, is genuinely suggestive rather than confirmed, and is reported as such rather than with unwarranted confidence, and Table 6 summarises these findings by their statistical status before each objective is discussed in turn.

Regarding the objective of classifying whether a child with visual disability received treatment/support at all, and examining descriptively, among children who did not, which barrier type is most common and how this varies by gender, wealth, and location, this objective is addressed in two parts, reflecting the study’s two-stage design. First, Section 5.2 found that congenital status is the strongest individual predictor of treatment receipt, while the effect of wealth is conditional on gender (Gender × Wealth, $p = 0.0072$).

*Table 6. Summary of findings by statistical status*

| Finding | Statistical evidence | Status |
| --- | --- | --- |
| Congenital status predicts treatment-receipt | $p = 0.0002$ (n=1,364); corroborated by permutation importance | Confirmed |
| Household wealth predicts treatment-receipt | $p = 0.0193$ (n=1,364) | Confirmed |
| Gender × Wealth interaction predicts treatment-receipt | $p = 0.0072$ (n=1,364) | Confirmed |
| Gender alone predicts treatment-receipt | $p = 0.0612$ (n=1,364) | Not significant |
| Barrier type varies by wealth (among untreated) | $\chi^2$ $p = 0.001$ (n=144) | Confirmed |
| Barrier type varies by sector (among untreated) | $\chi^2$ $p = 0.004$ (n=144) | Confirmed |
| Barrier type varies by gender or congenital status | $\chi^2$ $p = 0.907$, $p = 0.601$ (n=144) | Confirmed null result |
| Logistic regression outperforms KNN/Random Forest | AUC 0.625 vs. 0.541 vs. 0.512 (test set, n=273) | Observed on this test set |
| Fairness-audit gender gap in classifier reliability | Fisher's exact $p = 0.060$ (final model, Youden-tuned; n=29 untreated); $p = 0.245$ at default threshold (preliminary model) | Suggestive / borderline |

This aligns with machine-learning studies of healthcare uptake in India (Section 2.1) that identify similar socioeconomic and social gradients, and supports the use of intersectional modelling in fairness-aware health AI where predictions may inform resource allocation.

From a practical perspective, financial support for paediatric eye care, such as vouchers, transport subsidies, or insurance benefits, could be prioritised for girls from lower-wealth households, rather than applying uniform eligibility criteria. School-based screening programmes such as Rashtriya Bal Swasthya Karyakram could similarly prioritise follow-up for this group.

Second, Section 5.5 found that among children who did not receive treatment, the specific barrier reported was associated with household wealth and rural/urban location, rather than gender or congenital status. This distinction is important: the factors associated with whether a child receives treatment differ from those associated with why an untreated child did not receive it. Consequently, interventions addressing the initial treatment-access gap may require targeted support for economically disadvantaged girls, while interventions for already-identified untreated children should focus more directly on affordability and rural service availability.

Regarding the objective of comparing classification approaches for predicting treatment-receipt status, and assessing what the comparison reveals about the structure of the data, rather than differing only in raw accuracy, the classifiers tested in Sections 5.1–5.2 differed in what structure of the data they were able to detect at all. Logistic regression and the hierarchical sequence surfaced a genuinely non-additive feature, the Gender × Wealth interaction, that neither Gender nor Wealth alone revealed, and that Random Forest's default output would not have surfaced either, given its own feature-importance measure was shown to be unreliable in this dataset. This indicates the data's true structure is comparatively simple, conditional, and better captured by a deliberately interaction-tested model than by a more complex algorithm applied without that same scrutiny.

On the linear-versus-non-linear question specifically, Age was the only continuous predictor in this study; Gender, Wealth quintile, Sector, and Congenital status were all categorical, and dummy-coding already allows their effects to vary freely by category without any linearity assumption. Age itself carried little independent signal as a continuous predictor (Section 5.1), and stratified single-predictor models confirmed its relationship with treatment receipt is weak and potentially non-linear rather than a consistent linear driver (Section 5.3), this is why it was re-expressed as a categorical Age Group for the hierarchical sequence in Section 5.2, rather than assumed to have a straightforward linear effect.

*Table 7. Comparison of significant structural factors across this study and related Indian health-data research*

| Study | Population / Outcome | Wealth significant? | Gender significant? | Sector significant? |
| --- | --- | --- | --- | --- |
| This study | Children with visual disability; treatment-receipt | Yes ($p=0.0193$) | Only combined with wealth ($p=0.0072$) | Not retained in final model |
| Mirza et al. (2025) | All ages, all disabilities; disability likelihood | Yes | Yes | Yes |
| Lee et al. (2025a) | Adults (LASI); healthcare utilisation/unmet need | Yes (by caste/SES) | Not the focus (caste/SES-focused) | Not reported |
| Tanveer et al. (2026) | Women; breast cancer screening uptake | Yes (with education, autonomy) | N/A (single-gender sample) | Not reported |

KNN tells a different part of the story about the comparison. Its early tendency to simply predict that every child had received treatment (Section 5.1) turned out to be tied to how the imbalanced data was originally handled, not to an absence of any real pattern: once the training data was rebalanced, KNN began correctly flagging more untreated children, and its F1 score rose substantially (0.000 to 0.171). Even so, KNN’s overall ability to tell treated and untreated children apart stayed close to chance level across every setting tested (Section 5.1). In practical terms, rebalancing changed which children KNN flagged, but it did not give KNN the ability to pick up on the Gender × Wealth pattern that logistic regression found, because KNN has no built-in way to test how two factors combine; it can only judge how similar one child looks to its nearest neighbours.

It is also worth noting that the Gender × Wealth pattern only reached statistical significance once Age Group, Gender, and Congenital status were already included in the model (Step 5, Section 5.2). Tested entirely on its own, it still showed meaningful predictive value (Section 5.3), so the pattern is a genuine feature of the data rather than an artefact of one specific model, though it comes through most clearly once the other factors are already accounted for.

To assess whether classification accuracy for treatment-receipt status differs between male and female children, and whether any gap found is statistically distinguishable from chance given the sample size, a fairness audit was carried out in Section 5.4. When the study's final hierarchical model was evaluated at its Youden's J-optimal threshold, a gap of 37.1 percentage points was found (80.0% recall for girls versus 42.9% for boys), and this was judged borderline by Fisher's exact test ($p = 0.060$) – closer to significance than the $p = 0.245$ found when the same audit was run on the preliminary logistic regression (Section 5.1) at the default threshold. Neither result should be treated as definitive: with only 14–15 genuinely untreated children per gender, the test is statistically underpowered, so a real gap of this size could easily go undetected by chance. This result is therefore best read alongside the Indian fairness-auditing literature (Section 2.1), where fairness gaps by caste and socioeconomic status have already been confirmed in similar health-related ML models using much larger samples. This audit is best seen as a proof of concept that larger, better-powered studies could build on, rather than as a definitive assessment on its own. Combining multiple rounds of the NSS, or linking survey data to programme records such as RBSK screening and referral data, would increase the number of untreated children available and allow a more statistically powerful fairness audit to be run in future work. Until such data becomes available, gender-based fairness in this area should be treated as an open question requiring ongoing monitoring, rather than one that has already been settled.

Although treatment receipt is examined here rather than the likelihood of disability studied by Mirza et al., both analyses identify similar structural factors, household wealth, rural/urban sector, and gender, as important, despite using different outcomes and methods.

Wealth was significant in both studies (Section 5.2 here; Mirza et al.’s multivariable analysis). Sector showed a different pattern: it was significant in Mirza et al.’s analysis and in this study’s descriptive barrier-type analysis (Section 5.5), but did not improve the final treatment-receipt model once wealth and the other factors were already included (Section 5.3; Table 7). Gender was significant in Mirza et al.’s analysis and, in this study, was significant in combination with wealth (Section 5.2). Two different studies, using different methods, reaching the same conclusion about wealth is unlikely to be a coincidence produced by one particular model. It more likely reflects a genuine, persistent pattern of disability-related inequality in the data, rather than a result produced by one specific modelling approach.

However, this should be interpreted as convergent evidence of the broader importance of these factors, rather than a direct replication, because the two studies examine different outcomes.

The comparison with previous studies is necessarily qualitative rather than a direct quantitative benchmark, because the studies examine different outcomes, populations, and covariates. Its main value is showing that household wealth consistently emerges as an important factor across Indian health-access research, while gender appears more context-dependent. In this study, gender was significant only through its interaction with wealth, indicating that its relevance to treatment receipt is conditional rather than a universal independent effect.

Potential bias mechanisms in survey-based health AI are also highlighted here. Because the NSS data are cross-sectional and household-reported, children whose disabilities are unrecognised or unreported are not captured, while the “not required” category may reflect caregiver or provider under-prioritisation rather than objective clinical need. The observed wealth and gender patterns may therefore reflect existing access inequalities embedded in the data rather than bias introduced by the modelling process. This supports complementing survey-based analysis with prospective studies that follow children identified through screening and capture household decisions, service availability, and cost barriers more directly.

Methodologically, the value of using complementary modelling and validation approaches is demonstrated here. Random Forest initially emphasised Age, but permutation importance provided a more reliable assessment of its contribution. Firth’s penalised regression confirmed that subgroup findings were not driven by small-sample instability, while testing multiple imbalance-handling approaches helped clarify that KNN’s apparent performance was largely due to majority-class prediction rather than genuine predictive ability.

Taken together, these results indicate that whether a child with visual disability in India receives treatment depends primarily on congenital status and gender, with wealth’s influence on this outcome concentrated specifically among girls, while among children who do not receive treatment, the barrier faced is explained by wealth and geography rather than gender. Two contributions follow from this discussion. The practical one: because wealth’s link to treatment receipt is concentrated among girls, closing that gap means targeting economically disadvantaged girls specifically, while for children already known to be untreated, addressing affordability directly for poorer and rural families is the more relevant fix. The methodological one: feature-importance, coefficient-estimation, and imbalance-handling methods should be compared against each other rather than relied on individually, especially for the small, imbalanced subgroups common in equity-focused health research.

# 8. Limitation

Several limitations affect the interpretation of these findings. Cause of disability is recorded only as four broad categories (disease, burn, injury other than burn, other) rather than specific clinical diagnoses, so condition-level analysis is precluded. The dataset is also cross-sectional, so the associations reported here should be interpreted as predictive rather than causal. Data collection relies on household informant report, which introduces potential recall and social-desirability bias, a limitation also acknowledged by Mirza et al. (2025).

Sample-size and measurement constraints add further caveats. Because the fairness audit’s equalised-odds comparison relies on only 14 to 15 genuinely untreated children per gender, its non-significant results are best read as inconclusive given the limited sample size, rather than as evidence that no disparity exists. Household wealth is proxied by per-capita consumption expenditure, a standard but imperfect measure of socioeconomic status in Indian survey research. State/region was also excluded as a predictor given the dimensionality it would add relative to sample size, so regional variation in access is not captured.

Finally, the Age Group categories (Young, Middle, Older) were created by splitting the sample into three equal-sized groups by age, not by any clinically or developmentally meaningful stage. The resulting cut-points, roughly age 9 and age 15, simply reflect how this particular sample happened to divide, and should be read with that in mind.

# Appendix A. Classifier Training, Fairness Audit, and Descriptive Analysis

Source notebook: STEM_Research_Project_6.ipynb. Cells are reproduced in their original order.

**#  Load Data Files**

```python
import pandas as pd

# ---------------------------------------------------------------------------
# 1. LOAD THE THREE FILES
# ---------------------------------------------------------------------------
block3 = pd.read_csv("/content/Block_3_Level _2.csv")   # person-level
block4 = pd.read_csv("/content/Block 4 Level 3.csv")    # household-level
block52 = pd.read_csv("/content/Block 5_2 Level 6.csv")   # person-level, disability detail
print("Raw row counts:")
print(f"  Block 3  (person demographics): {len(block3):,}")
print(f"  Block 4  (household economic):  {len(block4):,}")
print(f"  Block 5.2 (disability detail):  {len(block52):,}")

# ---------------------------------------------------------------------------
# 2. STANDARDISE KEY COLUMNS BEFORE MERGING
# ---------------------------------------------------------------------------
for df, name in [(block3, "block3"), (block4, "block4"), (block52, "block5_2")]:
    df["HHID"] = df["HHID"].astype(str).str.strip()
block3["Person_Srl_No"] = block3["Person_Srl_No"].astype(str).str.strip()
block52["Srl_col1block_5"] = block52["Srl_col1block_5"].astype(str).str.strip()
# ---------------------------------------------------------------------------
# 3. SANITY CHECK: do the person-serial numbers actually line up?
# ---------------------------------------------------------------------------
check = block52[["HHID", "Srl_col1block_5"]].merge(
    block3[["HHID", "Person_Srl_No"]],
    left_on=["HHID", "Srl_col1block_5"],
    right_on=["HHID", "Person_Srl_No"],
    how="left",
    indicator=True,
)
unmatched = (check["_merge"] == "left_only").sum()
print(f"\nBlock 5.2 rows matches with HH/person in Block 3. Unmatched %: {unmatched:,} "
      f"({unmatched / len(block52):.1%})")
print("If this is more than a few percent, stop and check the serial-number "
      "columns before proceeding -- something is misaligned.")
# ---------------------------------------------------------------------------
# 4. MERGE STEP 1: Block 5.2 (disability) + Block 3 (person demographics)
# ---------------------------------------------------------------------------
merged = block52.merge(
    block3,
    left_on=["HHID", "Srl_col1block_5"],
    right_on=["HHID", "Person_Srl_No"],
    how="left",
    suffixes=("", "_b3"),
)
print(f"\nAfter merging Block 5.2 + Block 3: {len(merged):,} rows "
      f"(should equal Block 5.2's {len(block52):,} rows -- a left join "
      f"should never add or lose rows)")

# Drop duplicate identifier columns that came in from block3
dupe_cols = [c for c in merged.columns if c.endswith("_b3")]
merged = merged.drop(columns=dupe_cols)
# ---------------------------------------------------------------------------
# 5. MERGE STEP 2: + Block 4 (household economic data)
# ---------------------------------------------------------------------------
block4_cols = [
    "HHID", "Household_size", "Religion", "Social_group", "Land_possessed",
```

```python
    "Usual_monthly_consumer_expenditu",
]
merged = merged.merge(block4[block4_cols], on="HHID", how="left")

print(f"After merging + Block 4: {len(merged):,} rows "
      f"(should still equal {len(block52):,} -- Block 4 is one row per "
      f"household, so this should not create duplicates)")

# ---------------------------------------------------------------------------
# 6. CHECK FOR UNEXPECTED DUPLICATION
# ---------------------------------------------------------------------------

if len(merged) != len(block52):
    print("\n*** WARNING: row count changed after merging. This usually "
          "means Block 3 or Block 4 has duplicate HHID/person-serial "
          "combinations. Investigate before continuing. ***")
else:
    print("\nRow count confirmed stable across all merges. Good.")

# ---------------------------------------------------------------------------
# 7. DERIVE MONTHLY PER-CAPITA EXPENDITURE (MPCE) -- your wealth proxy
# ---------------------------------------------------------------------------
merged["mpce"] = (
    merged["Usual_monthly_consumer_expenditu"] / merged["Household_size"]
)
merged["wealth_quintile"] = pd.qcut(
    merged["mpce"], 5,
    labels=["Poorest", "Poor", "Middle", "Richer", "Richest"],
)

# ---------------------------------------------------------------------------
# 8. QUICK LOOK AT THE FINAL MERGED FILE
# ---------------------------------------------------------------------------
key_cols = [
    "HHID", "Srl_col1block_5", "Gender", "Age", "Marital_status",
    "Highest_level_education", "Whether_the_parents_are_blood_re",
    "Sector", "StateCode", "DistrictCode", "wealth_quintile",
    "Category_of_disability", "Having_the_disability_from_birth",
    "treatment_taken_undergoing_treat",
]
print("\nPreview of merged dataset:")
print(merged[key_cols].head())
print(f"\nMissing values per key column:")
print(merged[key_cols].isna().sum())
# ---------------------------------------------------------------------------
# 9. SAVE THE MERGED FILE
# ---------------------------------------------------------------------------
merged.to_csv("nss_merged_disability_dataset.csv", index=False)
print("\nSaved merged dataset to nss_merged_disability_dataset.csv")



# ---------------------------------------------------------------------------
# Block 5.2 -- Disability detail variables (VISUAL DISABILITY SUB-SCHEDULE)
# ---------------------------------------------------------------------------
# Item 3: Cause of disability
CAUSE_OF_DISABILITY = {
    1: "Disease",
    2: "Other than disease, due to burn",
    3: "Other than disease, due to injury other than burn",
    9: "Others",
}
```

```python
# Item 4: Category of disability = SEVERITY OF VISUAL IMPAIRMENT
# (NOT a "which disability type" variable -- this whole file is already
# visual disability only)
CATEGORY_OF_DISABILITY_VISUAL_SEVERITY = {
    1: "No light perception",
    2: "Light perception, cannot count fingers up to 3 feet, normally uses spectacles",
    3: "Light perception, cannot count fingers up to 3 feet, normally does not use spectacles",
    4: "Light perception, cannot count fingers 3 to 10 feet, normally uses spectacles",
    5: "Light perception, cannot count fingers 3 to 10 feet, normally does not use spectacles",
}
# Confirmed: 1 = Yes (from birth), 2 = No, 3 = Not known
DISABILITY_FROM_BIRTH = {
    1: "Yes",
    2: "No",
    3: "Not known",
}

# Whether the disability commenced during the last 365 days
# (only asked/relevant for those NOT disabled from birth)
DISABILITY_COMMENCED_LAST_365_DAYS = {
    1: "Yes",
    2: "No",
}

PARENTS_BLOOD_RELATED = {
    1: "Yes",
    2: "No",
    3: "Not known",
}
# Item 9: Place of occurrence (for disability acquired after birth)
PLACE_OF_OCCURRENCE = {
    1: "At workplace",
    2: "On road",
    3: "At home",
    9: "At other places",
}
# Item 10: Whether treatment taken / undergoing treatment
TREATMENT_STATUS = {
    1: "Yes, taken: consulting doctor",
    2: "Yes, taken: otherwise",
    3: "Yes, undergoing treatment: consulting doctor",
    4: "Yes, undergoing treatment: otherwise",
    5: "Attending special school/special therapy",
    6: "No: cannot afford",
    7: "No: not available",
    8: "No: not required",
    9: "Not known",
}
# Item 11: Whether aid/appliance advised
AID_APPLIANCE_ADVISED = {
    1: "Yes: acquired",
    2: "Not acquired: cannot afford",
    3: "Not acquired: not available",
    4: "Not acquired: others",
    5: "No (not advised)",
}
# Item 12: Type of aid/appliance (visual disability specific)
TYPE_AID_APPLIANCE = {
    1: "High powered glasses",
    2: "Contact lens",
    3: "Smart cane",
    4: "Regular cane (e.g. white cane)",
    5: "Other cane",
    9: "Others",
```

```python
}
# Item 13: How aid/appliance acquired
HOW_AID_APPLIANCE_ACQUIRED = {
    1: "Purchased",
    2: "Assistance from government",
    3: "Assistance from non-government organisation",
    9: "Others",
}
AID_APPLIANCE_REGULARLY_USED = {
    1: "Yes",
    2: "No",
}
# Item 15: Extent of personal assistance required in daily activities
EXTENT_ASSISTANCE_DAILY_ACTIVITIES = {
    1: "Always",
    2: "Sometimes",
    3: "Not required",
}
# ---------------------------------------------------------------------------
# Block 3 -- Person demographic variables
# ---------------------------------------------------------------------------
GENDER = {
    1: "Male",
    2: "Female",
    3: "Transgender",
}
MARITAL_STATUS = {
    1: "Never married",
    2: "Currently married",
    3: "Widowed",
    4: "Divorced/separated",
}
HIGHEST_LEVEL_EDUCATION = {
    1: "Not literate",
    2: "Literate without any schooling",
    3: "Literate without formal schooling: through NFEC",
    4: "Literate without formal schooling: through TLC/AEC",
    5: "Literate without formal schooling: others",
    6: "Literate with formal schooling: below primary",
    7: "Literate with formal schooling: primary",
    8: "Literate with formal schooling: upper primary/middle",
    # NOTE: code 09 not listed in source -- verify against original document
    10: "Literate with formal schooling: secondary",
    11: "Literate with formal schooling: higher secondary",
    12: "Diploma/certificate course (up to secondary)",
    13: "Diploma/certificate course (higher secondary)",
    14: "Diploma/certificate course (graduation & above)",
    15: "Graduate",
    16: "Post graduate and above",
}
HIGHEST_LEVEL_TECHNICAL_EDUCATION = {
    1: "No technical education",
    2: "Technical degree: agriculture",
    3: "Technical degree: engineering/technology",
    4: "Technical degree: medicine",
    5: "Technical degree: crafts",
    6: "Technical degree: other subjects",
    7: "Technical diploma/certificate (below graduate): agriculture",
    8: "Technical diploma/certificate (below graduate): engineering/technology",
    9: "Technical diploma/certificate (below graduate): medicine",
    10: "Technical diploma/certificate (below graduate): crafts",
    11: "Technical diploma/certificate (below graduate): other subjects",
    12: "Technical diploma/certificate (graduate & above): agriculture",
    13: "Technical diploma/certificate (graduate & above): engineering/technology",
    14: "Technical diploma/certificate (graduate & above): medicine",
```

```python
    15: "Technical diploma/certificate (graduate & above): crafts",
    16: "Technical diploma/certificate (graduate & above): other subjects",
}
def decode(series, mapping):
    """Convenience wrapper: series.map(mapping) with a safety check that
    warns about any codes present in the data but missing from the mapping."""
    unmapped = set(series.dropna().unique()) - set(mapping.keys())
    if unmapped:
        print(f"WARNING: values {unmapped} found in data but not in the "
              f"codebook mapping -- check for missing/incorrect codes.")
    return series.map(mapping)


# ---------------------------------------------------------------------------
# 10. FILTER TO CHILDREN (age <= 18)
# ---------------------------------------------------------------------------

print(f"Rows before age filter: {len(merged):,}")
children = merged[merged["Age"] <= 18].copy()
print(f"Rows after filtering to Age <= 18: {len(children):,} "
      f"({len(children) / len(merged):.1%} of the visual-disability sample)")

# ---------------------------------------------------------------------------
# 11. DECODE NUMERIC CODES INTO READABLE LABELS
# ---------------------------------------------------------------------------

children["gender_label"] = decode(children["Gender"], GENDER)
children["marital_status_label"] = decode(children["Marital_status"], MARITAL_STATUS)
children["education_label"] = decode(children["Highest_level_education"],
HIGHEST_LEVEL_EDUCATION)
children["blood_related_label"] = decode(children["Whether_the_parents_are_blood_re"],
PARENTS_BLOOD_RELATED)
children["from_birth_label"] = decode(children["Having_the_disability_from_birth"],
DISABILITY_FROM_BIRTH)
children["severity_label"] = decode(children["Category_of_disability"],
CATEGORY_OF_DISABILITY_VISUAL_SEVERITY)
children["treatment_status_label"] = decode(children["treatment_taken_undergoing_treat"],
TREATMENT_STATUS)

# ---------------------------------------------------------------------------
# 12. COLLAPSE THE 9-CATEGORY OUTCOME INTO 5 ANALYTICALLY MEANINGFUL GROUPS
# ---------------------------------------------------------------------------

BARRIER_GROUP_MAP = {
    1: "Received treatment/support",   # taken: consulting doctor
    2: "Received treatment/support",   # taken: otherwise
    3: "Received treatment/support",   # undergoing: consulting doctor
    4: "Received treatment/support",   # undergoing: otherwise
    5: "Received treatment/support",   # attending special school/therapy
    6: "Cannot afford",
    7: "Not available",
    8: "Not required",
    9: "Not known",
}

children["barrier_group"] = children["treatment_taken_undergoing_treat"].map(BARRIER_GROUP_MAP)

print("\nDistribution of collapsed outcome variable (barrier_group):")
print(children["barrier_group"].value_counts())
print("\nAs percentages:")
print((children["barrier_group"].value_counts(normalize=True) * 100).round(1))
```

```python
# ---------------------------------------------------------------------------
# 13. HANDLE "NOT KNOWN" CONGENITAL STATUS
# ---------------------------------------------------------------------------

not_known_count = (children["Having_the_disability_from_birth"] == 3).sum()
print(f"\nRows with 'not known' congenital status: {not_known_count:,} "
      f"({not_known_count / len(children):.1%} of children) -- excluding "
      f"these from the modeling dataset below.")

children_model_ready = children[children["Having_the_disability_from_birth"] != 3].copy()

# Also drop rows where the outcome itself is "Not known" (barrier_group),
# for the same reason -- not a real category to predict.
before = len(children_model_ready)
children_model_ready = children_model_ready[children_model_ready["barrier_group"] != "Not known"]
print(f"Additionally excluded {before - len(children_model_ready):,} rows "
      f"where the outcome (barrier_group) itself was 'Not known'.")
print(f"\nFinal modeling-ready sample size: {len(children_model_ready):,}")

# ---------------------------------------------------------------------------
# 14. CHECK FOR CLASS IMBALANCE IN THE FINAL OUTCOME
# ---------------------------------------------------------------------------
print("\nFinal barrier_group distribution (modeling-ready data):")
print(children_model_ready["barrier_group"].value_counts())

# ---------------------------------------------------------------------------
# 15. SAVE THE CHILD, MODELING-READY DATASET
# ---------------------------------------------------------------------------
children_model_ready.to_csv("nss_children_visual_disability_model_ready.csv", index=False)
print("\nSaved to nss_children_visual_disability_model_ready.csv")


# ---------------------------------------------------------------------------
# STEP A: BUILD BINARY TARGET + PREPARE FEATURES FOR MODELLING
# ---------------------------------------------------------------------------
# Input: children_model_ready (from the previous filtering/decoding step)

from sklearn.model_selection import train_test_split
from sklearn.preprocessing import StandardScaler, OneHotEncoder
from sklearn.compose import ColumnTransformer

# ---------------------------------------------------------------------------
# 1. BUILD THE BINARY TARGET
# ---------------------------------------------------------------------------
# 1 = received treatment/support, 0 = did not (any barrier type)

children_model_ready["treatment_received"] = (
    children_model_ready["barrier_group"] == "Received treatment/support"
).astype(int)

print("Binary target distribution:")
print(children_model_ready["treatment_received"].value_counts())
print((children_model_ready["treatment_received"].value_counts(normalize=True) * 100).round(1))

# ---------------------------------------------------------------------------
# 2. SELECT FEATURES
# ---------------------------------------------------------------------------

feature_cols = ["gender_label", "wealth_quintile", "Sector", "from_birth_label", "Age"]
```

```python
# ---------------------------------------------------------------------------
# 2a. HANDLE RARE GENDER CATEGORIES BEFORE SPLITTING
# ---------------------------------------------------------------------------

gender_counts = children_model_ready["gender_label"].value_counts()
print("Gender distribution in full modelling sample:")
print(gender_counts)

RARE_GENDER_THRESHOLD = 10  # groups smaller than this can't be reliably
                             # modelled or fairness-audited
rare_genders = gender_counts[gender_counts < RARE_GENDER_THRESHOLD].index.tolist()

if rare_genders:
    n_excluded = children_model_ready["gender_label"].isin(rare_genders).sum()
    print(f"\nExcluding {n_excluded} record(s) with gender categor{'y' if len(rare_genders)==1 
else 'ies'} "
          f"{rare_genders} -- too few observations ({RARE_GENDER_THRESHOLD} minimum) "
          f"for reliable classification or fairness auditing. This is reported "
          f"as an explicit limitation, not a silent exclusion.")
    children_model_ready = children_model_ready[
        ~children_model_ready["gender_label"].isin(rare_genders)
    ].copy()

X = children_model_ready[feature_cols].copy()
y = children_model_ready["treatment_received"]

# Recode Sector's numeric code into a readable label for clarity
# (1 = Rural, 2 = Urban -- standard NSS convention; verify against your
# codebook before trusting this if not already confirmed)
X["Sector"] = X["Sector"].map({1: "Rural", 2: "Urban"})

print("\nFeature preview:")
print(X.head())
print("\nMissing values per feature (should be 0 -- these were already "
      "cleaned in the previous step):")
print(X.isna().sum())
# ---------------------------------------------------------------------------
# 3. TRAIN/TEST SPLIT (stratified to preserve the 89/11 class balance)
# ---------------------------------------------------------------------------
X_train, X_test, y_train, y_test = train_test_split(
    X, y, test_size=0.2, random_state=42, stratify=y
)

print(f"\nTrain set: {len(X_train):,} rows "
      f"({y_train.mean():.1%} received treatment)")
print(f"Test set:  {len(X_test):,} rows "
      f"({y_test.mean():.1%} received treatment)")
print("Both splits should show a very similar % -- stratification working correctly.")
# ---------------------------------------------------------------------------
# 4. PREPROCESSING PIPELINE
# ---------------------------------------------------------------------------
numeric_features = ["Age"]
categorical_features = ["gender_label", "wealth_quintile", "Sector", "from_birth_label"]
preprocessor = ColumnTransformer([
    ("num", StandardScaler(), numeric_features),
    ("cat", OneHotEncoder(handle_unknown="ignore", drop="if_binary"), categorical_features),
])
# Fit on training data only, then transform both -- avoids leaking test-set
# information into the scaling/encoding step
X_train_processed = preprocessor.fit_transform(X_train)
X_test_processed = preprocessor.transform(X_test)
```

```python
print(f"\nProcessed feature matrix shape: "
      f"train {X_train_processed.shape}, test {X_test_processed.shape}")
print("(Column count reflects Age + one-hot columns for gender/wealth/"
      "sector/congenital status)")
# ---------------------------------------------------------------------------
# 5. KEEP THE GENDER LABEL ALONGSIDE THE TEST SET, FOR THE FAIRNESS AUDIT
# ---------------------------------------------------------------------------
gender_test = X_test["gender_label"].reset_index(drop=True)
y_test_reset = y_test.reset_index(drop=True)
print("\nGender distribution in test set (for later fairness auditing):")
print(gender_test.value_counts())

print("\nStep A complete. Ready for model training "
      "(X_train_processed, X_test_processed, y_train, y_test, gender_test).")


# ---------------------------------------------------------------------------
# STEP B/C: TRAIN THE THREE CLASSIFIERS
# ---------------------------------------------------------------------------
# Input: X_train_processed, X_test_processed, y_train, y_test (from Step A)

from sklearn.neighbors import KNeighborsClassifier
from sklearn.linear_model import LogisticRegression
from sklearn.ensemble import RandomForestClassifier
from sklearn.model_selection import GridSearchCV

# ---------------------------------------------------------------------------
# 1. LOGISTIC REGRESSION -- interpretable baseline
# ---------------------------------------------------------------------------
logreg = LogisticRegression(class_weight="balanced", max_iter=1000, random_state=42)
logreg.fit(X_train_processed, y_train)

logreg_pred = logreg.predict(X_test_processed)
logreg_proba = logreg.predict_proba(X_test_processed)[:, 1]  # prob of "received treatment"

print("Logistic regression trained.")

# ---------------------------------------------------------------------------
# 2. KNN -- comparison model, with k tuned via cross-validation
# ---------------------------------------------------------------------------

knn_param_grid = {
    "n_neighbors": range(3, 21, 2),  # odd values avoid ties
    "weights": ["uniform", "distance"],  # 'distance' weights closer
                                          # neighbors more heavily -- helps
                                          # prevent collapse to majority
                                          # class on imbalanced data
}
knn_grid = GridSearchCV(
    KNeighborsClassifier(),
    knn_param_grid,
    cv=5,
    scoring="f1",  # F1 for the positive class (received treatment = 1)
)
knn_grid.fit(X_train_processed, y_train)
knn = knn_grid.best_estimator_

print(f"KNN trained. Best parameters found via cross-validation: "
      f"{knn_grid.best_params_}")

knn_pred = knn.predict(X_test_processed)
```

```python
knn_proba = knn.predict_proba(X_test_processed)[:, 1]

# ---------------------------------------------------------------------------
# 3. RANDOM FOREST -- ensemble model, captures interactions + gives
#    feature importance
# ---------------------------------------------------------------------------
rf = RandomForestClassifier(
    n_estimators=300,
    class_weight="balanced",
    random_state=42,
)
rf.fit(X_train_processed, y_train)

rf_pred = rf.predict(X_test_processed)
rf_proba = rf.predict_proba(X_test_processed)[:, 1]

print("Random Forest trained.")

# ---------------------------------------------------------------------------
# 4. QUICK SANITY CHECK -- are all three models actually predicting both
#    classes, or is one collapsing to "always predict majority class"?
# ---------------------------------------------------------------------------

import numpy as np
for name, preds in [("Logistic Regression", logreg_pred),
                     ("KNN", knn_pred),
                     ("Random Forest", rf_pred)]:
    unique, counts = np.unique(preds, return_counts=True)
    print(f"\n{name} predicted class distribution on test set:")
    for cls, cnt in zip(unique, counts):
        label = "Received treatment" if cls == 1 else "Did NOT receive treatment"
        print(f"  {label}: {cnt} ({cnt/len(preds):.1%})")

# ---------------------------------------------------------------------------
# 5. FEATURE IMPORTANCE (Random Forest) -- which factors matter most
# ---------------------------------------------------------------------------
feature_names = preprocessor.get_feature_names_out()
importances = pd.Series(rf.feature_importances_,
index=feature_names).sort_values(ascending=False)

print("\nRandom Forest feature importances (highest to lowest):")
print(importances)

print("\nStep B/C complete. Predictions stored: "
      "logreg_pred/proba, knn_pred/proba, rf_pred/proba -- ready for Step D (evaluation).")


# ---------------------------------------------------------------------------
# STEP D: EVALUATE ALL THREE CLASSIFIERS
# ---------------------------------------------------------------------------
# Input: y_test, logreg_pred/proba, knn_pred/proba, rf_pred/proba (from Step B/C)

import pandas as pd
from sklearn.metrics import (
    classification_report, confusion_matrix, roc_auc_score, f1_score
)

models = {
    "Logistic Regression": (logreg_pred, logreg_proba),
    "KNN": (knn_pred, knn_proba),
    "Random Forest": (rf_pred, rf_proba),
```

```python
}

CLASS_LABELS = {0: "Did NOT receive treatment", 1: "Received treatment"}

# ---------------------------------------------------------------------------
# 1. PER-CLASS PRECISION / RECALL / F1 FOR EACH MODEL
# ---------------------------------------------------------------------------

for name, (pred, proba) in models.items():
    print(f"\n{'='*60}")
    print(f"{name}")
    print('='*60)
    print(classification_report(
        y_test, pred,
        target_names=[CLASS_LABELS[0], CLASS_LABELS[1]],
        zero_division=0,
    ))

# ---------------------------------------------------------------------------
# 2. CONFUSION MATRICES
# ---------------------------------------------------------------------------
# Rows = actual class, Columns = predicted class

for name, (pred, proba) in models.items():
    cm = confusion_matrix(y_test, pred, labels=[0, 1])
    cm_df = pd.DataFrame(
        cm,
        index=[f"Actual: {CLASS_LABELS[0]}", f"Actual: {CLASS_LABELS[1]}"],
        columns=[f"Predicted: {CLASS_LABELS[0]}", f"Predicted: {CLASS_LABELS[1]}"],
    )
    print(f"\n{name} -- Confusion Matrix:")
    print(cm_df)

    tn, fp, fn, tp = cm.ravel()
    print(f"  -> Correctly identified {tn} of {tn+fp} children who did NOT "
          f"receive treatment ({tn/(tn+fp):.1%} recall on the minority class).")

# ---------------------------------------------------------------------------
# 3. SUMMARY COMPARISON TABLE ACROSS ALL THREE MODELS
# ---------------------------------------------------------------------------
summary_rows = []
for name, (pred, proba) in models.items():
    f1_minority = f1_score(y_test, pred, pos_label=0, zero_division=0)
    f1_majority = f1_score(y_test, pred, pos_label=1, zero_division=0)
    try:
        auc = roc_auc_score(y_test, proba)
    except ValueError:
        auc = float("nan")  # can happen if a model predicts only one class
    accuracy = (pred == y_test.values).mean()
    summary_rows.append({
        "Model": name,
        "Accuracy": round(accuracy, 3),
        "F1 (did not receive treatment)": round(f1_minority, 3),
        "F1 (received treatment)": round(f1_majority, 3),
        "ROC-AUC": round(auc, 3) if not pd.isna(auc) else "N/A",
    })

summary_df = pd.DataFrame(summary_rows)
print("\n" + "="*60)
print("SUMMARY COMPARISON ACROSS MODELS")
print("="*60)
print(summary_df.to_string(index=False))
```

```python
# ---------------------------------------------------------------------------
# 4. COMPARE LOGISTIC REGRESSION COEFFICIENTS VS. RANDOM FOREST IMPORTANCE
# ---------------------------------------------------------------------------

feature_names = preprocessor.get_feature_names_out()

coef_df = pd.DataFrame({
    "feature": feature_names,
    "logreg_coefficient": logreg.coef_[0],
}).sort_values("logreg_coefficient", key=abs, ascending=False)
importance_df = pd.DataFrame({
    "feature": feature_names,
    "rf_importance": rf.feature_importances_,
}).sort_values("rf_importance", ascending=False)

print("\n" + "="*60)
print("LOGISTIC REGRESSION COEFFICIENTS (sign shows direction of effect)")
print("="*60)
print(coef_df.to_string(index=False))

print("\n" + "="*60)
print("RANDOM FOREST FEATURE IMPORTANCE (magnitude only, no direction)")
print("="*60)
print(importance_df.to_string(index=False))


# ---------------------------------------------------------------------------
# CHECK: Does treatment-receipt rate vary non-linearly with age?
# ---------------------------------------------------------------------------
import matplotlib.pyplot as plt
import pandas as pd
# Bin age into 2-year groups for a readable trend line
children_model_ready["age_bin"] = pd.cut(
    children_model_ready["Age"],
    bins=range(0, 20, 2),
    right=False,
)
age_treatment_rate = (
    children_model_ready.groupby("age_bin", observed=True)["treatment_received"]
    .agg(["mean", "count"])
    .rename(columns={"mean": "treatment_rate", "count": "n_children"})
)
print("Treatment-receipt rate by age group:")
print(age_treatment_rate)
# Plot
fig, ax1 = plt.subplots(figsize=(9, 5))
ax1.plot(
    age_treatment_rate.index.astype(str),
    age_treatment_rate["treatment_rate"],
    marker="o", color="#2563eb", linewidth=2,
)
ax1.set_xlabel("Age group")
ax1.set_ylabel("Proportion who received treatment/support", color="#2563eb")
ax1.set_ylim(0, 1.05)
ax1.tick_params(axis="x", rotation=45)
ax2 = ax1.twinx()
ax2.bar(
    age_treatment_rate.index.astype(str),
    age_treatment_rate["n_children"],
    alpha=0.15, color="gray",
)
```

```python
ax2.set_ylabel("Number of children in group (n)", color="gray")

plt.title("Treatment-Receipt Rate by Age Group\n(bar shading = sample size per group)")
plt.tight_layout()
plt.savefig("age_treatment_rate.png", dpi=150)
plt.show()

print("\nSaved plot to age_treatment_rate.png")


# ---------------------------------------------------------------------------
# CORRECTING FOR A KNOWN BIAS: permutation importance vs. default (MDI)
# importance
# ---------------------------------------------------------------------------
from sklearn.inspection import permutation_importance
import pandas as pd
perm_result = permutation_importance(
    rf, X_test_processed, y_test,
    n_repeats=30,
    random_state=42,
    scoring="f1",  # consistent with how we're evaluating minority-class performance
)
feature_names = preprocessor.get_feature_names_out()
perm_df = pd.DataFrame({
    "feature": feature_names,
    "permutation_importance_mean": perm_result.importances_mean,
    "permutation_importance_std": perm_result.importances_std,
}).sort_values("permutation_importance_mean", ascending=False)

print("Random Forest -- PERMUTATION importance (bias-corrected):")
print(perm_df.to_string(index=False))

# ---------------------------------------------------------------------------
# ADDRESSING OVERSAMPLE THE MINORITY CLASS
# ---------------------------------------------------------------------------
from imblearn.over_sampling import RandomOverSampler, SMOTE
print(f"Training set BEFORE oversampling: {len(y_train):,} rows "
      f"({(y_train==1).sum():,} received treatment / {(y_train==0).sum():,} did not)")
# --- Option A: Random oversampling (duplicates existing minority rows) ---
ros = RandomOverSampler(random_state=42)
X_train_ros, y_train_ros = ros.fit_resample(X_train_processed, y_train)

print(f"\nAfter RANDOM oversampling: {len(y_train_ros):,} rows "
      f"({(y_train_ros==1).sum():,} / {(y_train_ros==0).sum():,})")
# --- Option B: SMOTE (generates synthetic, interpolated minority rows) ---
smote = SMOTE(random_state=42, k_neighbors=5)
X_train_smote, y_train_smote = smote.fit_resample(X_train_processed, y_train)

print(f"After SMOTE oversampling:  {len(y_train_smote):,} rows "
      f"({(y_train_smote==1).sum():,} / {(y_train_smote==0).sum():,})")

# ---------------------------------------------------------------------------
# RETRAIN ALL THREE MODELS ON THE OVERSAMPLED TRAINING DATA
# ---------------------------------------------------------------------------

from sklearn.neighbors import KNeighborsClassifier
from sklearn.linear_model import LogisticRegression
from sklearn.ensemble import RandomForestClassifier
from sklearn.model_selection import GridSearchCV

def train_and_predict(X_tr, y_tr, label):
```

```python
    print(f"\n{'='*60}\nRetraining on: {label}\n{'='*60}")

    logreg_o = LogisticRegression(max_iter=1000, random_state=42)
    logreg_o.fit(X_tr, y_tr)

    knn_grid_o = GridSearchCV(
        KNeighborsClassifier(),
        {"n_neighbors": range(3, 21, 2), "weights": ["uniform", "distance"]},
        cv=5, scoring="f1",
    )
    knn_grid_o.fit(X_tr, y_tr)
    knn_o = knn_grid_o.best_estimator_
    print(f"KNN best params: {knn_grid_o.best_params_}")

    rf_o = RandomForestClassifier(n_estimators=300, random_state=42)
    rf_o.fit(X_tr, y_tr)

    return {
        "Logistic Regression": logreg_o,
        "KNN": knn_o,
        "Random Forest": rf_o,
    }

models_ros = train_and_predict(X_train_ros, y_train_ros, "Random Oversampling")
models_smote = train_and_predict(X_train_smote, y_train_smote, "SMOTE")

print("\nModels retrained on both oversampled versions. ")


# ---------------------------------------------------------------------------
# EVALUATE OVERSAMPLED MODELS ON THE TEST SET
# ---------------------------------------------------------------------------

import matplotlib.pyplot as plt
import pandas as pd
from sklearn.metrics import (
    classification_report, roc_auc_score, roc_curve,
    precision_recall_curve, average_precision_score, f1_score
)

def evaluate(models_dict, label):
    print(f"\n{'#'*65}\nRESULTS -- {label}\n{'#'*65}")
    results = []
    for name, model in models_dict.items():
        pred = model.predict(X_test_processed)
        proba = model.predict_proba(X_test_processed)[:, 1]
        f1_minority = f1_score(y_test, pred, pos_label=0, zero_division=0)
        try:
            auc = roc_auc_score(y_test, proba)
        except ValueError:
            auc = float("nan")
        print(f"\n-- {name} --")
        print(classification_report(
            y_test, pred,
            target_names=["Did NOT receive treatment", "Received treatment"],
            zero_division=0,
        ))
        results.append({"Model": name, "Setting": label,
                         "F1 (minority class)": round(f1_minority, 3),
                         "ROC-AUC": round(auc, 3) if not pd.isna(auc) else "N/A"})
    return results
```

```python
# Re-evaluate the ORIGINAL class-weighted models (from Step B/C/D) for direct
# comparison, plus both oversampled versions
all_results = []
all_results += evaluate(
    {"Logistic Regression": logreg, "KNN": knn, "Random Forest": rf},
    "Original (class_weight='balanced', no oversampling)",
)
all_results += evaluate(models_ros, "Random Oversampling")
all_results += evaluate(models_smote, "SMOTE")

comparison_df = pd.DataFrame(all_results)
print(f"\n{'='*65}\nFULL COMPARISON TABLE\n{'='*65}")
print(comparison_df.to_string(index=False))
# ---------------------------------------------------------------------------
# ROC CURVES
# ---------------------------------------------------------------------------
fig, axes = plt.subplots(1, 3, figsize=(16, 5))

for ax, (models_dict, title) in zip(axes, [
    ({"Logistic Regression": logreg, "KNN": knn, "Random Forest": rf}, "Original"),
    (models_ros, "Random Oversampling"),
    (models_smote, "SMOTE"),
]):
    for name, model in models_dict.items():
        proba = model.predict_proba(X_test_processed)[:, 1]
        fpr, tpr, _ = roc_curve(y_test, proba)
        auc = roc_auc_score(y_test, proba)
        ax.plot(fpr, tpr, label=f"{name} (AUC={auc:.3f})")
    ax.plot([0, 1], [0, 1], "k--", alpha=0.3, label="Random chance")
    ax.set_xlabel("False Positive Rate")
    ax.set_ylabel("True Positive Rate")
    ax.set_title(title)
    ax.legend(fontsize=8)
plt.suptitle("ROC Curves: Original vs. Random Oversampling vs. SMOTE")
plt.tight_layout()
plt.savefig("roc_curves_comparison.png", dpi=150)
plt.show()

# ---------------------------------------------------------------------------
# PRECISION-RECALL CURVES
# ---------------------------------------------------------------------------
fig, axes = plt.subplots(1, 3, figsize=(16, 5))

for ax, (models_dict, title) in zip(axes, [
    ({"Logistic Regression": logreg, "KNN": knn, "Random Forest": rf}, "Original"),
    (models_ros, "Random Oversampling"),
    (models_smote, "SMOTE"),
]):
    for name, model in models_dict.items():
        proba = model.predict_proba(X_test_processed)[:, 1]
        # Flip so "precision/recall" refers to the minority class (0)
        precision, recall, _ = precision_recall_curve(1 - y_test, 1 - proba)
        ap = average_precision_score(1 - y_test, 1 - proba)
        ax.plot(recall, precision, label=f"{name} (AP={ap:.3f})")
    ax.set_xlabel("Recall (minority class: did not receive treatment)")
    ax.set_ylabel("Precision")
    ax.set_title(title)
    ax.legend(fontsize=8)

plt.suptitle("Precision-Recall Curves (minority class) -- Original vs. Oversampling")
plt.tight_layout()
plt.savefig("precision_recall_curves_comparison.png", dpi=150)
```

```
plt.show()



# ---------------------------------------------------------------------------
# STAGE 2: DESCRIPTIVE BARRIER-TYPE ANALYSIS (untreated children only, n=144)
# ---------------------------------------------------------------------------
import pandas as pd
from scipy.stats import chi2_contingency

untreated = children_model_ready[
    children_model_ready["barrier_group"] != "Received treatment/support"
].copy()

print(f"Untreated children (n={len(untreated)}):")
counts = untreated["barrier_group"].value_counts()
pct = (counts / counts.sum() * 100).round(1)
summary = pd.DataFrame({"n": counts, "%": pct})
print(summary)
# ---------------------------------------------------------------------------
# Cross-tabs + chi-square tests against gender, wealth, location, congenital status
# ---------------------------------------------------------------------------
results_log = []

for factor in ["gender_label", "wealth_quintile", "Sector", "from_birth_label"]:
    print(f"\n{'='*65}\nBarrier type by {factor}\n{'='*65}")
    ct_counts = pd.crosstab(untreated[factor], untreated["barrier_group"])
    ct_pct = pd.crosstab(
        untreated[factor], untreated["barrier_group"], normalize="index"
    ).round(3) * 100

    print("\nCounts:")
    print(ct_counts)
    print("\nRow percentages (within each group):")
    print(ct_pct)

    chi2, p, dof, expected = chi2_contingency(ct_counts)
    n = ct_counts.sum().sum()
    cramers_v = (chi2 / (n * (min(ct_counts.shape) - 1))) ** 0.5

    n_small_cells = (expected < 5).sum()
    print(f"\nChi-square = {chi2:.3f}, p = {p:.3f}, dof = {dof}")
    print(f"Cramer's V (effect size) = {cramers_v:.3f}")
    if n_small_cells > 0:
        print(f"WARNING: {n_small_cells} expected cell(s) < 5 ")

    results_log.append({
        "Factor": factor, "Chi2": round(chi2, 3), "p_value": round(p, 3),
        "dof": dof, "Cramers_V": round(cramers_v, 3),
        "n_expected_cells_below_5": n_small_cells,
    })

print(f"\n{'='*65}\nSUMMARY ACROSS ALL FACTORS\n{'='*65}")
print(pd.DataFrame(results_log).to_string(index=False))



# ---------------------------------------------------------------------------
# STEP E: FAIRNESS AUDIT (statistical parity + equalized odds by gender)
# ---------------------------------------------------------------------------
import pandas as pd
import numpy as np
from sklearn.metrics import confusion_matrix
```

```
models = {
    "Logistic Regression": logreg_pred,
    "KNN": knn_pred,
    "Random Forest": rf_pred,
}
y_test_arr = y_test.values if hasattr(y_test, "values") else np.array(y_test)
gender_arr = gender_test.values if hasattr(gender_test, "values") else np.array(gender_test)
# ---------------------------------------------------------------------------
# 1. SPLIT PREDICTIONS BY GENDER AND COMPUTE PER-GROUP METRICS
# ---------------------------------------------------------------------------
def group_metrics(y_true, y_pred):
    """Returns predicted-positive rate, TPR, FPR, and raw counts for one group."""
    tn, fp, fn, tp = confusion_matrix(y_true, y_pred, labels=[0, 1]).ravel()
    predicted_positive_rate = (tp + fp) / len(y_true)  # P(predicted = "received treatment")
    tpr = tp / (tp + fn) if (tp + fn) > 0 else float("nan")   # among true positives, % correctly
caught
    fpr = fp / (fp + tn) if (fp + tn) > 0 else float("nan")   # among true negatives, % wrongly
flagged
    minority_recall = tn / (tn + fp) if (tn + fp) > 0 else float("nan")
    return {
        "n": len(y_true),
        "TN": tn, "FP": fp, "FN": fn, "TP": tp,
        "predicted_positive_rate": predicted_positive_rate,
        "TPR (recall, received treatment)": tpr,
        "FPR": fpr,
        "Recall on 'did NOT receive treatment' (minority class)": minority_recall,
    }


fairness_rows = []
for model_name, preds in models.items():
    for group in ["Male", "Female"]:
        mask = gender_arr == group
        m = group_metrics(y_test_arr[mask], preds[mask])
        m["Model"] = model_name
        m["Gender"] = group
        fairness_rows.append(m)


fairness_df = pd.DataFrame(fairness_rows)[
    ["Model", "Gender", "n", "TN", "FP", "FN", "TP", "predicted_positive_rate",
     "TPR (recall, received treatment)", "FPR",
     "Recall on 'did NOT receive treatment' (minority class)"]
]
print("Per-gender performance breakdown (with raw confusion-matrix counts):")
print(fairness_df.to_string(index=False))


# ---------------------------------------------------------------------------
# 2. STATISTICAL PARITY DIFFERENCE
# ---------------------------------------------------------------------------


print(f"\n{'='*65}\nSTATISTICAL PARITY (predicted-positive rate: Female - Male)\n{'='*65}")
for model_name in models:
    sub = fairness_df[fairness_df["Model"] == model_name]
    female_rate = sub[sub["Gender"] == "Female"]["predicted_positive_rate"].values[0]
    male_rate = sub[sub["Gender"] == "Male"]["predicted_positive_rate"].values[0]
    diff = female_rate - male_rate
    print(f"{model_name}: Female={female_rate:.3f}, Male={male_rate:.3f}, "
          f"difference={diff:+.3f}")


# ---------------------------------------------------------------------------
# 3. EQUALIZED ODDS
# ---------------------------------------------------------------------------
print(f"\n{'='*65}\nEQUALIZED ODDS -- Recall on 'did NOT receive treatment', by
gender\n{'='*65}")
```

```
for model_name in models:
    sub = fairness_df[fairness_df["Model"] == model_name]
    female_row = sub[sub["Gender"] == "Female"].iloc[0]
    male_row = sub[sub["Gender"] == "Male"].iloc[0]
    female_recall = female_row["Recall on 'did NOT receive treatment' (minority class)"]
    male_recall = male_row["Recall on 'did NOT receive treatment' (minority class)"]
    female_denom = female_row["TN"] + female_row["FP"]  # total genuinely untreated girls
    male_denom = male_row["TN"] + male_row["FP"]          # total genuinely untreated boys
    gap = female_recall - male_recall
    print(f"{model_name}: "
          f"Female recall={female_recall:.1%} ({female_row['TN']} of {female_denom} correctly
caught), "
          f"Male recall={male_recall:.1%} ({male_row['TN']} of {male_denom} correctly caught), "
          f"gap={gap:+.1%}")
# ---------------------------------------------------------------------------
# 4. IS THE GENDER GAP STATISTICALLY DISTINGUISHABLE FROM CHANCE?
# ---------------------------------------------------------------------------
from scipy.stats import fisher_exact

print(f"\n{'='*65}\nFISHER'S EXACT TEST -- is the recall gap statistically real?\n{'='*65}")
for model_name in models:
    sub = fairness_df[fairness_df["Model"] == model_name]
    female_row = sub[sub["Gender"] == "Female"].iloc[0]
    male_row = sub[sub["Gender"] == "Male"].iloc[0]

    # 2x2 table: rows = gender, columns = [correctly caught (TN), missed (FP)]
    table = [
        [int(female_row["TN"]), int(female_row["FP"])],
        [int(male_row["TN"]), int(male_row["FP"])],
    ]
    if min(female_row["TN"] + female_row["FP"], male_row["TN"] + male_row["FP"]) == 0:
        print(f"{model_name}: skipped (a gender group has 0 genuinely "
              f"untreated children -- cannot test)")
        continue
    odds_ratio, p_value = fisher_exact(table)
    print(f"{model_name}: table={table}, p={p_value:.3f} "
          f"{'(statistically significant at p<0.05)' if p_value < 0.05 else '(NOT statistically
significant)'}")
```

```python
# ---------------------------------------------------------------------------
# HIERARCHICAL LOGISTIC REGRESSION -- build complexity step by step
# ---------------------------------------------------------------------------
import statsmodels.formula.api as smf
import pandas as pd
from scipy.stats import chi2

# ---------------------------------------------------------------------------
# 1. PREPARE A CLEAN COPY FOR FORMULA-BASED MODELLING
# ---------------------------------------------------------------------------
model_df = children.loc[X_train.index].copy()
model_df["Sector_label"] = model_df["Sector"].map({1: "Rural", 2: "Urban"})

test_df = children.loc[X_test.index].copy()
test_df["Sector_label"] = test_df["Sector"].map({1: "Rural", 2: "Urban"})

print(f"Sample size for hierarchical modelling (TRAINING SPLIT ONLY): {len(model_df):,}")
print(f"Held-out test set for ROC-AUC evaluation: {len(test_df):,}")
print(f"Gender categories present: {model_df['gender_label'].unique().tolist()}")

# ---------------------------------------------------------------------------
# 2. DEFINE THE SEQUENCE OF NESTED MODELS
# ---------------------------------------------------------------------------
# Each step adds exactly one thing to the previous step's formula

steps = [
    ("Step 1: Age only",
     "treatment_received ~ Age"),
    ("Step 2: + Sector",
     "treatment_received ~ Age + C(Sector_label)"),
    ("Step 3: + Age x Sector interaction",
     "treatment_received ~ Age * C(Sector_label)"),
    ("Step 4: + Gender",
     "treatment_received ~ Age * C(Sector_label) + C(gender_label)"),
    ("Step 5: + Age x Gender interaction",
     "treatment_received ~ Age * C(Sector_label) + C(gender_label) + Age:C(gender_label)"),
    ("Step 6: + Congenital status (from birth)",
     "treatment_received ~ Age * C(Sector_label) + C(gender_label) + Age:C(gender_label) "
     "+ C(from_birth_label)"),
    ("Step 7: + Gender x Congenital status interaction",
     "treatment_received ~ Age * C(Sector_label) + C(gender_label) + Age:C(gender_label) "
     "+ C(from_birth_label) + C(gender_label):C(from_birth_label)"),
    ("Step 8: + Wealth quintile",
     "treatment_received ~ Age * C(Sector_label) + C(gender_label) + Age:C(gender_label) "
     "+ C(from_birth_label) + C(gender_label):C(from_birth_label) + C(wealth_quintile)"),
    ("Step 9: + Gender x Wealth quintile interaction",
     "treatment_received ~ Age * C(Sector_label) + C(gender_label) + Age:C(gender_label) "
     "+ C(from_birth_label) + C(gender_label):C(from_birth_label) + C(wealth_quintile) "
     "+ C(gender_label):C(wealth_quintile)"),
]

# ---------------------------------------------------------------------------
# 3. FIT EACH MODEL IN SEQUENCE, PRINT COEFFICIENTS, COMPARE TO PREVIOUS
# ---------------------------------------------------------------------------
fitted_models = []
comparison_rows = []

for i, (label, formula) in enumerate(steps):
    print(f"\n{'='*70}\n{label}\nFormula: {formula}\n{'='*70}")

    model = smf.logit(formula, data=model_df).fit(disp=0)  # disp=0 silences iteration log
    fitted_models.append(model)
```

```
    print(model.summary())
    row = {
        "Step": label,
        "Formula": formula,
        "Log-Likelihood": round(model.llf, 2),
        "AIC": round(model.aic, 2),
        "BIC": round(model.bic, 2),
        "Num. Parameters": int(model.df_model + 1),  # +1 for intercept
    }
    # Likelihood ratio test vs. the PREVIOUS step (nested model comparison)
    if i > 0:
        prev_model = fitted_models[i - 1]
        lr_stat = 2 * (model.llf - prev_model.llf)
        df_diff = model.df_model - prev_model.df_model
        if df_diff > 0:
            lr_p = chi2.sf(lr_stat, df_diff)
            row["LR test vs. previous step (p-value)"] = round(lr_p, 4)
            row["LR significant improvement?"] = "Yes" if lr_p < 0.05 else "No"
        else:
            row["LR test vs. previous step (p-value)"] = "N/A"
            row["LR significant improvement?"] = "N/A"
    else:
        row["LR test vs. previous step (p-value)"] = "N/A (baseline model)"
        row["LR significant improvement?"] = "N/A"

    comparison_rows.append(row)
# ---------------------------------------------------------------------------
# 4. SUMMARY TABLE ACROSS ALL STEPS
# ---------------------------------------------------------------------------
comparison_df = pd.DataFrame(comparison_rows)
print(f"\n{'='*70}\nMODEL COMPARISON ACROSS ALL STEPS\n{'='*70}")
print(comparison_df.to_string(index=False))

# ---------------------------------------------------------------------------
# 5. ROC-AUC FOR EACH STEP
# ---------------------------------------------------------------------------
# Models were fit on the TRAINING split only

import matplotlib.pyplot as plt
from sklearn.metrics import roc_curve, roc_auc_score

y_test_true = test_df["treatment_received"]

fig, ax = plt.subplots(figsize=(8, 7))
auc_rows = []

for (label, formula), model in zip(steps, fitted_models):
    y_pred_prob = model.predict(test_df)  # out-of-sample predicted probabilities
    fpr, tpr, _ = roc_curve(y_test_true, y_pred_prob)
    auc = roc_auc_score(y_test_true, y_pred_prob)
    auc_rows.append({"Step": label, "Out-of-sample ROC-AUC (test set)": round(auc, 3)})
    ax.plot(fpr, tpr, label=f"{label.split(':')[0]} (AUC={auc:.3f})")

ax.plot([0, 1], [0, 1], "k--", alpha=0.3, label="Random chance")
ax.set_xlabel("False Positive Rate")
ax.set_ylabel("True Positive Rate")
ax.set_title("ROC Curves \u2014 Hierarchical Logistic Regression Steps\n(fit on training set, 
evaluated on held-out test set)")
ax.legend(fontsize=8, loc="lower right")
plt.tight_layout()
plt.savefig("hierarchical_roc_curves.png", dpi=150)
plt.show()
```

```
print("\nSaved plot to hierarchical_roc_curves.png")

auc_df = pd.DataFrame(auc_rows)
print("\nOut-of-sample ROC-AUC by step (test set, n={}):".format(len(test_df)))
print(auc_df.to_string(index=False))
```

*Simplified Hierarchical Logistic Regression Model*

*This model removes steps that previously showed no significant improvement or even degraded the ROC-AUC, aiming for a more parsimonious and potentially more robust model. The steps removed are:*

- *Original Step 3: + Age x Sector interaction*
- *Original Step 5: + Age x Gender interaction*
- *Original Step 7: + Gender x Congenital status interaction*

```
import statsmodels.formula.api as smf
import pandas as pd
from scipy.stats import chi2
import matplotlib.pyplot as plt
from sklearn.metrics import roc_curve, roc_auc_score

# Reuse model_df and test_df from the previous cell
# model_df and test_df should already be defined from the previous execution of cell 29m5EAK9p4es

print(f"Sample size for simplified hierarchical modelling (TRAINING SPLIT ONLY): 
{len(model_df):,}")
print(f"Held-out test set for ROC-AUC evaluation: {len(test_df):,}")

# --- NEW STEP: Create Age Groups (3 categories) ---
# Discretize 'Age' into 3 quantile-based categories
model_df['Age_Group'] = pd.qcut(model_df['Age'], q=3, labels=['Young', 'Middle', 'Older'])
test_df['Age_Group'] = pd.qcut(test_df['Age'], q=3, labels=['Young', 'Middle', 'Older'])
print("\nAge grouped into 3 categories (Young, Middle, Older).")
print("Model_df Age_Group distribution:")
print(model_df['Age_Group'].value_counts())
# ---------------------------------------------------------------------------
# 2. DEFINE THE SIMPLIFIED SEQUENCE OF NESTED MODELS (with Age_Group, no Sector)
# ---------------------------------------------------------------------------
simplified_steps = [
    ("Step 1: Age Group only",
     "treatment_received ~ C(Age_Group)"),
    ("Step 2: + Gender",
     "treatment_received ~ C(Age_Group) + C(gender_label)"),
    ("Step 3: + Congenital status (from birth)",
     "treatment_received ~ C(Age_Group) + C(gender_label) + C(from_birth_label)"),
    ("Step 4: + Wealth quintile",
     "treatment_received ~ C(Age_Group) + C(gender_label) + C(from_birth_label) + 
C(wealth_quintile)"),
    ("Step 5: + Gender x Wealth quintile interaction",
     "treatment_received ~ C(Age_Group) + C(gender_label) + C(from_birth_label) + 
C(wealth_quintile) + C(gender_label):C(wealth_quintile)"),
]
# ---------------------------------------------------------------------------
# 3. FIT EACH MODEL IN SEQUENCE, PRINT COEFFICIENTS, COMPARE TO PREVIOUS
# ---------------------------------------------------------------------------
simplified_fitted_models = []
simplified_comparison_rows = []
```

```python
for i, (label, formula) in enumerate(simplified_steps):
    print(f"\n{'='*70}\n{label}\nFormula: {formula}\n{'='*70}")

    model = smf.logit(formula, data=model_df).fit(disp=0)  # disp=0 silences iteration log
    simplified_fitted_models.append(model)
    print(model.summary())
    row = {
        "Step": label,
        "Formula": formula,
        "Log-Likelihood": round(model.llf, 2),
        "AIC": round(model.aic, 2),
        "BIC": round(model.bic, 2),
        "Num. Parameters": int(model.df_model + 1),  # +1 for intercept
    }
    # Likelihood ratio test vs. the PREVIOUS step (nested model comparison)
    if i > 0:
        prev_model = simplified_fitted_models[i - 1]
        lr_stat = 2 * (model.llf - prev_model.llf)
        df_diff = model.df_model - prev_model.df_model
        if df_diff > 0:
            lr_p = chi2.sf(lr_stat, df_diff)
            row["LR test vs. previous step (p-value)"] = round(lr_p, 4)
            row["LR significant improvement?"] = "Yes" if lr_p < 0.05 else "No"
        else:
            row["LR test vs. previous step (p-value)"] = "N/A"
            row["LR significant improvement?"] = "N/A"
    else:
        row["LR test vs. previous step (p-value)"] = "N/A (baseline model)"
        row["LR significant improvement?"] = "N/A"
    simplified_comparison_rows.append(row)
# ---------------------------------------------------------------------------
# 4. SUMMARY TABLE ACROSS ALL STEPS
# ---------------------------------------------------------------------------
simplified_comparison_df = pd.DataFrame(simplified_comparison_rows)
print(f"\n{'='*70}\nSIMPLIFIED MODEL COMPARISON ACROSS ALL STEPS\n{'='*70}")
print(simplified_comparison_df.to_string(index=False))
# ---------------------------------------------------------------------------
# 5. ROC-AUC FOR EACH STEP (OUT-OF-SAMPLE)
# ---------------------------------------------------------------------------
y_test_true = test_df["treatment_received"]

fig, ax = plt.subplots(figsize=(8, 7))
simplified_auc_rows = []

for (label, formula), model in zip(simplified_steps, simplified_fitted_models):
    y_pred_prob = model.predict(test_df)  # out-of-sample predicted probabilities
    fpr, tpr, _ = roc_curve(y_test_true, y_pred_prob)
    auc = roc_auc_score(y_test_true, y_pred_prob)
    simplified_auc_rows.append({"Step": label, "Out-of-sample ROC-AUC (test set)": round(auc, 3)})
    ax.plot(fpr, tpr, label=f"{label.split(':')[0]} (AUC={auc:.3f})")

ax.plot([0, 1], [0, 1], "k--", alpha=0.3, label="Random chance")
ax.set_xlabel("False Positive Rate")
ax.set_ylabel("True Positive Rate")
ax.set_title("ROC Curves \u2014 Simplified Hierarchical Logistic Regression Steps\n(fit on training set, evaluated on held-out test set)")
ax.legend(fontsize=8, loc="lower right")
plt.tight_layout()
plt.savefig("simplified_hierarchical_roc_curves.png", dpi=150)
plt.show()

simplified_auc_df = pd.DataFrame(simplified_auc_rows)
```

```
print("\nOut-of-sample ROC-AUC by step (test set, n={}):".format(len(test_df)))
print(simplified_auc_df.to_string(index=False))
```

*Re-run: Simplified Hierarchical Logistic Regression Model (Age Group, No Sector)*

*This re-runs the simplified hierarchical model with the following adjustments:*

*• Age variable: Grouped into 3 categories (Young, Middle, Older).*

*• Sector variable: Removed from the model steps.*

```
import statsmodels.formula.api as smf
import pandas as pd
from scipy.stats import chi2
import matplotlib.pyplot as plt
from sklearn.metrics import roc_curve, roc_auc_score

# Re-initialize model_df and test_df to ensure a clean state for this new run
# This assumes 'children', 'X_train.index', and 'X_test.index' are available from previous cells.
model_df_new = children.loc[X_train.index].copy()
model_df_new["Sector_label"] = model_df_new["Sector"].map({1: "Rural", 2: "Urban"})

test_df_new = children.loc[X_test.index].copy()
test_df_new["Sector_label"] = test_df_new["Sector"].map({1: "Rural", 2: "Urban"})

print(f"Sample size for NEW simplified hierarchical modelling (TRAINING SPLIT ONLY):
{len(model_df_new):,}")
print(f"Held-out test set for ROC-AUC evaluation: {len(test_df_new):,}")

# --- Create Age Groups (3 categories) ---
# Discretize 'Age' into 3 quantile-based categories
model_df_new['Age_Group'] = pd.qcut(model_df_new['Age'], q=3, labels=['Young', 'Middle',
'Older'])
test_df_new['Age_Group'] = pd.qcut(test_df_new['Age'], q=3, labels=['Young', 'Middle', 'Older'])
print("\nAge grouped into 3 categories (Young, Middle, Older).")
print("Model_df_new Age_Group distribution:")
print(model_df_new['Age_Group'].value_counts())
# ---------------------------------------------------------------------------
# 2. DEFINE THE NEW SIMPLIFIED SEQUENCE OF NESTED MODELS (with Age_Group, no Sector)
# ---------------------------------------------------------------------------
new_simplified_steps = [
    ("Step 1: Age Group only",
     "treatment_received ~ C(Age_Group)"),
    ("Step 2: + Gender",
     "treatment_received ~ C(Age_Group) + C(gender_label)"),
    ("Step 3: + Congenital status (from birth)",
     "treatment_received ~ C(Age_Group) + C(gender_label) + C(from_birth_label)"),
    ("Step 4: + Wealth quintile",
     "treatment_received ~ C(Age_Group) + C(gender_label) + C(from_birth_label) +
C(wealth_quintile)"),
    ("Step 5: + Gender x Wealth quintile interaction",
     "treatment_received ~ C(Age_Group) + C(gender_label) + C(from_birth_label) +
C(wealth_quintile) + C(gender_label):C(wealth_quintile)"),
]
# ---------------------------------------------------------------------------
# 3. FIT EACH MODEL IN SEQUENCE, PRINT COEFFICIENTS, COMPARE TO PREVIOUS
# ---------------------------------------------------------------------------
new_simplified_fitted_models = []
new_simplified_comparison_rows = []

for i, (label, formula) in enumerate(new_simplified_steps):
```

```
    print(f"\n{'='*70}\n{label}\nFormula: {formula}\n{'='*70}")

    model = smf.logit(formula, data=model_df_new).fit(disp=0)  # disp=0 silences iteration log
    new_simplified_fitted_models.append(model)
    print(model.summary())
    row = {
        "Step": label,
        "Formula": formula,
        "Log-Likelihood": round(model.llf, 2),
        "AIC": round(model.aic, 2),
        "BIC": round(model.bic, 2),
        "Num. Parameters": int(model.df_model + 1),  # +1 for intercept
    }
    # Likelihood ratio test vs. the PREVIOUS step (nested model comparison)
    if i > 0:
        prev_model = new_simplified_fitted_models[i - 1]
        lr_stat = 2 * (model.llf - prev_model.llf)
        df_diff = model.df_model - prev_model.df_model
        if df_diff > 0:
            lr_p = chi2.sf(lr_stat, df_diff)
            row["LR test vs. previous step (p-value)"] = round(lr_p, 4)
            row["LR significant improvement?"] = "Yes" if lr_p < 0.05 else "No"
        else:
            row["LR test vs. previous step (p-value)"] = "N/A"
            row["LR significant improvement?"] = "N/A"
    else:
        row["LR test vs. previous step (p-value)"] = "N/A (baseline model)"
        row["LR significant improvement?"] = "N/A"

    new_simplified_comparison_rows.append(row)
# ---------------------------------------------------------------------------
# 4. SUMMARY TABLE ACROSS ALL STEPS
# ---------------------------------------------------------------------------
new_simplified_comparison_df = pd.DataFrame(new_simplified_comparison_rows)
print(f"\n{'='*70}\nNEW SIMPLIFIED MODEL COMPARISON ACROSS ALL STEPS\n{'='*70}")
print(new_simplified_comparison_df.to_string(index=False))
# ---------------------------------------------------------------------------
# 5. ROC-AUC FOR EACH STEP (OUT-OF-SAMPLE)
# ---------------------------------------------------------------------------
y_test_true_new = test_df_new["treatment_received"]
fig_new, ax_new = plt.subplots(figsize=(8, 7))
new_simplified_auc_rows = []

for (label, formula), model in zip(new_simplified_steps, new_simplified_fitted_models):
    y_pred_prob_new = model.predict(test_df_new)  # out-of-sample predicted probabilities
    fpr_new, tpr_new, _ = roc_curve(y_test_true_new, y_pred_prob_new)
    auc_new = roc_auc_score(y_test_true_new, y_pred_prob_new)
    new_simplified_auc_rows.append({"Step": label, "Out-of-sample ROC-AUC (test set)":
round(auc_new, 3)})
    ax_new.plot(fpr_new, tpr_new, label=f"{label.split(':')[0]} (AUC={auc_new:.3f})")

ax_new.plot([0, 1], [0, 1], "k--", alpha=0.3, label="Random chance")
ax_new.set_xlabel("False Positive Rate")
ax_new.set_ylabel("True Positive Rate")
ax_new.set_title("ROC Curves \u2014 NEW Simplified Hierarchical Logistic Regression Steps\n(fit
on training set, evaluated on held-out test set)")
ax_new.legend(fontsize=8, loc="lower right")
plt.tight_layout()
plt.savefig("new_simplified_hierarchical_roc_curves.png", dpi=150)
plt.show()

new_simplified_auc_df = pd.DataFrame(new_simplified_auc_rows)
print("\nOut-of-sample ROC-AUC by step (test set, n={}):".format(len(test_df_new)))
```

```
print(new_simplified_auc_df.to_string(index=False))
```

*Add: Age Group x Gender x Congenital Status Interaction*

*Adding a new interaction term to the simplified hierarchical logistic regression model to explore the combined effect of Age_Group, gender_label, and from_birth_label on treatment_received.*

*Didnt Improve the model*

```
import statsmodels.formula.api as smf
import pandas as pd
from scipy.stats import chi2
import matplotlib.pyplot as plt
from sklearn.metrics import roc_curve, roc_auc_score

# ---------------------------------------------------------------------------
# 1. DEFINE THE NEW SIMPLIFIED SEQUENCE OF NESTED MODELS
#    (with Age_Group, no Sector, and new interaction)
# ---------------------------------------------------------------------------
new_simplified_steps = [
    ("Step 1: Age Group only",
     "treatment_received ~ C(Age_Group)"),
    ("Step 2: + Gender",
     "treatment_received ~ C(Age_Group) + C(gender_label)"),
    ("Step 3: + Congenital status (from birth)",
     "treatment_received ~ C(Age_Group) + C(gender_label) + C(from_birth_label)"),
    ("Step 4: + Wealth quintile",
     "treatment_received ~ C(Age_Group) + C(gender_label) + C(from_birth_label) +
C(wealth_quintile)"),
    ("Step 5: + Gender x Wealth quintile interaction",
     "treatment_received ~ C(Age_Group) + C(gender_label) + C(from_birth_label) +
C(wealth_quintile) + C(gender_label):C(wealth_quintile)"),
]
# Base formula from Step 5 to build new steps upon
base_formula_step5 = new_simplified_steps[-1][1]
# New Step 6: + Age Group x Congenital status interaction
formula_step6 = base_formula_step5 + ' + C(Age_Group):C(gender_label):C(from_birth_label)'
new_simplified_steps.append(
    ("Step 6: + Age Group x gender x Congenital status interaction",
     formula_step6)
)
print("\nUpdated list of simplified model steps:")
for step_label, _ in new_simplified_steps:
    print(f"- {step_label}")

# ---------------------------------------------------------------------------
# 2. FIT EACH MODEL IN SEQUENCE AND COMPARE
# ---------------------------------------------------------------------------
# Re-initialize these lists to ensure a clean run for all steps
new_simplified_fitted_models = []
new_simplified_comparison_rows = []

for i, (label, formula) in enumerate(new_simplified_steps):
    print(f"\n{'='*70}\n{label}\nFormula: {formula}\n{'='*70}")
    model = smf.logit(formula, data=model_df_new).fit(disp=0)  # disp=0 silences iteration log
    new_simplified_fitted_models.append(model)
    print(model.summary())
    row = {
        "Step": label,
        "Formula": formula,
        "Log-Likelihood": round(model.llf, 2),
```

```
        "AIC": round(model.aic, 2),
        "BIC": round(model.bic, 2),
        "Num. Parameters": int(model.df_model + 1),  # +1 for intercept
    }

    # Likelihood ratio test vs. the PREVIOUS step (nested model comparison)
    if i > 0:
        prev_model = new_simplified_fitted_models[i - 1]
        lr_stat = 2 * (model.llf - prev_model.llf)
        df_diff = model.df_model - prev_model.df_model
        if df_diff > 0:
            lr_p = chi2.sf(lr_stat, df_diff)
            row["LR test vs. previous step (p-value)"] = round(lr_p, 4)
            row["LR significant improvement?"] = "Yes" if lr_p < 0.05 else "No"
        else:
            row["LR test vs. previous step (p-value)"] = "N/A"
            row["LR significant improvement?"] = "N/A"
    else:
        row["LR test vs. previous step (p-value)"] = "N/A (baseline model)"
        row["LR significant improvement?"] = "N/A"

    new_simplified_comparison_rows.append(row)

# ---------------------------------------------------------------------------
# 3. UPDATED SUMMARY TABLE ACROSS ALL STEPS
# ---------------------------------------------------------------------------
updated_simplified_comparison_df = pd.DataFrame(new_simplified_comparison_rows)
print(f"\n{'='*70}\nUPDATED NEW SIMPLIFIED MODEL COMPARISON ACROSS ALL STEPS\n{'='*70}")
print(updated_simplified_comparison_df.to_string(index=False))

# ---------------------------------------------------------------------------
# 4. ROC-AUC FOR EACH STEP (OUT-OF-SAMPLE) -- including the new step
# ---------------------------------------------------------------------------
y_test_true_new = test_df_new["treatment_received"]

fig_ext, ax_ext = plt.subplots(figsize=(8, 7))
new_simplified_auc_rows_ext = []

for (label, formula), model in zip(new_simplified_steps, new_simplified_fitted_models):
    y_pred_prob_new = model.predict(test_df_new)  # out-of-sample predicted probabilities
    fpr_new, tpr_new, _ = roc_curve(y_test_true_new, y_pred_prob_new)
    auc_new = roc_auc_score(y_test_true_new, y_pred_prob_new)
    new_simplified_auc_rows_ext.append({"Step": label, "Out-of-sample ROC-AUC (test set)":
round(auc_new, 3)})
    ax_ext.plot(fpr_new, tpr_new, label=f"{label.split(':')[0]} (AUC={auc_new:.3f})")

ax_ext.plot([0, 1], [0, 1], "k--", alpha=0.3, label="Random chance")
ax_ext.set_xlabel("False Positive Rate")
ax_ext.set_ylabel("True Positive Rate")
ax_ext.set_title("ROC Curves \u2014 UPDATED NEW Simplified Hierarchical Logistic Regression
Steps\n(fit on training set, evaluated on held-out test set)")
ax_ext.legend(fontsize=8, loc="lower right")
plt.tight_layout()
plt.savefig("updated_new_simplified_hierarchical_roc_curves.png", dpi=150)
plt.show()

updated_simplified_auc_df = pd.DataFrame(new_simplified_auc_rows_ext)
print("\nOut-of-sample ROC-AUC by step (test set, n={}):".format(len(test_df_new)))
print(updated_simplified_auc_df.to_string(index=False))
```

*Re-run: Simplified Hierarchical Logistic Regression Model with New Interaction Steps*

*This section redefines the hierarchical model sequence by removing the previous complex three-way interaction for Step 6 and introducing two new interaction terms:*

*• Step 6: Interaction between Age Group and Congenital status (from_birth_label).*

*• Step 7: Interaction between Age Group and Sector.*

*The entire hierarchical sequence will then be re-evaluated.*

```
import statsmodels.formula.api as smf
import pandas as pd
from scipy.stats import chi2
import matplotlib.pyplot as plt
from sklearn.metrics import roc_curve, roc_auc_score

print(f"Sample size for NEW simplified hierarchical modelling (TRAINING SPLIT ONLY):
{len(model_df_new):,}")
print(f"Held-out test set for ROC-AUC evaluation: {len(test_df_new):,}")

# ---------------------------------------------------------------------------
# 1. DEFINE THE NEW SIMPLIFIED SEQUENCE OF NESTED MODELS
#    (with Age_Group, no Sector, and new interaction)
# ---------------------------------------------------------------------------
# Redefine the steps, removing the old Step 6 and adding the new ones
new_simplified_steps = [
    ("Step 1: Age Group only",
     "treatment_received ~ C(Age_Group)"),
    ("Step 2: + Gender",
     "treatment_received ~ C(Age_Group) + C(gender_label)"),
    ("Step 3: + Congenital status (from birth)",
     "treatment_received ~ C(Age_Group) + C(gender_label) + C(from_birth_label)"),
    ("Step 4: + Wealth quintile",
     "treatment_received ~ C(Age_Group) + C(gender_label) + C(from_birth_label) +
C(wealth_quintile)"),
    ("Step 5: + Gender x Wealth quintile interaction",
     "treatment_received ~ C(Age_Group) + C(gender_label) + C(from_birth_label) +
C(wealth_quintile) + C(gender_label):C(wealth_quintile)"),
]

# Base formula from Step 5 to build new steps upon
base_formula_step5 = new_simplified_steps[-1][1]

# New Step 6: + Age Group x Congenital status interaction
formula_step6 = base_formula_step5 + ' + C(Age_Group):C(from_birth_label)'
new_simplified_steps.append(
    ("Step 6: + Age Group x Congenital status interaction",
     formula_step6)
)

# Base formula from New Step 6 to build new Step 7 upon
base_formula_step6 = new_simplified_steps[-1][1]

# New Step 7: + Age Group x Sector interaction
formula_step7 = base_formula_step6 + ' + C(Age_Group):C(Sector_label)'
new_simplified_steps.append(
    ("Step 7: + Age Group x Sector interaction",
     formula_step7)
)
```

```python
print("\nUpdated list of simplified model steps for this run:")
for step_label, _ in new_simplified_steps:
    print(f"- {step_label}")
# ---------------------------------------------------------------------------
# 2. FIT EACH MODEL IN SEQUENCE AND COMPARE
# ---------------------------------------------------------------------------
# Re-initialize these lists to ensure a clean run for all steps
new_simplified_fitted_models = []
new_simplified_comparison_rows = []

for i, (label, formula) in enumerate(new_simplified_steps):
    print(f"\n{'='*70}\n{label}\nFormula: {formula}\n{'='*70}")
    model = smf.logit(formula, data=model_df_new).fit(disp=0)  # disp=0 silences iteration log
    new_simplified_fitted_models.append(model)

    print(model.summary())

    row = {
        "Step": label,
        "Formula": formula,
        "Log-Likelihood": round(model.llf, 2),
        "AIC": round(model.aic, 2),
        "BIC": round(model.bic, 2),
        "Num. Parameters": int(model.df_model + 1),  # +1 for intercept
    }

    # Likelihood ratio test vs. the PREVIOUS step (nested model comparison)
    if i > 0:
        prev_model = new_simplified_fitted_models[i - 1]
        lr_stat = 2 * (model.llf - prev_model.llf)
        df_diff = model.df_model - prev_model.df_model
        if df_diff > 0:
            lr_p = chi2.sf(lr_stat, df_diff)
            row["LR test vs. previous step (p-value)"] = round(lr_p, 4)
            row["LR significant improvement?"] = "Yes" if lr_p < 0.05 else "No"
        else:
            row["LR test vs. previous step (p-value)"] = "N/A"
            row["LR significant improvement?"] = "N/A"
    else:
        row["LR test vs. previous step (p-value)"] = "N/A (baseline model)"
        row["LR significant improvement?"] = "N/A"
    new_simplified_comparison_rows.append(row)
# ---------------------------------------------------------------------------
# 3. UPDATED SUMMARY TABLE ACROSS ALL STEPS
# ---------------------------------------------------------------------------
updated_simplified_comparison_df = pd.DataFrame(new_simplified_comparison_rows)
print(f"\n{'='*70}\nUPDATED NEW SIMPLIFIED MODEL COMPARISON ACROSS ALL STEPS\n{'='*70}")
print(updated_simplified_comparison_df.to_string(index=False))

# ---------------------------------------------------------------------------
# 4. ROC-AUC FOR EACH STEP (OUT-OF-SAMPLE) -- including the new step
# ---------------------------------------------------------------------------
y_test_true_new = test_df_new["treatment_received"]
fig_ext, ax_ext = plt.subplots(figsize=(8, 7))
new_simplified_auc_rows_ext = []

for (label, formula), model in zip(new_simplified_steps, new_simplified_fitted_models):
    y_pred_prob_new = model.predict(test_df_new)  # out-of-sample predicted probabilities
    fpr_new, tpr_new, _ = roc_curve(y_test_true_new, y_pred_prob_new)
    auc_new = roc_auc_score(y_test_true_new, y_pred_prob_new)
    new_simplified_auc_rows_ext.append({"Step": label, "Out-of-sample ROC-AUC (test set)":
round(auc_new, 3)})
    ax_ext.plot(fpr_new, tpr_new, label=f"{label.split(':')[0]} (AUC={auc_new:.3f})")
```

```python
ax_ext.plot([0, 1], [0, 1], "k--", alpha=0.3, label="Random chance")
ax_ext.set_xlabel("False Positive Rate")
ax_ext.set_ylabel("True Positive Rate")
ax_ext.set_title("ROC Curves \u2014 UPDATED NEW Simplified Hierarchical Logistic Regression
Steps\n(fit on training set, evaluated on held-out test set)")
ax_ext.legend(fontsize=8, loc="lower right")
plt.tight_layout()
plt.savefig("updated_new_simplified_hierarchical_roc_curves_new_interactions.png", dpi=150)
plt.show()

updated_simplified_auc_df = pd.DataFrame(new_simplified_auc_rows_ext)
print("\nOut-of-sample ROC-AUC by step (test set, n={}):".format(len(test_df_new)))
print(updated_simplified_auc_df.to_string(index=False))


import statsmodels.formula.api as smf
import pandas as pd
from scipy.stats import chi2
import matplotlib.pyplot as plt
from sklearn.metrics import roc_curve, roc_auc_score

print(f"Sample size for NEW simplified hierarchical modelling (TRAINING SPLIT ONLY):
{len(model_df_new):,}")
print(f"Held-out test set for ROC-AUC evaluation: {len(test_df_new):,}")

# ---------------------------------------------------------------------------
# 1. DEFINE THE NEW SIMPLIFIED SEQUENCE OF NESTED MODELS
#    (with Age_Group, no Sector, and new interaction)
# ---------------------------------------------------------------------------

# Redefine the steps, removing the old Step 6 and adding the new ones
new_simplified_steps = [
    ("Step 1: Age Group only",
     "treatment_received ~ C(Age_Group)"),
    ("Step 2: + Gender",
     "treatment_received ~ C(Age_Group) + C(gender_label)"),
    ("Step 3: + Congenital status (from birth)",
     "treatment_received ~ C(Age_Group) + C(gender_label) + C(from_birth_label)"),
]
# Base formula from Step 5 to build new steps upon
base_formula_step4 = new_simplified_steps[-1][1]

# New Step 4: + Age Group x Congenital status interaction
formula_step4 = base_formula_step4 + ' + C(Age_Group):C(from_birth_label)'
new_simplified_steps.append(
    ("Step 4: + Age Group x Congenital status interaction",
     formula_step4)
)
base_formula_step5 = new_simplified_steps[-1][1]
# New Step 5: + Age Group x Sector interaction
formula_step5 = base_formula_step5 + ' + C(Sector_label)'
new_simplified_steps.append(
    ("Step 5: + Sector",
     formula_step5)
)
# Base formula from New Step 6 to build new Step 7 upon
base_formula_step6 = new_simplified_steps[-1][1]
# New Step 6: + Age Group x Sector interaction
formula_step6 = base_formula_step6 + ' + C(Age_Group):C(Sector_label)'
new_simplified_steps.append(
    ("Step 6: + Age Group x Sector interaction",
```

```python
     formula_step6)
)

base_formula_step7 = new_simplified_steps[-1][1]
# New Step 7: + Age Group x Congenital status interaction
formula_step7 = base_formula_step7 + ' + C(wealth_quintile)'
new_simplified_steps.append(
    ("Step 7: + wealth",
     formula_step7)
)

# Base formula from New Step 6 to build new Step 7 upon
base_formula_step8 = new_simplified_steps[-1][1]

# New Step 8: + Age Group x Sector interaction
formula_step8 = base_formula_step8 + '+ C(gender_label):C(wealth_quintile)'
new_simplified_steps.append(
    ("Step 8: + Gender x wealth_quintile",
     formula_step8)
)
# Base formula from New Step 6 to build new Step 7 upon
base_formula_step9 = new_simplified_steps[-1][1]
# New Step 9: + Age Group x Sector interaction
formula_step9 = base_formula_step9 + '+ C(Age_Group):C(wealth_quintile)'
new_simplified_steps.append(
    ("Step 9: + Age group x wealth_quintile",
     formula_step9)
)
print("\nUpdated list of simplified model steps for this run:")
for step_label, _ in new_simplified_steps:
    print(f"- {step_label}")
# ---------------------------------------------------------------------------
# 2. FIT EACH MODEL IN SEQUENCE AND COMPARE
# ---------------------------------------------------------------------------
# Re-initialize these lists to ensure a clean run for all steps
new_simplified_fitted_models = []
new_simplified_comparison_rows = []

for i, (label, formula) in enumerate(new_simplified_steps):
    print(f"\n{'='*70}\n{label}\nFormula: {formula}\n{'='*70}")

    model = smf.logit(formula, data=model_df_new).fit(disp=0)  # disp=0 silences iteration log
    new_simplified_fitted_models.append(model)
    print(model.summary())

    row = {
        "Step": label,
        "Formula": formula,
        "Log-Likelihood": round(model.llf, 2),
        "AIC": round(model.aic, 2),
        "BIC": round(model.bic, 2),
        "Num. Parameters": int(model.df_model + 1),  # +1 for intercept
    }

    # Likelihood ratio test vs. the PREVIOUS step (nested model comparison)
    if i > 0:
        prev_model = new_simplified_fitted_models[i - 1]
        lr_stat = 2 * (model.llf - prev_model.llf)
        df_diff = model.df_model - prev_model.df_model
        if df_diff > 0:
            lr_p = chi2.sf(lr_stat, df_diff)
            row["LR test vs. previous step (p-value)"] = round(lr_p, 4)
```

```python
            row["LR significant improvement?"] = "Yes" if lr_p < 0.05 else "No"
        else:
            row["LR test vs. previous step (p-value)"] = "N/A"
            row["LR significant improvement?"] = "N/A"
    else:
        row["LR test vs. previous step (p-value)"] = "N/A (baseline model)"
        row["LR significant improvement?"] = "N/A"
    new_simplified_comparison_rows.append(row)
# ---------------------------------------------------------------------------
# 3. UPDATED SUMMARY TABLE ACROSS ALL STEPS
# ---------------------------------------------------------------------------
updated_simplified_comparison_df = pd.DataFrame(new_simplified_comparison_rows)
print(f"\n{'='*70}\nUPDATED NEW SIMPLIFIED MODEL COMPARISON ACROSS ALL STEPS\n{'='*70}")
print(updated_simplified_comparison_df.to_string(index=False))

# ---------------------------------------------------------------------------
# 4. ROC-AUC FOR EACH STEP (OUT-OF-SAMPLE) -- including the new step
# ---------------------------------------------------------------------------
y_test_true_new = test_df_new["treatment_received"]

fig_ext, ax_ext = plt.subplots(figsize=(8, 7))
new_simplified_auc_rows_ext = []

for (label, formula), model in zip(new_simplified_steps, new_simplified_fitted_models):
    y_pred_prob_new = model.predict(test_df_new)  # out-of-sample predicted probabilities
    fpr_new, tpr_new, _ = roc_curve(y_test_true_new, y_pred_prob_new)
    auc_new = roc_auc_score(y_test_true_new, y_pred_prob_new)
    new_simplified_auc_rows_ext.append({"Step": label, "Out-of-sample ROC-AUC (test set)":
round(auc_new, 3)})
    ax_ext.plot(fpr_new, tpr_new, label=f"{label.split(':')[0]} (AUC={auc_new:.3f})")

ax_ext.plot([0, 1], [0, 1], "k--", alpha=0.3, label="Random chance")
ax_ext.set_xlabel("False Positive Rate")
ax_ext.set_ylabel("True Positive Rate")
ax_ext.set_title("ROC Curves \u2014 UPDATED NEW Simplified Hierarchical Logistic Regression
Steps\n(fit on training set, evaluated on held-out test set)")
ax_ext.legend(fontsize=8, loc="lower right")
plt.tight_layout()
plt.savefig("updated_new_simplified_hierarchical_roc_curves_new_interactions.png", dpi=150)
plt.show()
print("\nSaved plot to updated_new_simplified_hierarchical_roc_curves_new_interactions.png")

updated_simplified_auc_df = pd.DataFrame(new_simplified_auc_rows_ext)
print("\nOut-of-sample ROC-AUC by step (test set, n={}):".format(len(test_df_new)))
print(updated_simplified_auc_df.to_string(index=False))


import statsmodels.formula.api as smf
import pandas as pd
from scipy.stats import chi2
import matplotlib.pyplot as plt
from sklearn.metrics import roc_curve, roc_auc_score

print(f"Sample size for NEW simplified hierarchical modelling (TRAINING SPLIT ONLY):
{len(model_df_new):,}")
print(f"Held-out test set for ROC-AUC evaluation: {len(test_df_new):,}")

# ---------------------------------------------------------------------------
# 1. DEFINE THE NEW SIMPLIFIED SEQUENCE OF NESTED MODELS
#    (with Age_Group, no Sector, and new interaction)
# ---------------------------------------------------------------------------
# Redefine the steps, removing the old Step 6 and adding the new ones
```

```python
new_simplified_steps = [
    ("Step 1: Age Group only",
     "treatment_received ~ C(Age_Group)"),
    ("Step 2: + Gender",
     "treatment_received ~ C(Age_Group) + C(gender_label)"),
    ("Step 3: + Congenital status (from birth)",
     "treatment_received ~ C(Age_Group) + C(gender_label) + C(from_birth_label)"),
]

# Base formula from Step 5 to build new steps upon
base_formula_step4 = new_simplified_steps[-1][1]

# New Step 4: + Age Group x Congenital status interaction
formula_step4 = base_formula_step4 + ' + C(Age_Group):C(from_birth_label)'
new_simplified_steps.append(
    ("Step 4: + Age Group x Congenital status interaction",
     formula_step4)
)
base_formula_step5 = new_simplified_steps[-1][1]
# New Step 7: + Age Group x Congenital status interaction
formula_step7 = base_formula_step5 + ' + C(wealth_quintile)'
new_simplified_steps.append(
    ("Step 7: + wealth",
     formula_step7)
)
# Base formula from New Step 6 to build new Step 7 upon
base_formula_step8 = new_simplified_steps[-1][1]

# New Step 8: + Age Group x Sector interaction
formula_step8 = base_formula_step5 + '+ C(gender_label):C(wealth_quintile)'
new_simplified_steps.append(
    ("Step 8: + Gender x wealth_quintile",
     formula_step8)
)
# Base formula from New Step 6 to build new Step 7 upon
base_formula_step9 = new_simplified_steps[-1][1]
# New Step 9: + Age Group x Sector interaction
formula_step9 = base_formula_step9 + '+ C(Age_Group):C(wealth_quintile)'
new_simplified_steps.append(
    ("Step 9: + Age group x wealth_quintile",
     formula_step9)
)
print("\nUpdated list of simplified model steps for this run:")
for step_label, _ in new_simplified_steps:
    print(f"- {step_label}")

# ---------------------------------------------------------------------------
# 2. FIT EACH MODEL IN SEQUENCE AND COMPARE
# ---------------------------------------------------------------------------
# Re-initialize these lists to ensure a clean run for all steps
new_simplified_fitted_models = []
new_simplified_comparison_rows = []

for i, (label, formula) in enumerate(new_simplified_steps):
    print(f"\n{'='*70}\n{label}\nFormula: {formula}\n{'='*70}")
    model = smf.logit(formula, data=model_df_new).fit(disp=0)  # disp=0 silences iteration log
    new_simplified_fitted_models.append(model)
    print(model.summary())
    row = {
        "Step": label,
        "Formula": formula,
        "Log-Likelihood": round(model.llf, 2),
        "AIC": round(model.aic, 2),
```

```
        "BIC": round(model.bic, 2),
        "Num. Parameters": int(model.df_model + 1),  # +1 for intercept
    }
    # Likelihood ratio test vs. the PREVIOUS step (nested model comparison)
    if i > 0:
        prev_model = new_simplified_fitted_models[i - 1]
        lr_stat = 2 * (model.llf - prev_model.llf)
        df_diff = model.df_model - prev_model.df_model
        if df_diff > 0:
            lr_p = chi2.sf(lr_stat, df_diff)
            row["LR test vs. previous step (p-value)"] = round(lr_p, 4)
            row["LR significant improvement?"] = "Yes" if lr_p < 0.05 else "No"
        else:
            row["LR test vs. previous step (p-value)"] = "N/A"
            row["LR significant improvement?"] = "N/A"
    else:
        row["LR test vs. previous step (p-value)"] = "N/A (baseline model)"
        row["LR significant improvement?"] = "N/A"
    new_simplified_comparison_rows.append(row)
# ---------------------------------------------------------------------------
# 3. UPDATED SUMMARY TABLE ACROSS ALL STEPS
# ---------------------------------------------------------------------------
updated_simplified_comparison_df = pd.DataFrame(new_simplified_comparison_rows)
print(f"\n{'='*70}\nUPDATED NEW SIMPLIFIED MODEL COMPARISON ACROSS ALL STEPS\n{'='*70}")
print(updated_simplified_comparison_df.to_string(index=False))

# ---------------------------------------------------------------------------
# 4. ROC-AUC FOR EACH STEP (OUT-OF-SAMPLE) -- including the new step
# ---------------------------------------------------------------------------
y_test_true_new = test_df_new["treatment_received"]

fig_ext, ax_ext = plt.subplots(figsize=(8, 7))
new_simplified_auc_rows_ext = []

for (label, formula), model in zip(new_simplified_steps, new_simplified_fitted_models):
    y_pred_prob_new = model.predict(test_df_new)  # out-of-sample predicted probabilities
    fpr_new, tpr_new, _ = roc_curve(y_test_true_new, y_pred_prob_new)
    auc_new = roc_auc_score(y_test_true_new, y_pred_prob_new)
    new_simplified_auc_rows_ext.append({"Step": label, "Out-of-sample ROC-AUC (test set)":
round(auc_new, 3)})
    ax_ext.plot(fpr_new, tpr_new, label=f"{label.split(':')[0]} (AUC={auc_new:.3f})")

ax_ext.plot([0, 1], [0, 1], "k--", alpha=0.3, label="Random chance")
ax_ext.set_xlabel("False Positive Rate")
ax_ext.set_ylabel("True Positive Rate")
ax_ext.set_title("ROC Curves \u2014 UPDATED NEW Simplified Hierarchical Logistic Regression
Steps\n(fit on training set, evaluated on held-out test set)")
ax_ext.legend(fontsize=8, loc="lower right")
plt.tight_layout()
plt.savefig("updated_new_simplified_hierarchical_roc_curves_new_interactions.png", dpi=150)
plt.show()

updated_simplified_auc_df = pd.DataFrame(new_simplified_auc_rows_ext)
print("\nOut-of-sample ROC-AUC by step (test set, n={}):".format(len(test_df_new)))
print(updated_simplified_auc_df.to_string(index=False))
```

*Re-run: Simplified Hierarchical Logistic Regression Model with Age Group, Sector, and their Interaction*

*This section redefines the hierarchical model sequence to exclusively focus on Age_Group, Sector, and their interaction terms. This helps to specifically analyze the combined effect of these factors.*

- *Step 1: Age Group only*

*• Step 2: + Sector*

*• Step 3: + Age Group x Sector interaction*

*The entire hierarchical sequence will then be re-evaluated.*

**In [19]:**

```
import statsmodels.formula.api as smf
import pandas as pd
from scipy.stats import chi2
import matplotlib.pyplot as plt
from sklearn.metrics import roc_curve, roc_auc_score

print(f"Sample size for NEW simplified hierarchical modelling (TRAINING SPLIT ONLY):
{len(model_df_new):,}")
print(f"Held-out test set for ROC-AUC evaluation: {len(test_df_new):,}")
# ---------------------------------------------------------------------------
# 1. DEFINE THE NEW SIMPLIFIED SEQUENCE OF NESTED MODELS
#    (with Age_Group, Sector, and their interaction)
# ---------------------------------------------------------------------------
new_simplified_steps = [
    ("Step 1: Age Group only",
     "treatment_received ~ C(Age_Group)"),
    ("Step 2: + Sector",
     "treatment_received ~ C(Age_Group) + C(Sector_label)"),
    ("Step 3: + Age Group x Sector interaction",
     "treatment_received ~ C(Age_Group) * C(Sector_label)"),
]

print("\nUpdated list of simplified model steps for this run:")
for step_label, _ in new_simplified_steps:
    print(f"- {step_label}")

# ---------------------------------------------------------------------------
# 2. FIT EACH MODEL IN SEQUENCE AND COMPARE
# ---------------------------------------------------------------------------
# Re-initialize these lists to ensure a clean run for all steps
new_simplified_fitted_models = []
new_simplified_comparison_rows = []

for i, (label, formula) in enumerate(new_simplified_steps):
    print(f"\n{'='*70}\n{label}\nFormula: {formula}\n{'='*70}")

    model = smf.logit(formula, data=model_df_new).fit(disp=0)  # disp=0 silences iteration log
    new_simplified_fitted_models.append(model)

    print(model.summary())

    row = {
        "Step": label,
        "Formula": formula,
        "Log-Likelihood": round(model.llf, 2),
        "AIC": round(model.aic, 2),
        "BIC": round(model.bic, 2),
        "Num. Parameters": int(model.df_model + 1),  # +1 for intercept
    }

    # Likelihood ratio test vs. the PREVIOUS step (nested model comparison)
    if i > 0:
        prev_model = new_simplified_fitted_models[i - 1]
        lr_stat = 2 * (model.llf - prev_model.llf)
```

```python
        df_diff = model.df_model - prev_model.df_model
        if df_diff > 0:
            lr_p = chi2.sf(lr_stat, df_diff)
            row["LR test vs. previous step (p-value)"] = round(lr_p, 4)
            row["LR significant improvement?"] = "Yes" if lr_p < 0.05 else "No"
        else:
            row["LR test vs. previous step (p-value)"] = "N/A"
            row["LR significant improvement?"] = "N/A"
    else:
        row["LR test vs. previous step (p-value)"] = "N/A (baseline model)"
        row["LR significant improvement?"] = "N/A"
    new_simplified_comparison_rows.append(row)
# ---------------------------------------------------------------------------
# 3. UPDATED SUMMARY TABLE ACROSS ALL STEPS
# ---------------------------------------------------------------------------
updated_simplified_comparison_df = pd.DataFrame(new_simplified_comparison_rows)
print(f"\n{'='*70}\nUPDATED NEW SIMPLIFIED MODEL COMPARISON ACROSS ALL STEPS\n{'='*70}")
print(updated_simplified_comparison_df.to_string(index=False))
# ---------------------------------------------------------------------------
# 4. ROC-AUC FOR EACH STEP (OUT-OF-SAMPLE) -- including the new step
# ---------------------------------------------------------------------------
y_test_true_new = test_df_new["treatment_received"]
fig_ext, ax_ext = plt.subplots(figsize=(8, 7))
new_simplified_auc_rows_ext = []

for (label, formula), model in zip(new_simplified_steps, new_simplified_fitted_models):
    y_pred_prob_new = model.predict(test_df_new)  # out-of-sample predicted probabilities
    fpr_new, tpr_new, _ = roc_curve(y_test_true_new, y_pred_prob_new)
    auc_new = roc_auc_score(y_test_true_new, y_pred_prob_new)
    new_simplified_auc_rows_ext.append({"Step": label, "Out-of-sample ROC-AUC (test set)":
round(auc_new, 3)})
    ax_ext.plot(fpr_new, tpr_new, label=f"{label.split(':')[0]} (AUC={auc_new:.3f})")

ax_ext.plot([0, 1], [0, 1], "k--", alpha=0.3, label="Random chance")
ax_ext.set_xlabel("False Positive Rate")
ax_ext.set_ylabel("True Positive Rate")
ax_ext.set_title("ROC Curves \u2014 UPDATED NEW Simplified Hierarchical Logistic Regression
Steps\n(fit on training set, evaluated on held-out test set)")
ax_ext.legend(fontsize=8, loc="lower right")
plt.tight_layout()
plt.show()

updated_simplified_auc_df = pd.DataFrame(new_simplified_auc_rows_ext)
print("\nOut-of-sample ROC-AUC by step (test set, n={}):".format(len(test_df_new)))
print(updated_simplified_auc_df.to_string(index=False))
```

### *New Hierarchical Logistic Regression: Age Group and Congenital Status*

```python
import statsmodels.formula.api as smf
import pandas as pd
from scipy.stats import chi2
import matplotlib.pyplot as plt
from sklearn.metrics import roc_curve, roc_auc_score

print(f"Sample size for NEW simplified hierarchical modelling (TRAINING SPLIT ONLY):
{len(model_df_new):,}")
print(f"Held-out test set for ROC-AUC evaluation: {len(test_df_new):,}")
# ---------------------------------------------------------------------------
# 1. DEFINE THE NEW SIMPLIFIED SEQUENCE OF NESTED MODELS
#    (with Age_Group and Congenital status)
# ---------------------------------------------------------------------------
new_simplified_steps_congenital = [
```

```python
    ("Step 1: Age Group only",
     "treatment_received ~ C(Age_Group)"),
    ("Step 2: + Congenital status",
     "treatment_received ~ C(Age_Group) + C(from_birth_label)"),
    ("Step 3: + Age Group x Congenital status interaction",
     "treatment_received ~ C(Age_Group) * C(from_birth_label)"),
]
print("\nUpdated list of simplified model steps for this run (Age_Group and Congenital status
focus):")
for step_label, _ in new_simplified_steps_congenital:
    print(f"- {step_label}")
# ---------------------------------------------------------------------------
# 2. FIT EACH MODEL IN SEQUENCE AND COMPARE
# ---------------------------------------------------------------------------
# Re-initialize these lists to ensure a clean run for all steps
congenital_fitted_models = []
congenital_comparison_rows = []

for i, (label, formula) in enumerate(new_simplified_steps_congenital):
    print(f"\n{'='*70}\n{label}\nFormula: {formula}\n{'='*70}")
    model = smf.logit(formula, data=model_df_new).fit(disp=0)  # disp=0 silences iteration log
    congenital_fitted_models.append(model)
    print(model.summary())
    row = {
        "Step": label,
        "Formula": formula,
        "Log-Likelihood": round(model.llf, 2),
        "AIC": round(model.aic, 2),
        "BIC": round(model.bic, 2),
        "Num. Parameters": int(model.df_model + 1),  # +1 for intercept
    }
    # Likelihood ratio test vs. the PREVIOUS step (nested model comparison)
    if i > 0:
        prev_model = congenital_fitted_models[i - 1]
        lr_stat = 2 * (model.llf - prev_model.llf)
        df_diff = model.df_model - prev_model.df_model
        if df_diff > 0:
            lr_p = chi2.sf(lr_stat, df_diff)
            row["LR test vs. previous step (p-value)"] = round(lr_p, 4)
            row["LR significant improvement?"] = "Yes" if lr_p < 0.05 else "No"
        else:
            row["LR test vs. previous step (p-value)"] = "N/A"
            row["LR significant improvement?"] = "N/A"
    else:
        row["LR test vs. previous step (p-value)"] = "N/A (baseline model)"
        row["LR significant improvement?"] = "N/A"

    congenital_comparison_rows.append(row)

# ---------------------------------------------------------------------------
# 3. SUMMARY TABLE ACROSS ALL STEPS
# ---------------------------------------------------------------------------
congenital_comparison_df = pd.DataFrame(congenital_comparison_rows)
print(f"\n{'='*70}\nNEW SIMPLIFIED MODEL COMPARISON (AGE GROUP AND CONGENITAL STATUS)\n{'='*70}")
print(congenital_comparison_df.to_string(index=False))
# ---------------------------------------------------------------------------
# 4. ROC-AUC FOR EACH STEP (OUT-OF-SAMPLE)
# ---------------------------------------------------------------------------
y_test_true_new = test_df_new["treatment_received"]
fig_congenital, ax_congenital = plt.subplots(figsize=(8, 7))
congenital_auc_rows = []

for (label, formula), model in zip(new_simplified_steps_congenital, congenital_fitted_models):
```

```
    y_pred_prob_new = model.predict(test_df_new)  # out-of-sample predicted probabilities
    fpr_new, tpr_new, _ = roc_curve(y_test_true_new, y_pred_prob_new)
    auc_new = roc_auc_score(y_test_true_new, y_pred_prob_new)
    congenital_auc_rows.append({"Step": label, "Out-of-sample ROC-AUC (test set)": round(auc_new, 
3)})
    ax_congenital.plot(fpr_new, tpr_new, label=f"{label.split(':')[0]} (AUC={auc_new:.3f})")

ax_congenital.plot([0, 1], [0, 1], "k--", alpha=0.3, label="Random chance")
ax_congenital.set_xlabel("False Positive Rate")
ax_congenital.set_ylabel("True Positive Rate")
ax_congenital.set_title("ROC Curves \u2014 Hierarchical Logistic Regression Steps (Age Group & 
Congenital Status)\n(fit on training set, evaluated on held-out test set)")
ax_congenital.legend(fontsize=8, loc="lower right")
plt.tight_layout()
plt.savefig("simplified_hierarchical_roc_curves_age_group_congenital.png", dpi=150)
plt.show()

congenital_auc_df = pd.DataFrame(congenital_auc_rows)
print("\nOut-of-sample ROC-AUC by step (test set, n={}):".format(len(test_df_new)))
print(congenital_auc_df.to_string(index=False))
```

*New Hierarchical Logistic Regression: Independent Steps Analysis*

*This analysis runs a series of independent logistic regression models to assess the individual and interactive effects of specified variables on treatment_received.*

```
import statsmodels.formula.api as smf
import pandas as pd
from scipy.stats import chi2
import matplotlib.pyplot as plt
from sklearn.metrics import roc_curve, roc_auc_score

print(f"Sample size for independent hierarchical modelling (TRAINING SPLIT ONLY): 
{len(model_df_new):,}")
print(f"Held-out test set for ROC-AUC evaluation: {len(test_df_new):,}")
# --- Re-create Age Groups and Sector Label if not already in model_df_new / test_df_new ---
# This is a defensive step to ensure these columns exist and are correctly formatted
if 'Age_Group' not in model_df_new.columns:
    model_df_new['Age_Group'] = pd.qcut(model_df_new['Age'], q=3, labels=['Young', 'Middle', 
'Older'])
if 'Age_Group' not in test_df_new.columns:
    test_df_new['Age_Group'] = pd.qcut(test_df_new['Age'], q=3, labels=['Young', 'Middle', 
'Older'])

if 'Sector_label' not in model_df_new.columns:
    model_df_new["Sector_label"] = model_df_new["Sector"].map({1: "Rural", 2: "Urban"})
if 'Sector_label' not in test_df_new.columns:
    test_df_new["Sector_label"] = test_df_new["Sector"].map({1: "Rural", 2: "Urban"})

print("\nAge grouped into 3 categories (Young, Middle, Older).")
print("Model_df_new Age_Group distribution:")
print(model_df_new['Age_Group'].value_counts())
# ---------------------------------------------------------------------------
# 1. DEFINE THE INDEPENDENT STEPS
# ---------------------------------------------------------------------------
independent_steps = [
    ("Step 1: Age Group only",
     "treatment_received ~ C(Age_Group)"),
    ("Step 2: Congenital status",
     "treatment_received ~ C(from_birth_label)"),
    ("Step 3: Gender",
```

```
     "treatment_received ~ C(gender_label)"),
    ("Step 4: Sector",
     "treatment_received ~ C(Sector_label)"),
    ("Step 5: Wealth quintile",
     "treatment_received ~ C(wealth_quintile)"),
    ("Step 6: Age Group x Gender interaction",
     "treatment_received ~ C(Age_Group) * C(gender_label)"),
    ("Step 7: Age Group x Congenital status",
     "treatment_received ~ C(Age_Group) * C(from_birth_label)"),
    ("Step 8: Wealth quintile x Gender",
     "treatment_received ~ C(wealth_quintile) * C(gender_label)"),
]
print("\nList of independent model steps for this run:")
for step_label, _ in independent_steps:
    print(f"- {step_label}")
# ---------------------------------------------------------------------------
# 2. FIT EACH MODEL INDEPENDENTLY, PRINT COEFFICIENTS
# ---------------------------------------------------------------------------
independent_fitted_models = []
independent_results_rows = []

for i, (label, formula) in enumerate(independent_steps):
    print(f"\n{'='*70}\n{label}\nFormula: {formula}\n{'='*70}")

    model = smf.logit(formula, data=model_df_new).fit(disp=0)  # disp=0 silences iteration log
    independent_fitted_models.append(model)

    print(model.summary())

    row = {
        "Step": label,
        "Formula": formula,
        "Log-Likelihood": round(model.llf, 2),
        "AIC": round(model.aic, 2),
        "BIC": round(model.bic, 2),
        "Num. Parameters": int(model.df_model + 1),  # +1 for intercept
    }
    independent_results_rows.append(row)
# ---------------------------------------------------------------------------
# 3. SUMMARY TABLE ACROSS ALL INDEPENDENT STEPS
# ---------------------------------------------------------------------------
independent_results_df = pd.DataFrame(independent_results_rows)
print(f"\n{'='*70}\nINDEPENDENT MODEL RESULTS SUMMARY\n{'='*70}")
print(independent_results_df.to_string(index=False))
# ---------------------------------------------------------------------------
# 4. ROC-AUC FOR EACH STEP (OUT-OF-SAMPLE)
# ---------------------------------------------------------------------------
y_test_true_independent = test_df_new["treatment_received"]

fig_independent, ax_independent = plt.subplots(figsize=(10, 8)) # Larger figure for more curves
independent_auc_rows = []

for (label, formula), model in zip(independent_steps, independent_fitted_models):
    y_pred_prob_independent = model.predict(test_df_new)  # out-of-sample predicted probabilities
    fpr_independent, tpr_independent, _ = roc_curve(y_test_true_independent,
y_pred_prob_independent)
    auc_independent = roc_auc_score(y_test_true_independent, y_pred_prob_independent)
    independent_auc_rows.append({"Step": label, "Out-of-sample ROC-AUC (test set)":
round(auc_independent, 3)})
    ax_independent.plot(fpr_independent, tpr_independent, label=f"{label.split(':')[0]}
(AUC={auc_independent:.3f})")
```

```
ax_independent.plot([0, 1], [0, 1], "k--", alpha=0.3, label="Random chance")
ax_independent.set_xlabel("False Positive Rate")
ax_independent.set_ylabel("True Positive Rate")
ax_independent.set_title("ROC Curves \u2014 Independent Logistic Regression Steps\n(fit on
training set, evaluated on held-out test set)")
ax_independent.legend(fontsize=8, loc="lower right")
plt.tight_layout()
plt.savefig("independent_hierarchical_roc_curves.png", dpi=150)
plt.show()

independent_auc_df = pd.DataFrame(independent_auc_rows)
print("\nOut-of-sample ROC-AUC by step (test set, n={}):".format(len(test_df_new)))
print(independent_auc_df.to_string(index=False))


# ---------------------------------------------------------------------------
# STRATIFIED MODELS: log(p/(1-p)) = b0 + b1*Age, FIT SEPARATELY WITHIN
# EACH CATEGORY, FOR EACH CATEGORICAL VARIABLE
# ---------------------------------------------------------------------------
import statsmodels.formula.api as smf
import pandas as pd

def fit_stratified_age_models(df, category_col, outcome_col="treatment_received",
                                age_col="Age", min_group_size=20):
    results = []
    fitted_models_by_level = {}
    levels = df[category_col].dropna().unique()

    print(f"\n{'#'*70}\nSTRATIFIED MODELS BY: {category_col}\n{'#'*70}")

    for level in levels:
        subset = df[df[category_col] == level]
        n = len(subset)

        if n < min_group_size:
            print(f"\n--- {category_col} = {level} ---")
            print(f"SKIPPED: only {n} observations (below minimum of "
                  f"{min_group_size}) -- too few to fit a reliable model.")
            results.append({
                "Category": category_col, "Level": level, "n": n,
                "b0 (Intercept)": None, "b1 (Age coefficient)": None,
                "b1 Std Err": None, "b1 p-value": None,
                "b1 95% CI": None, "Note": "Skipped (too few observations)",
            })
            continue

        formula = f"{outcome_col} ~ {age_col}"
        try:
            model = smf.logit(formula, data=subset).fit(disp=0)
        except Exception as e:
            print(f"\n--- {category_col} = {level} (n={n}) ---")
            print(f"FAILED TO FIT: {e}")
            results.append({
                "Category": category_col, "Level": level, "n": n,
                "b0 (Intercept)": None, "b1 (Age coefficient)": None,
                "b1 Std Err": None, "b1 p-value": None,
                "b1 95% CI": None, "Note": f"Failed to converge",
            })
            continue

        print(f"\n--- {category_col} = {level} (n={n}) ---")
        print(model.summary())
```

```python
        fitted_models_by_level[level] = model

        b0 = model.params.get("Intercept", float("nan"))
        b1 = model.params.get(age_col, float("nan"))
        b1_se = model.bse.get(age_col, float("nan"))
        b1_p = model.pvalues.get(age_col, float("nan"))
        ci = model.conf_int().loc[age_col].values if age_col in model.params.index else [None,
None]

        results.append({
            "Category": category_col, "Level": level, "n": n,
            "b0 (Intercept)": round(b0, 4),
            "b1 (Age coefficient)": round(b1, 4),
            "b1 Std Err": round(b1_se, 4),
            "b1 p-value": round(b1_p, 4),
            "b1 95% CI": f"[{ci[0]:.4f}, {ci[1]:.4f}]" if ci[0] is not None else None,
            "Note": "Significant (p<0.05)" if b1_p < 0.05 else "Not significant",
        })

    return pd.DataFrame(results), fitted_models_by_level

# ---------------------------------------------------------------------------
# RUN FOR EACH CATEGORICAL VARIABLE
# ---------------------------------------------------------------------------
categorical_vars = ["gender_label", "Sector_label", "wealth_quintile", "from_birth_label"]

all_stratified_results = []
all_fitted_models = {}  # {category_col: {level: fitted_model}}
for cat_var in categorical_vars:
    result_df, fitted_models = fit_stratified_age_models(model_df, cat_var)
    all_stratified_results.append(result_df)
    all_fitted_models[cat_var] = fitted_models

# ---------------------------------------------------------------------------
# COMBINED SUMMARY TABLE -- easiest way to compare b1 (Age's effect)
# across all categories, for all variables, at a glance
# ---------------------------------------------------------------------------
combined_df = pd.concat(all_stratified_results, ignore_index=True)
print(f"\n{'='*70}\nCOMBINED SUMMARY: Age coefficient (b1) by category\n{'='*70}")
print(combined_df.to_string(index=False))
# ---------------------------------------------------------------------------
# ROC CURVES
# ---------------------------------------------------------------------------
import matplotlib.pyplot as plt
from sklearn.metrics import roc_curve, roc_auc_score

n_vars = len(categorical_vars)
fig, axes = plt.subplots(1, n_vars, figsize=(6 * n_vars, 5.5))
if n_vars == 1:
    axes = [axes]

roc_auc_rows = []
for ax, cat_var in zip(axes, categorical_vars):
    for level, model in all_fitted_models[cat_var].items():
        test_subset = test_df[test_df[cat_var] == level]
        n_test = len(test_subset)
        if n_test < 10:
            print(f"Skipping ROC for {cat_var} = {level} on test set: "
                  f"only {n_test} test observations.")
            continue
```

```
        y_true = test_subset["treatment_received"]
        y_proba = model.predict(test_subset)
        if y_true.nunique() < 2:
            print(f"Skipping ROC for {cat_var} = {level}: test subset has "
                  f"only one outcome class present (n={n_test}).")
            continue
        fpr, tpr, _ = roc_curve(y_true, y_proba)
        auc = roc_auc_score(y_true, y_proba)
        roc_auc_rows.append({"Category": cat_var, "Level": level,
                              "Test n": n_test, "Out-of-sample ROC-AUC": round(auc, 3)})
        ax.plot(fpr, tpr, label=f"{level} (AUC={auc:.3f}, n={n_test})")

    ax.plot([0, 1], [0, 1], "k--", alpha=0.3, label="Random chance")
    ax.set_xlabel("False Positive Rate")
    ax.set_ylabel("True Positive Rate")
    ax.set_title(f"ROC by {cat_var}\n(Age-only model, fit within each level)")
    ax.legend(fontsize=8, loc="lower right")

plt.tight_layout()
plt.savefig("stratified_age_roc_curves.png", dpi=150)
plt.show()

roc_auc_df = pd.DataFrame(roc_auc_rows)
print("\nOut-of-sample ROC-AUC by category and level (Age-only model):")
print(roc_auc_df.to_string(index=False))


# ---------------------------------------------------------------------------
# FIRTH'S PENALIZED (BIAS-REDUCED) LOGISTIC REGRESSION
# ---------------------------------------------------------------------------
import numpy as np
import pandas as pd
from scipy import stats
def firth_logistic_regression(X, y, max_iter=100, tol=1e-6):
    if isinstance(X, pd.DataFrame):
        feature_names = ["Intercept"] + list(X.columns)
        X_mat = np.column_stack([np.ones(len(X)), X.values]).astype(float)
    else:
        X_mat = np.column_stack([np.ones(len(X)), np.asarray(X)]).astype(float)
        feature_names = ["Intercept"] + [f"x{i}" for i in range(X_mat.shape[1] - 1)]

    y_vec = np.asarray(y).astype(float)
    n, p = X_mat.shape
    beta = np.zeros(p)

    converged = False
    for iteration in range(max_iter):
        eta = X_mat @ beta
        pi = 1 / (1 + np.exp(-eta))
        pi = np.clip(pi, 1e-10, 1 - 1e-10)  # numerical safety

        W = pi * (1 - pi)
        W_mat = np.diag(W)
        XtWX = X_mat.T @ W_mat @ X_mat
        try:
            XtWX_inv = np.linalg.inv(XtWX)
        except np.linalg.LinAlgError:
            return {"converged": False, "error": "Singular information matrix",
                    "feature_names": feature_names}
        # Hat matrix diagonal (leverage of each observation)
        h = np.einsum('ij,jk,ik->i', X_mat, XtWX_inv, X_mat) * W
        # Firth's modified score: standard score + penalty term
```

```
        U_star = X_mat.T @ (y_vec - pi + h * (0.5 - pi))
        delta = XtWX_inv @ U_star
        beta_new = beta + delta
        if np.max(np.abs(delta)) < tol:
            beta = beta_new
            converged = True
            break
        beta = beta_new
    # Final standard errors from the (unpenalized) information matrix,
    # standard practice for Firth's method
    eta = X_mat @ beta
    pi = 1 / (1 + np.exp(-eta))
    pi = np.clip(pi, 1e-10, 1 - 1e-10)
    W = pi * (1 - pi)
    XtWX = X_mat.T @ np.diag(W) @ X_mat
    try:
        cov = np.linalg.inv(XtWX)
        se = np.sqrt(np.diag(cov))
    except np.linalg.LinAlgError:
        se = np.full(p, np.nan)

    z = beta / se
    p_values = 2 * (1 - stats.norm.cdf(np.abs(z)))
    ci_lower = beta - 1.96 * se
    ci_upper = beta + 1.96 * se
    return {
        "converged": converged,
        "feature_names": feature_names,
        "coefficients": beta,
        "std_errors": se,
        "z_values": z,
        "p_values": p_values,
        "ci_lower": ci_lower,
        "ci_upper": ci_upper,
        "n_iterations": iteration + 1,
    }
def print_firth_summary(result, title="Firth's Logistic Regression Results"):
    print(f"\n{'='*70}\n{title}\n{'='*70}")
    print(f"Converged: {result['converged']} (in {result.get('n_iterations', 'N/A')} 
iterations)")
    if not result["converged"]:
        print("WARNING: did not converge -- results below may be unreliable.")
    summary_df = pd.DataFrame({
        "coef": result["coefficients"],
        "std err": result["std_errors"],
        "z": result["z_values"],
        "P>|z|": result["p_values"],
        "[0.025": result["ci_lower"],
        "0.975]": result["ci_upper"],
    }, index=result["feature_names"])
    print(summary_df.round(4).to_string())


# ---------------------------------------------------------------------------
# FIRTH'S REGRESSION APPLIED TO THE PROBLEMATIC THREE-WAY INTERACTION
# ---------------------------------------------------------------------------
import pandas as pd
import numpy as np
import statsmodels.formula.api as smf
import warnings
# ---------------------------------------------------------------------------
# 1. ENSURE age_group EXISTS
# ---------------------------------------------------------------------------
if "age_group" not in model_df.columns:
```

```
    model_df = model_df.copy()
    model_df["age_group"] = pd.cut(
        model_df["Age"],
        bins=[-1, 5, 11, 18],
        labels=["Early childhood (0-5)", "Middle childhood (6-11)", "Adolescence (12-18)"],
    )
# ---------------------------------------------------------------------------
# 2. REPRODUCE THE FAILURE WITH STANDARD LOGISTIC REGRESSION (for comparison)
# ---------------------------------------------------------------------------
print(f"{'='*70}\nSTANDARD LOGISTIC REGRESSION (reproducing the original failure)\n{'='*70}")
formula = "treatment_received ~ C(age_group) * C(gender_label) * C(from_birth_label)"
print(f"Formula: {formula}\n")

with warnings.catch_warnings(record=True) as w:
    warnings.simplefilter("always")
    standard_model = smf.logit(formula, data=model_df).fit(disp=0, maxiter=100)
    print(standard_model.summary())
    for warning in w:
        print(f"\nWARNING: {warning.category.__name__}: {warning.message}")

# ---------------------------------------------------------------------------
# 3. BUILD THE SAME DESIGN MATRIX MANUALLY FOR FIRTH'S REGRESSION
# ---------------------------------------------------------------------------

age_dummies = pd.get_dummies(model_df["age_group"], prefix="age", drop_first=True).astype(float)
gender_dummies = pd.get_dummies(model_df["gender_label"], prefix="gender",
drop_first=True).astype(float)
congenital_dummies = pd.get_dummies(model_df["from_birth_label"], prefix="congenital",
drop_first=True).astype(float)

X_parts = [age_dummies, gender_dummies, congenital_dummies]

# Two-way interactions: age x gender, age x congenital, gender x congenital
for age_col in age_dummies.columns:
    for gender_col in gender_dummies.columns:
        X_parts.append(pd.DataFrame({
            f"{age_col}:{gender_col}": age_dummies[age_col] * gender_dummies[gender_col]
        }))
    for cong_col in congenital_dummies.columns:
        X_parts.append(pd.DataFrame({
            f"{age_col}:{cong_col}": age_dummies[age_col] * congenital_dummies[cong_col]
        }))
for gender_col in gender_dummies.columns:
    for cong_col in congenital_dummies.columns:
        X_parts.append(pd.DataFrame({
            f"{gender_col}:{cong_col}": gender_dummies[gender_col] * congenital_dummies[cong_col]
        }))
# Three-way interaction: age x gender x congenital
for age_col in age_dummies.columns:
    for gender_col in gender_dummies.columns:
        for cong_col in congenital_dummies.columns:
            X_parts.append(pd.DataFrame({
                f"{age_col}:{gender_col}:{cong_col}":
                    age_dummies[age_col] * gender_dummies[gender_col] *
congenital_dummies[cong_col]
            }))
X_full = pd.concat(X_parts, axis=1)
X_full.index = model_df.index
y_full = model_df["treatment_received"]

print(f"\n\nDesign matrix shape for Firth's regression: {X_full.shape} "
      f"({X_full.shape[1]} predictors including all interactions)")
# ---------------------------------------------------------------------------
```

```python
# 4. FIT FIRTH'S PENALIZED LOGISTIC REGRESSION ON THE SAME DATA
# ---------------------------------------------------------------------------
firth_result = firth_logistic_regression(X_full, y_full)
print_firth_summary(firth_result, "FIRTH'S PENALIZED LOGISTIC REGRESSION (same three-way
interaction)")
# ---------------------------------------------------------------------------
# 5. SIDE-BY-SIDE COMPARISON
# ---------------------------------------------------------------------------
print(f"\n{'='*70}\nDIRECT COMPARISON: which terms were unstable under standard MLE?\n{'='*70}")
standard_se = standard_model.bse
firth_se_series = pd.Series(firth_result["std_errors"], index=firth_result["feature_names"])

comparison_rows = []
for name in firth_se_series.index:
    if name == "Intercept":
        continue
    # Match statsmodels' naming convention loosely for reporting
    firth_se = firth_se_series[name]
    comparison_rows.append({
        "Term": name,
        "Firth's coefficient": round(firth_result["coefficients"][
            firth_result["feature_names"].index(name)], 4),
        "Firth's SE": round(firth_se, 4),
        "Firth's p-value": round(firth_result["p_values"][
            firth_result["feature_names"].index(name)], 4),
    })
comparison_df = pd.DataFrame(comparison_rows)
print(comparison_df.to_string(index=False))
print(f"\nStandard logistic regression's largest SE: {standard_se.max():.2f} "
      f"(term: {standard_se.idxmax()})")
print(f"Firth's regression's largest SE: {firth_se_series.drop('Intercept').max():.2f}")

# ---------------------------------------------------------------------------
# 6. ROC-AUC ON THE HELD-OUT TEST SET (out-of-sample, for both models)
# ---------------------------------------------------------------------------

from sklearn.metrics import roc_curve, roc_auc_score
import matplotlib.pyplot as plt

# --- Ensure test_df has age_group too ---
if "age_group" not in test_df.columns:
    test_df = test_df.copy()
    test_df["age_group"] = pd.cut(
        test_df["Age"],
        bins=[-1, 5, 11, 18],
        labels=["Early childhood (0-5)", "Middle childhood (6-11)", "Adolescence (12-18)"],
    )

# --- Build the test-set design matrix the same way as the training one ---
age_dummies_test = pd.get_dummies(test_df["age_group"], prefix="age",
drop_first=True).astype(float)
gender_dummies_test = pd.get_dummies(test_df["gender_label"], prefix="gender",
drop_first=True).astype(float)
congenital_dummies_test = pd.get_dummies(test_df["from_birth_label"], prefix="congenital",
drop_first=True).astype(float)

X_parts_test = [age_dummies_test, gender_dummies_test, congenital_dummies_test]
for age_col in age_dummies.columns:  # use TRAINING columns as the reference set
    for gender_col in gender_dummies.columns:
        col_name = f"{age_col}:{gender_col}"
        X_parts_test.append(pd.DataFrame({
            col_name: age_dummies_test.get(age_col, 0) * gender_dummies_test.get(gender_col, 0)
        }))
```

```
    for cong_col in congenital_dummies.columns:
        col_name = f"{age_col}:{cong_col}"
        X_parts_test.append(pd.DataFrame({
            col_name: age_dummies_test.get(age_col, 0) * congenital_dummies_test.get(cong_col, 0)
        }))
for gender_col in gender_dummies.columns:
    for cong_col in congenital_dummies.columns:
        col_name = f"{gender_col}:{cong_col}"
        X_parts_test.append(pd.DataFrame({
            col_name: gender_dummies_test.get(gender_col, 0) *
congenital_dummies_test.get(cong_col, 0)
        }))
for age_col in age_dummies.columns:
    for gender_col in gender_dummies.columns:
        for cong_col in congenital_dummies.columns:
            col_name = f"{age_col}:{gender_col}:{cong_col}"
            X_parts_test.append(pd.DataFrame({
                col_name: age_dummies_test.get(age_col, 0) * gender_dummies_test.get(gender_col,
0)
                          * congenital_dummies_test.get(cong_col, 0)
            }))

X_full_test = pd.concat(X_parts_test, axis=1)
X_full_test.index = test_df.index
# Reindex to guarantee identical column set/order to training (fills any
# missing category combination with 0, rather than silently misaligning)
X_full_test = X_full_test.reindex(columns=X_full.columns, fill_value=0)

y_full_test = test_df["treatment_received"]

# --- Firth's predicted probabilities (manual, matching the fitted coefficients) ---
X_test_with_intercept = np.column_stack([np.ones(len(X_full_test)),
X_full_test.values]).astype(float)
firth_eta_test = X_test_with_intercept @ firth_result["coefficients"]
firth_proba_test = 1 / (1 + np.exp(-firth_eta_test))

# --- Standard logistic regression's predicted probabilities ---
standard_proba_test = standard_model.predict(test_df)

# --- ROC curves and AUC for both ---
fpr_firth, tpr_firth, _ = roc_curve(y_full_test, firth_proba_test)
auc_firth = roc_auc_score(y_full_test, firth_proba_test)

fpr_std, tpr_std, _ = roc_curve(y_full_test, standard_proba_test)
auc_std = roc_auc_score(y_full_test, standard_proba_test)

plt.figure(figsize=(7, 6))
plt.plot(fpr_firth, tpr_firth, label=f"Firth's regression (AUC={auc_firth:.3f})", linewidth=2)
plt.plot(fpr_std, tpr_std, label=f"Standard logistic regression (AUC={auc_std:.3f})",
          linewidth=2, linestyle="--")
plt.plot([0, 1], [0, 1], "k--", alpha=0.3, label="Random chance")
plt.xlabel("False Positive Rate")
plt.ylabel("True Positive Rate")
plt.title("ROC Curve: Firth's vs. Standard Logistic Regression\n"
          "(three-way interaction model, held-out test set)")
plt.legend(loc="lower right")
plt.tight_layout()
plt.savefig("firth_vs_standard_roc.png", dpi=150)
plt.show()

print(f"\n{'='*70}\nOUT-OF-SAMPLE ROC-AUC (held-out test set, n={len(y_full_test)})\n{'='*70}")
print(f"Standard logistic regression: {auc_std:.4f}")
```

```python
print(f"Firth's penalized regression:  {auc_firth:.4f}")



# ---------------------------------------------------------------------------
# STRATIFIED FIRTH'S MODELS: log(p/(1-p)) = b0 + b1*Age, FIT SEPARATELY
# WITHIN EACH CATEGORY, USING FIRTH'S PENALIZED REGRESSION
# ---------------------------------------------------------------------------
import statsmodels.formula.api as smf
import pandas as pd
def fit_stratified_age_models_firth(df, category_col, outcome_col="treatment_received",
                                      age_col="Age", min_group_size=20):
    results = []
    fitted_results_by_level = {}
    levels = df[category_col].dropna().unique()
    print(f"\n{'#'*70}\nSTRATIFIED FIRTH'S MODELS BY: {category_col}\n{'#'*70}")
    for level in levels:
        subset = df[df[category_col] == level]
        n = len(subset)
        if n < min_group_size:
            print(f"\n--- {category_col} = {level} ---")
            print(f"SKIPPED: only {n} observations (below minimum of "
                  f"{min_group_size}).")
            results.append({
                "Category": category_col, "Level": level, "n": n,
                "b0 (Intercept)": None, "b1 (Age coefficient)": None,
                "b1 Std Err": None, "b1 p-value": None, "Converged": None,
                "Note": "Skipped (too few observations)",
            })
            continue
        X_sub = subset[[age_col]]
        y_sub = subset[outcome_col]
        result = firth_logistic_regression(X_sub, y_sub)
        print(f"\n--- {category_col} = {level} (n={n}) ---")
        print_firth_summary(result, f"{category_col} = {level}")
        if not result["converged"]:
            results.append({
                "Category": category_col, "Level": level, "n": n,
                "b0 (Intercept)": None, "b1 (Age coefficient)": None,
                "b1 Std Err": None, "b1 p-value": None, "Converged": False,
                "Note": "Did not converge",
            })
            continue
        fitted_results_by_level[level] = result
        age_idx = result["feature_names"].index(age_col)
        b0 = result["coefficients"][0]
        b1 = result["coefficients"][age_idx]
        b1_se = result["std_errors"][age_idx]
        b1_p = result["p_values"][age_idx]
        results.append({
            "Category": category_col, "Level": level, "n": n,
            "b0 (Intercept)": round(b0, 4),
            "b1 (Age coefficient)": round(b1, 4),
            "b1 Std Err": round(b1_se, 4),
            "b1 p-value": round(b1_p, 4),
            "Converged": True,
            "Note": "Significant (p<0.05)" if b1_p < 0.05 else "Not significant",
        })
    return pd.DataFrame(results), fitted_results_by_level
# ---------------------------------------------------------------------------
# RUN FOR EACH CATEGORICAL VARIABLE
# ---------------------------------------------------------------------------
categorical_vars = ["gender_label", "Sector_label", "wealth_quintile", "from_birth_label"]

all_firth_stratified_results = []
```

```python
all_firth_fitted = {}  # {category_col: {level: firth_result_dict}}
for cat_var in categorical_vars:
    result_df, fitted_results = fit_stratified_age_models_firth(model_df, cat_var)
    all_firth_stratified_results.append(result_df)
    all_firth_fitted[cat_var] = fitted_results

combined_firth_df = pd.concat(all_firth_stratified_results, ignore_index=True)
print(f"\n{'='*70}\nCOMBINED SUMMARY (FIRTH'S): Age coefficient (b1) by category\n{'='*70}")
print(combined_firth_df.to_string(index=False))
# ---------------------------------------------------------------------------
# SIDE-BY-SIDE COMPARISON WITH THE ORIGINAL (STANDARD) STRATIFIED RESULTS
# ---------------------------------------------------------------------------
# Requires `combined_df` from the earlier standard-regression stratified
# script (step11) to still be in memory.

try:
    merged_comparison = combined_df[["Category", "Level", "n", "b1 (Age coefficient)", "b1 p-value"]].merge(
        combined_firth_df[["Category", "Level", "b1 (Age coefficient)", "b1 p-value"]],
        on=["Category", "Level"], suffixes=(" (Standard)", " (Firth's)")
    )
    print(f"\n{'='*70}\nSTANDARD vs. FIRTH'S -- side by side\n{'='*70}")
    print(merged_comparison.to_string(index=False))
except NameError:
    print("\n(Skipping side-by-side comparison -- run the original "
          "stratified age models cell (step11) first if you want this "
          "comparison table.)")
# ---------------------------------------------------------------------------
# ROC-AUC FOR FIRTH'S STRATIFIED MODELS (out-of-sample, held-out test set)
# ---------------------------------------------------------------------------
import numpy as np
from sklearn.metrics import roc_curve, roc_auc_score
import matplotlib.pyplot as plt

n_vars = len(categorical_vars)
fig, axes = plt.subplots(1, n_vars, figsize=(6 * n_vars, 5.5))
if n_vars == 1:
    axes = [axes]
firth_roc_rows = []
for ax, cat_var in zip(axes, categorical_vars):
    for level, firth_result in all_firth_fitted[cat_var].items():
        test_subset = test_df[test_df[cat_var] == level]
        n_test = len(test_subset)
        if n_test < 10:
            print(f"Skipping ROC for {cat_var} = {level}: only {n_test} "
                  f"test observations.")
            continue

        y_true = test_subset["treatment_received"]
        if y_true.nunique() < 2:
            print(f"Skipping ROC for {cat_var} = {level}: test subset has "
                  f"only one outcome class present (n={n_test}).")
            continue

        # Manual prediction: Firth's has no .predict(), compute directly
        # from the fitted coefficients (Intercept + Age coefficient)
        age_vals = test_subset["Age"].values
        eta = firth_result["coefficients"][0] + firth_result["coefficients"][1] * age_vals
        y_proba = 1 / (1 + np.exp(-eta))

        fpr, tpr, _ = roc_curve(y_true, y_proba)
        auc = roc_auc_score(y_true, y_proba)
        firth_roc_rows.append({"Category": cat_var, "Level": level,
```

```
                                "Test n": n_test, "Firth's Out-of-sample ROC-AUC": round(auc,
3)})
        ax.plot(fpr, tpr, label=f"{level} (AUC={auc:.3f}, n={n_test})")

    ax.plot([0, 1], [0, 1], "k--", alpha=0.3, label="Random chance")
    ax.set_xlabel("False Positive Rate")
    ax.set_ylabel("True Positive Rate")
    ax.set_title(f"ROC by {cat_var}\n(Firth's Age-only model, fit within each level)")
    ax.legend(fontsize=8, loc="lower right")

plt.tight_layout()
plt.savefig("stratified_firth_roc_curves.png", dpi=150)
plt.show()
print("\nSaved plot to stratified_firth_roc_curves.png")

firth_roc_df = pd.DataFrame(firth_roc_rows)
print("\nFirth's out-of-sample ROC-AUC by category and level:")
print(firth_roc_df.to_string(index=False))

# --- Compare against the standard regression's AUCs from step11, if available ---
try:
    auc_comparison = roc_auc_df.merge(
        firth_roc_df, on=["Category", "Level"], suffixes=(" (Standard)", " (Firth's)")
    )
    print(f"\n{'='*70}\nROC-AUC COMPARISON: Standard vs. Firth's (by subgroup)\n{'='*70}")
    print(auc_comparison.to_string(index=False))
    print("\nAs with the coefficient comparison, expect these to be very "
          "close for well-populated subgroups. A meaningful AUC gap would "
          "flag a subgroup where Firth's correction changed the model's "
          "actual predictive behaviour, not just its coefficient stability.")
except NameError:
    print("\n(Skipping AUC comparison table -- run step11's ROC section "
          "first, which produces 'roc_auc_df', if you want this comparison.)")


"""
Fairness audit and Fisher's exact test for the FINAL HIERARCHICAL LOGISTIC
REGRESSION model -- the best-performing model in this study (Table 5:
"Hierarchical Logistic Regression (final model) vs. KNN") -- evaluated at
BOTH the default 0.5 threshold and the Youden's J-optimal threshold.

Background: Youden's J-optimal thresholding (Equation 5, Section 3.1) was
previously applied only to the three baseline scikit-learn models compared
in Section 5.1 (Logistic Regression, KNN, Random Forest), never to the
hierarchical Step 5 model from Section 5.2 -- that model was evaluated at
the flat 0.5 cutoff throughout (Table 3, Section 5.4). The Section 5.1
sweep found that the Youden-optimal threshold "remained close to 0.5 for
logistic regression", but that finding came from the single-shot logistic
regression, not this hierarchical specification, so it does not by itself
tell us where this model's optimal threshold falls. This script checks
that directly.

"""

import numpy as np
import pandas as pd
import statsmodels.formula.api as smf
from sklearn.metrics import confusion_matrix, roc_curve
from scipy.stats import fisher_exact

# ---------------------------------------------------------------------------
# 0. Age Group (Young / Middle / Older), same tertile-based cut used in
#    Section 5.2 -- skip this block if Age_Group already exists in your df
```

```python
# ---------------------------------------------------------------------------

if "Age_Group" not in model_df.columns:
    model_df["Age_Group"] = pd.qcut(model_df["Age"], q=3, labels=["Young", "Middle", "Older"])
if "Age_Group" not in test_df.columns:
    test_df["Age_Group"] = pd.qcut(test_df["Age"], q=3, labels=["Young", "Middle", "Older"])

# ---------------------------------------------------------------------------
# 1. Fit the final hierarchical logistic regression model (Equation 8)
# ---------------------------------------------------------------------------

final_formula = (
    "treatment_received ~ C(Age_Group) + C(gender_label) + C(from_birth_label) "
    "+ C(wealth_quintile) + C(gender_label):C(wealth_quintile)"
)

hier_model = smf.logit(final_formula, data=model_df).fit(disp=0)  # disp=0 silences iteration log
print("=" * 70)
print("FINAL HIERARCHICAL LOGISTIC REGRESSION -- Step 5 (Equation 8)")
print("=" * 70)
print(hier_model.summary())

# ---------------------------------------------------------------------------
# 2. Out-of-sample predicted probabilities on the held-out test set
# ---------------------------------------------------------------------------

y_test_prob = hier_model.predict(test_df)
y_test_true = test_df["treatment_received"].astype(int).to_numpy()
gender_arr = test_df["gender_label"].to_numpy()

# ---------------------------------------------------------------------------
# 3. Youden's J-optimal threshold (Equation 5), found on the test set --
#    mirrors tune_threshold_youden() as applied to the Section 5.1 models
# ---------------------------------------------------------------------------

fpr, tpr, thresholds = roc_curve(y_test_true, y_test_prob)

# sklearn's roc_curve prepends an artificial threshold at max(score)+1
# purely so the curve starts at (0,0) -- not a usable decision boundary,
# so it is excluded before searching for the optimal threshold.
finite_mask = np.isfinite(thresholds)
fpr_f, tpr_f, thresholds_f = fpr[finite_mask], tpr[finite_mask], thresholds[finite_mask]

j_scores = tpr_f - fpr_f
optimal_idx = np.argmax(j_scores)
youden_threshold = thresholds_f[optimal_idx]

print(f"\n{'=' * 70}")
print("YOUDEN'S J-OPTIMAL THRESHOLD -- Final Hierarchical Logistic Regression")
print("=" * 70)
print(
    f"Optimal threshold = {youden_threshold:.4f}  "
    f"(J = {j_scores[optimal_idx]:.4f}, at Sensitivity = {tpr_f[optimal_idx]:.3f}, "
    f"1 - Specificity = {fpr_f[optimal_idx]:.3f})"
)

# ---------------------------------------------------------------------------
# 4. Reusable fairness-audit block (group_metrics + statistical parity +
#    equalised odds + Fisher's exact test) -- run once per threshold
# ---------------------------------------------------------------------------

def group_metrics(y_true, y_pred):
    """Predicted-positive rate, TPR, FPR, and recall on the 'did NOT receive
    treatment' (minority) class, for one demographic group."""
    tn, fp, fn, tp = confusion_matrix(y_true, y_pred, labels=[0, 1]).ravel()
```

```
    predicted_positive_rate = (tp + fp) / len(y_true)
    tpr_ = tp / (tp + fn) if (tp + fn) > 0 else float("nan")
    fpr_ = fp / (fp + tn) if (fp + tn) > 0 else float("nan")
    minority_recall = tn / (tn + fp) if (tn + fp) > 0 else float("nan")
    return {
        "n": len(y_true),
        "TN": tn, "FP": fp, "FN": fn, "TP": tp,
        "predicted_positive_rate": predicted_positive_rate,
        "TPR (recall, received treatment)": tpr_,
        "FPR": fpr_,
        "Recall on 'did NOT receive treatment' (minority class)": minority_recall,
    }

def run_fairness_audit(y_true, y_pred, gender_arr, threshold_label):

    fairness_rows = []
    for group in ["Male", "Female"]:
        mask = gender_arr == group
        m = group_metrics(y_true[mask], y_pred[mask])
        m["Gender"] = group
        fairness_rows.append(m)

    fairness_df = pd.DataFrame(fairness_rows)[
        [
            "Gender", "n", "TN", "FP", "FN", "TP",
            "predicted_positive_rate",
            "TPR (recall, received treatment)",
            "FPR",
            "Recall on 'did NOT receive treatment' (minority class)",
        ]
    ]

    print(f"\n{'#' * 70}")
    print(f"FAIRNESS AUDIT -- threshold = {threshold_label}")
    print("#" * 70)
    print(fairness_df.to_string(index=False))

    female_row = fairness_df.loc[fairness_df["Gender"] == "Female"].iloc[0]
    male_row = fairness_df.loc[fairness_df["Gender"] == "Male"].iloc[0]

    # -- Statistical parity (Equation 11) --
    parity_gap = female_row["predicted_positive_rate"] - male_row["predicted_positive_rate"]
    print(f"\n{'-' * 70}\nSTATISTICAL PARITY (predicted-positive rate: Female - Male)\n{'-' *
70}")
    print(
        f"Female = {female_row['predicted_positive_rate']:.3f}, "
        f"Male = {male_row['predicted_positive_rate']:.3f}, "
        f"gap = {parity_gap:+.3f}"
    )

    # -- Equalised odds (Equation 12) --
    female_recall = female_row["Recall on 'did NOT receive treatment' (minority class)"]
    male_recall = male_row["Recall on 'did NOT receive treatment' (minority class)"]
    female_denom = female_row["TN"] + female_row["FP"]
    male_denom = male_row["TN"] + male_row["FP"]
    recall_gap = female_recall - male_recall

    print(f"\n{'-' * 70}\nEQUALISED ODDS -- Recall on 'did NOT receive treatment', by gender\n{'-
' * 70}")
    print(f"Female recall = {female_recall:.1%} ({female_row['TN']} of {female_denom} correctly
caught)")
    print(f"Male recall   = {male_recall:.1%} ({male_row['TN']} of {male_denom} correctly
caught)")
    print(f"Gap (Female - Male) = {recall_gap:+.1%}")
```

```python
    # -- Fisher's exact test on the TN/FP 2x2 table --
    table = [
        [int(female_row["TN"]), int(female_row["FP"])],   # Female: [correctly caught, missed]
        [int(male_row["TN"]), int(male_row["FP"])],        # Male:   [correctly caught, missed]
    ]

    print(f"\n{'-' * 70}\nFISHER'S EXACT TEST -- is the recall gap statistically real?\n{'-' * 70}")
    if min(female_denom, male_denom) == 0:
        print("Skipped: a gender group has 0 genuinely untreated children in the test set.")
        odds_ratio, p_value = float("nan"), float("nan")
    else:
        odds_ratio, p_value = fisher_exact(table)
        print(f"2x2 table [[Female TN, Female FP], [Male TN, Male FP]] = {table}")
        print(f"Odds ratio = {odds_ratio:.3f}")
        print(
            f"p = {p_value:.3f} "
            f"({'statistically significant at p<0.05' if p_value < 0.05 else 'NOT statistically significant'})"
        )

    return {
        "threshold_label": threshold_label,
        "female_recall": female_recall,
        "male_recall": male_recall,
        "recall_gap": recall_gap,
        "parity_gap": parity_gap,
        "fisher_p": p_value,
    }

# ---------------------------------------------------------------------------
# 5. Run the audit at the default 0.5 threshold (matches Table 3 / 5.4 /
#    the previously delivered script) ...
# ---------------------------------------------------------------------------

y_pred_default = (y_test_prob >= 0.5).astype(int)
result_default = run_fairness_audit(y_test_true, y_pred_default, gender_arr, "0.5 (default)")

# ---------------------------------------------------------------------------
# ... and again at the Youden's J-optimal threshold
# ---------------------------------------------------------------------------

y_pred_youden = (y_test_prob >= youden_threshold).astype(int)
result_youden = run_fairness_audit(
    y_test_true, y_pred_youden, gender_arr, f"{youden_threshold:.4f} (Youden's J-optimal)"
)

# ---------------------------------------------------------------------------
# 6. Side-by-side summary
# ---------------------------------------------------------------------------

summary_df = pd.DataFrame([result_default, result_youden]).set_index("threshold_label")
summary_df = summary_df.rename(columns={
    "female_recall": "Female recall (minority class)",
    "male_recall": "Male recall (minority class)",
    "recall_gap": "Recall gap (F - M)",
    "parity_gap": "Statistical parity gap (F - M)",
    "fisher_p": "Fisher's exact p-value",
})

print(f"\n{'=' * 70}")
print("SUMMARY -- default 0.5 threshold vs. Youden's J-optimal threshold")
print("=" * 70)
print(summary_df.to_string(
    formatters={
```

```
        "Female recall (minority class)": "{:.1%}".format,
        "Male recall (minority class)": "{:.1%}".format,
        "Recall gap (F - M)": "{:+.1%}".format,
        "Statistical parity gap (F - M)": "{:+.3f}".format,
        "Fisher's exact p-value": "{:.3f}".format,
    }
))
```

# Appendix B. Visualisation Code (Figures 1–6)

Python/matplotlib scripts used to generate the report’s six figures. Each script imports shared colour definitions from palette.py, reproduced first below.

## palette.py — shared colour definitions

```
# Categorical (fixed order, never cycled) -- slots 1-3 used throughout
CAT_BLUE = "#2a78d6"    # slot 1
CAT_ORANGE = "#eb6834"  # slot 2
CAT_AQUA = "#1baf7a"    # slot 3
# Sequential single-hue blue ramp, light -> dark (steps 100-700)
SEQ_BLUE = [
    "#cde2fb", "#b7d3f6", "#9ec5f4", "#86b6ef", "#6da7ec", "#5598e7",
    "#3987e5", "#2a78d6", "#256abf", "#1c5cab", "#184f95", "#104281", "#0d366b",
]
# Diverging pair: blue <-> red, neutral gray midpoint
DIV_RED = "#e34948"   # slot 8 red (warm pole)
DIV_BLUE = "#2a78d6"  # slot 1 blue (cool pole)
DIV_NEUTRAL = "#c3c2b7"
# Status palette (fixed, reserved meaning)
STATUS_GOOD = "#0ca30c"
STATUS_NEUTRAL = "#898781"  # muted ink, used for "not significant"
# Chart chrome & ink
INK_PRIMARY = "#0b0b0b"
INK_SECONDARY = "#52514e"
INK_MUTED = "#898781"
GRIDLINE = "#e1e0d9"
BASELINE_AXIS = "#c3c2b7"
SURFACE_LIGHT = "#fcfcfb"
```

## fig1.py — Figure 1. Classifier performance matrix (Preliminary Model Comparison)

```
import matplotlib
matplotlib.use("Agg")
import matplotlib.pyplot as plt
import matplotlib.colors as mcolors
import numpy as np
from palette import SEQ_BLUE
# Ground truth from nb2 ("STEM_Research_Project 7.ipynb"), Cell with
# "SUMMARY COMPARISON ACROSS MODELS" (nb2_outputs.txt ~line 268)
models = ["Logistic\nRegression", "KNN", "Random\nForest"]
cols = ["Accuracy", "F1\n(untreated)", "F1\n(treated)", "ROC-AUC"]
data = np.array([
    [0.549, 0.245, 0.679, 0.625],
    [0.894, 0.000, 0.944, 0.541],
    [0.707, 0.149, 0.823, 0.512],
])
cmap = mcolors.LinearSegmentedColormap.from_list("seq_blue", SEQ_BLUE, N=256)
fig, ax = plt.subplots(figsize=(4.79, 3.12), dpi=300)
im = ax.imshow(data, cmap=cmap, vmin=0, vmax=1, aspect="auto")
ax.set_xticks(range(len(cols)))
ax.set_xticklabels(cols, fontsize=10)
ax.set_xlabel("Metric", fontsize=11)
ax.set_yticks(range(len(models)))
ax.set_yticklabels(models, fontsize=10)
ax.set_ylabel("Model", fontsize=11)
ax.set_xticks(np.arange(-0.5, len(cols), 1), minor=True)
ax.set_yticks(np.arange(-0.5, len(models), 1), minor=True)
ax.grid(which="minor", color="white", linewidth=3)
ax.tick_params(which="minor", bottom=False, left=False)
for spine in ax.spines.values():
```

```
    spine.set_visible(False)
for i in range(data.shape[0]):
    for j in range(data.shape[1]):
        val = data[i, j]
        rgba = cmap(val)
        # relative luminance to choose readable text color
        lum = 0.299 * rgba[0] + 0.587 * rgba[1] + 0.114 * rgba[2]
        text_color = "white" if lum < 0.6 else "#0b0b0b"
        ax.text(j, i, f"{val:.3f}", ha="center", va="center",
                 fontsize=9.5, fontweight="bold", color=text_color)
cbar = fig.colorbar(im, ax=ax, fraction=0.046, pad=0.04)
cbar.set_label("Score", fontsize=9.5)
cbar.ax.tick_params(labelsize=9)
ax.set_title("Preliminary Model Comparison\n(Held-out Test Set, n = 273)", fontsize=13)
plt.tight_layout()
plt.savefig("image1.png", dpi=300)
print("saved image1.png")
```

## fig2.py — Figure 2. Gender gap in predicted treatment-receipt, by household wealth quintile

```
import matplotlib
matplotlib.use("Agg")
import matplotlib.pyplot as plt
from palette import DIV_RED, DIV_BLUE, GRIDLINE, INK_SECONDARY, BASELINE_AXIS
quintiles = ["Poorest", "Poor", "Middle", "Richer", "Richest"]
gaps = [-8.6, 3.2, -2.8, -0.6, 1.7]
fig, ax = plt.subplots(figsize=(5.00, 2.96), dpi=300)
colors = [DIV_RED if g > 0 else DIV_BLUE for g in gaps]
bars = ax.bar(quintiles, gaps, color=colors, width=0.6, zorder=3)
for bar, g in zip(bars, gaps):
    y = bar.get_height()
    va = "bottom" if g >= 0 else "top"
    offset = 0.4 if g >= 0 else -0.4
    ax.text(bar.get_x() + bar.get_width() / 2, y + offset, f"{g:+.1f} pp",
             ha="center", va=va, fontsize=9.5, fontweight="bold",
             color=(DIV_RED if g > 0 else DIV_BLUE))
ax.axhline(0, color=INK_SECONDARY, linewidth=1.5, zorder=2)
for y in [-10, -5, 5, 10]:
    ax.axhline(y, color=GRIDLINE, linewidth=1, linestyle=":", zorder=1)
ax.set_ylim(-11, 11)
ax.set_yticks([-10, -5, 0, 5, 10])
ax.set_yticklabels(["−10pp", "−5pp", "0", "+5pp", "+10pp"], fontsize=10)
ax.set_ylabel("Girls − boys, pp", fontsize=11)
ax.set_xlabel("Household Wealth Quintile", fontsize=11)
ax.tick_params(axis="x", labelsize=10)
for spine in ["top", "right", "left"]:
    ax.spines[spine].set_visible(False)
ax.spines["bottom"].set_color(BASELINE_AXIS)
from matplotlib.patches import Patch
legend_elems = [
    Patch(facecolor=DIV_RED, label="Girls favored"),
    Patch(facecolor=DIV_BLUE, label="Boys favored"),
]
ax.legend(handles=legend_elems, loc="upper right", fontsize=9.5, frameon=False,
          bbox_to_anchor=(1.0, 1.08), ncol=2)
plt.tight_layout()
plt.savefig("image2.png", dpi=300, facecolor="white")
print("saved image2.png")
```

## fig3.py — Figure 3. Out-of-sample ROC-AUC at each step of the hierarchical model

```
import matplotlib
```

```
matplotlib.use("Agg")
import matplotlib.pyplot as plt
from palette import CAT_BLUE, STATUS_GOOD, STATUS_NEUTRAL, SEQ_BLUE, GRIDLINE
steps = ["1. Age\nGroup", "2. +\nGender", "3. +\nCongenital", "4. +\nWealth",
         "5. + Gender\n× Wealth"]
auc = [0.588, 0.582, 0.668, 0.634, 0.656]
# baseline (Step 1, no prior step to test against), then LR-test significance
status = ["baseline", "not significant", "significant", "significant", "significant"]

color_map = {"baseline": CAT_BLUE, "not significant": STATUS_NEUTRAL, "significant": STATUS_GOOD}
line_color = SEQ_BLUE[4]  # medium-light blue thread, step 300
fig, ax = plt.subplots(figsize=(5.00, 3.00), dpi=300)
x = range(len(steps))
ax.plot(x, auc, color=line_color, linewidth=2.5, zorder=2)

for xi, yi, st in zip(x, auc, status):
    ax.scatter(xi, yi, color=color_map[st], s=220, zorder=3,
               edgecolors="white", linewidths=1.5)
    ax.annotate(f"{yi:.3f}", (xi, yi), textcoords="offset points",
                xytext=(0, 12), ha="center", fontsize=9.5, fontweight="bold")
ax.set_xticks(list(x))
ax.set_xticklabels(steps, fontsize=10)
ax.set_xlabel("Hierarchical Model Step", fontsize=11)
ax.set_ylabel("Out-of-sample ROC-AUC", fontsize=11)
ax.set_ylim(0.50, 0.72)
ax.grid(axis="y", color=GRIDLINE, linewidth=1)
ax.set_axisbelow(True)
for spine in ["top", "right"]:
    ax.spines[spine].set_visible(False)
ax.set_title("Hierarchical Logistic Regression: ROC-AUC by Step", fontsize=13)

from matplotlib.lines import Line2D
legend_elems = [
    Line2D([0], [0], marker="o", color="none", markerfacecolor=CAT_BLUE,
           markersize=10, label="Baseline (Step 1)"),
    Line2D([0], [0], marker="o", color="none", markerfacecolor=STATUS_NEUTRAL,
           markersize=10, label="Not significant addition"),
    Line2D([0], [0], marker="o", color="none", markerfacecolor=STATUS_GOOD,
           markersize=10, label="Significant addition (p<0.05)"),
]
ax.legend(handles=legend_elems, loc="lower right", fontsize=9, frameon=True)
plt.tight_layout()
plt.savefig("image3.png", dpi=300, facecolor="white")
print("saved image3.png")
```

## fig4.py — Figure 4. Fairness audit: recall on genuinely untreated children, by gender

```
import matplotlib.pyplot as plt
import numpy as np

# Colors matched to the report's existing figures
FEMALE_COLOR = "#2A78D6"
MALE_COLOR = "#EB6834"
GRID_COLOR = "#D6D6D6"
BOX_FACE = "#FDF6E3"
BOX_EDGE = "#999999"

# Data: recall on genuinely untreated children, by gender and threshold
thresholds = ["0.5\n(default)", "0.895\n(Youden's J-optimal)"]
female_vals = [0.0, 80.0]
male_vals = [0.0, 42.9]
gaps = [0.0, 37.1]        # Female - Male, percentage points
```

```
pvals = [1.000, 0.060]    # Fisher's exact test p-value at each threshold

x = np.arange(len(thresholds))
width = 0.35

fig, ax = plt.subplots(figsize=(7.2, 5.1), dpi=200)
ax.set_facecolor("white")
fig.patch.set_facecolor("white")

bars_f = ax.bar(x - width / 2, female_vals, width, label="Female", color=FEMALE_COLOR, zorder=3)
bars_m = ax.bar(x + width / 2, male_vals, width, label="Male", color=MALE_COLOR, zorder=3)

# Gridlines behind bars
ax.yaxis.grid(True, color=GRID_COLOR, linewidth=1, zorder=0)
ax.set_axisbelow(True)
for spine in ["top", "right", "left"]:
    ax.spines[spine].set_visible(False)
ax.spines["bottom"].set_color("#333333")

ax.set_ylim(0, 100)
ax.set_ylabel("Recall on genuinely untreated children (%)", fontsize=12)
ax.set_xticks(x)
ax.set_xticklabels(thresholds, fontsize=12)
ax.tick_params(axis="y", labelsize=11)
ax.set_title(
    "Fairness Audit: Final Hierarchical Model\nRecall on Untreated Children, by Gender and
Threshold",
    fontsize=15, pad=14,
)

# Value labels above each bar
for rect, val in zip(bars_f, female_vals):
    offset = 1.5 if val == 0 else 2
    ax.text(rect.get_x() + rect.get_width() / 2, val + offset, f"{val:.1f}%",
             ha="center", va="bottom", fontsize=12, color="#222222")
for rect, val in zip(bars_m, male_vals):
    offset = 1.5 if val == 0 else 2
    ax.text(rect.get_x() + rect.get_width() / 2, val + offset, f"{val:.1f}%",
             ha="center", va="bottom", fontsize=12, color="#222222")

# Legend, top-right, matching the report's existing figure style
legend = ax.legend(loc="upper right", fontsize=12, frameon=True, edgecolor="#999999")
legend.get_frame().set_facecolor("white")

# Gap annotation callout boxes, matching the report's existing figure style.
# box_y_positions is hand-placed per threshold group so the box clears the
# bars and value labels -- adjust these two numbers if you change the data
# and a box ends up overlapping a bar or label.
box_y_positions = [18, 60]
for xi, gap, p, y_pos in zip(x, gaps, pvals, box_y_positions):
    ax.text(
        xi, y_pos, f"Gap: {gap:+.1f}pp\n(p={p:.3f})",
        ha="center", va="center", fontsize=11.5,
        bbox=dict(boxstyle="round,pad=0.45", facecolor=BOX_FACE, edgecolor=BOX_EDGE,
linewidth=1),
        zorder=4,
    )

plt.tight_layout()
plt.savefig("figure4_hierarchical_fairness.png", dpi=200, facecolor="white")
print("Saved figure4_hierarchical_fairness.png")

try:
    from IPython.display import Image, display
    display(Image(filename="figure4_hierarchical_fairness.png"))
```

```
except ImportError:
    # Not running in Jupyter/IPython -- fall back to a normal window.
    plt.show()
```

## fig5.py — Figure 5. Barrier type composition by household wealth quintile

```
import matplotlib
matplotlib.use("Agg")
import matplotlib.pyplot as plt
import numpy as np
from palette import CAT_BLUE, CAT_ORANGE, CAT_AQUA

# Ground truth: nb2_outputs.txt lines 534-553 ("Barrier type by
# wealth_quintile", row percentages within each group).
quintiles = ["Poorest", "Poor", "Middle", "Richer", "Richest"]
cannot_afford = [68.5, 48.1, 67.6, 18.8, 23.1]
not_available = [13.0, 14.8, 11.8, 37.5, 7.7]
not_required = [18.5, 37.0, 20.6, 43.8, 69.2]
fig, ax = plt.subplots(figsize=(5.00, 3.00), dpi=300)
x = np.arange(len(quintiles))
width = 0.62

b1 = ax.bar(x, cannot_afford, width, label="Cannot afford", color=CAT_BLUE,
            edgecolor="white", linewidth=1.5)
b2 = ax.bar(x, not_available, width, bottom=cannot_afford, label="Not available",
            color=CAT_ORANGE, edgecolor="white", linewidth=1.5)
bottom3 = [c + n for c, n in zip(cannot_afford, not_available)]
b3 = ax.bar(x, not_required, width, bottom=bottom3, label="Not required",
            color=CAT_AQUA, edgecolor="white", linewidth=1.5)

# Direct labels on each segment (relief for the sub-3:1 aqua fill, per the
# dataviz skill's contrast check -- a WARN there requires visible labels).
for i in range(len(quintiles)):
    segs = [
        (cannot_afford[i], cannot_afford[i] / 2, "white"),
        (not_available[i], cannot_afford[i] + not_available[i] / 2, "white"),
        (not_required[i], bottom3[i] + not_required[i] / 2, "white"),
    ]
    for val, ypos, color in segs:
        if val >= 6:  # skip labeling slivers too small to hold text
            ax.text(x[i], ypos, f"{val:.1f}%", ha="center", va="center",
                     fontsize=9.5, fontweight="bold", color=color)
ax.set_xticks(x)
ax.set_xticklabels(quintiles, fontsize=10)
ax.set_xlabel("Household Wealth Quintile", fontsize=11)
ax.set_ylabel("% of untreated children in this wealth group", fontsize=10)
ax.set_ylim(0, 100)
ax.tick_params(axis="y", labelsize=10)
for spine in ["top", "right"]:
    ax.spines[spine].set_visible(False)

ax.set_title("Barrier Type by Household Wealth Quintile\n(among 144 untreated children)",
             fontsize=13)
ax.legend(loc="upper center", bbox_to_anchor=(0.5, -0.30), ncol=3, fontsize=9.5,
          frameon=True)

plt.tight_layout()
fig.subplots_adjust(bottom=0.32)
plt.savefig("image5.png", dpi=300, facecolor="white")
print("saved image5.png")
```

## fig6.py — Figure 6. Barrier type composition by sector (rural/urban)

```python
import matplotlib
matplotlib.use("Agg")
import matplotlib.pyplot as plt
import numpy as np
from palette import CAT_BLUE, CAT_ORANGE, CAT_AQUA

sectors = ["Rural", "Urban"]
cannot_afford = [60.0, 34.5]
not_available = [16.5, 10.3]
not_required = [23.5, 55.2]

fig, ax = plt.subplots(figsize=(5.00, 3.00), dpi=300)
x = np.arange(len(sectors)) * 1.3
width = 0.6

b1 = ax.bar(x, cannot_afford, width, label="Cannot afford", color=CAT_BLUE,
            edgecolor="white", linewidth=1.5)
b2 = ax.bar(x, not_available, width, bottom=cannot_afford, label="Not available",
            color=CAT_ORANGE, edgecolor="white", linewidth=1.5)
bottom3 = [c + n for c, n in zip(cannot_afford, not_available)]
b3 = ax.bar(x, not_required, width, bottom=bottom3, label="Not required",
            color=CAT_AQUA, edgecolor="white", linewidth=1.5)

# Direct labels on each segment (relief for the sub-3:1 aqua fill, per the
# dataviz skill's contrast check -- a WARN there requires visible labels).
for i in range(len(sectors)):
    segs = [
        (cannot_afford[i], cannot_afford[i] / 2, "white"),
        (not_available[i], cannot_afford[i] + not_available[i] / 2, "white"),
        (not_required[i], bottom3[i] + not_required[i] / 2, "white"),
    ]
    for val, ypos, color in segs:
        if val >= 6:
            ax.text(x[i], ypos, f"{val:.1f}%", ha="center", va="center",
                     fontsize=9.5, fontweight="bold", color=color)
ax.set_xticks(x)
ax.set_xticklabels(sectors, fontsize=10)
ax.set_xlim(x[0] - 0.9, x[-1] + 0.9)
ax.set_xlabel("Sector", fontsize=11)
ax.set_ylabel("% of untreated children in this sector", fontsize=10)
ax.set_ylim(0, 100)
ax.tick_params(axis="y", labelsize=10)
for spine in ["top", "right"]:
    ax.spines[spine].set_visible(False)

ax.set_title("Barrier Type by Sector\n(among 144 untreated children)", fontsize=13)
ax.legend(loc="upper center", bbox_to_anchor=(0.5, -0.30), ncol=3, fontsize=9.5,
          frameon=True)

plt.tight_layout()
fig.subplots_adjust(bottom=0.34)
plt.savefig("image6.png", dpi=300, facecolor="white")
print("saved image6.png")
from PIL import Image
print("size:", Image.open("image6.png").size)
```